\documentclass[aps,
prresearch,
twocolumn,
superscriptaddress,
10pt,
nofootinbib,
floatfix,
longbibliography]{revtex4-2}

\usepackage{amsmath,amssymb}
\usepackage{graphicx}
\usepackage[dvipsnames]{xcolor}
\usepackage[colorlinks=true,linkcolor=blue,citecolor=blue,urlcolor=blue]{hyperref}
\usepackage{orcidlink}

\begin{document}

\title{Tensor-network noise learning of untwirled CZ layers on an IBM heavy-hex processor}

\author{Unai P\'erez Uribe}
\email{unaiperezuribe@gmail.com}
\affiliation{LKS Next Quantum Group, Goiru Kalea, 7, 20500 Arrasate-Mondragón, Gipuzkoa}

\author{Aitor Moreno Fdz de Leceta\,\orcidlink{0000-0003-0556-4457}}
\email{aitormoreno@lksnext.com}
\affiliation{LKS Next Quantum Group, Goiru Kalea, 7, 20500 Arrasate-Mondragón, Gipuzkoa}

\date{\today}

\begin{abstract}
Noise models for quantum error mitigation are usually Pauli channels,
which describe a device only after Pauli twirling has converted its
coherent errors into stochastic noise. Which kinds of noise actually
matter for circuits executed without twirling can only be answered by
learning the full channel, which requires a model that scales with the
number of qubits and a way to validate it on real data. Here we learn
the noise of three layers of CZ gates on 16 qubits of an IBM Heron
processor from untwirled tomographic data, with a locally purified
density operator (LPDO) whose network follows the heavy-hex
connectivity of the device. We select its bond and Kraus dimensions
through paired tests on held-out data, calibrate the resolution of the
extracted quantities on synthetic data, and compare it on the same data
with eight models restricted to specific kinds of noise. Single-qubit
coherent errors account for most of the predictable structure,
although they make up a minority of the infidelity of most gates.
Without being told how the layer factorizes, the LPDO finds the
correlations confined to the qubits connected by each gate, and its
cost, which grows linearly with the number of qubits, already makes it
more economical than general channels for groups of three qubits. Most
of these correlations are local errors that the gates propagate: a
model with local errors before the gates and at initialization recovers
more than 90\% of the improvement of the LPDO over the ideal circuit.
Readout errors must be calibrated in the same session, and even then
the calibration attributes to the measurement an error at
initialization, which the CZ gates make distinguishable.
\end{abstract}
\maketitle

\section{Introduction}
\label{sec:intro}

Current quantum processors operate in a regime in which noise, rather
than the number of qubits, limits what can be computed~\cite{Preskill2018}.
Error mitigation techniques such as probabilistic error
cancellation~\cite{Temme2017} or tensor-network error
mitigation~\cite{Filippov2023} extract useful results from these devices
by inverting or compensating the noise, and therefore require an accurate
model of the noise actually present on the hardware. The same model is
what is needed to understand the errors of a device and to correct them
at their source.

The most widely used noise model for large processors is the sparse
Pauli-Lindblad model~\cite{vandenBerg2023}, which describes the noise of
a layer of gates as a Pauli channel generated by a few local terms. It is
efficient to learn and scales to more than a hundred qubits, but it
assumes that the noise is a Pauli channel. On real hardware this is not
true in general: miscalibrated gates and residual couplings produce
coherent errors, and energy relaxation produces stochastic errors that
are not of Pauli type either. Pauli twirling~\cite{Wallman2016} enforces
the Pauli form by randomizing the circuit, at the cost of additional
sampling, and by converting the coherent part of the noise into
stochastic noise rather than characterizing it. A Pauli model therefore
describes a twirled version of the device. Many circuits, however, are
executed without twirling, which the execution primitives of IBM
devices do not apply by default~\cite{IBMSamplerOptions}, and in them
coherent errors matter more than their contribution to the gate
infidelity suggests. A rotation by an angle $\theta$ contributes to the
infidelity at order $\theta^2$ but shifts the outcome probabilities at
order $\theta$, so rotations that contribute little to
randomized-benchmarking figures can dominate the outcomes of individual
circuits~\cite{Sanders2016,Hashim2021}.

Characterizing the noise without assuming its form is the goal of
quantum process tomography, whose cost grows exponentially with the
number of qubits. Compressed sensing~\cite{Flammia2012}, classical
shadows~\cite{Huang2020} and efficient learning of Pauli
channels~\cite{Flammia2020,Harper2020} reduce this cost by exploiting
additional structure, and what can be learned at all is limited by the
gauge freedom between the noise of the gates and that of state
preparation and measurement~\cite{Chen2023}. Several approaches keep
the coherent part of the noise. Lindblad tomography reconstructs the
Hamiltonian and dissipative generators of small processors, accounting
for errors of state preparation and measurement~\cite{Samach2022}.
Kaufmann et al.~\cite{Kaufmann2025} characterized the leading coherent
errors of gate layers without twirling, with a protocol robust to Pauli
noise, and mitigated them on hardware. Cycle error reconstruction estimates the coherent contribution to the
error of a cycle of gates~\cite{CarignanDugas2024}, and Lindblad models
with Hamiltonian terms have been learned for a full layer of gates on
156 qubits~\cite{vandenBerg2025}. Sparse models of IBM devices that
include non-Markovian effects predict their behavior far better than the
default noise models~\cite{Oda2026}. A different route exploits the
locality of the noise, which can then be represented by a tensor network
whose size grows only polynomially with the number of qubits. The
locally purified density operator (LPDO)~\cite{Werner2016} is
particularly suited to this task, since it is completely positive by
construction and represents coherent as well as incoherent noise.
Torlai et al.~\cite{Torlai2023} used it for quantum process tomography,
mapping two-dimensional circuits onto a chain, and Mangini et
al.~\cite{Mangini2024} showed in simulation that it learns correlated
noise channels on chains of up to twenty qubits, provided that readout
errors are included in the cost function. Dang et al.~\cite{Dang2021} matched the network to the topology of a
seven-qubit IBM processor.

Tensor-network noise models are now being applied to hardware. Sakai and
Yamashiro~\cite{Sakai2026} learned the noise of an IBM processor from
the measured output distribution of a single circuit, with Kraus
operators embedded in a tensor network. Fern\'andez et
al.~\cite{Fernandez2026} trained LPDOs whose network follows the square
lattice of a superconducting processor, on up to ten qubits and from
Pauli-twirled data, alongside cycle-benchmarking estimates of a sparse
Pauli-Lindblad model. A tensor-network channel learned from untwirled
tomographic data, however, has not been compared systematically, on
held-out data, with models restricted to specific kinds of noise. This
comparison is what determines which features of the noise matter for
predicting untwirled circuits, and which features of the learned model
the data actually fix, rather than the finite amount of data, the
learning procedure or the errors of state preparation and measurement.
Answering these questions requires a statistically sound model
selection procedure, a validation of the whole pipeline on data with
known noise, and a comparison with restricted models on the same
held-out data. The connectivity of the device raises a further
question. The heavy-hex lattice of IBM processors~\cite{Chamberland2020}
combines qubits with one, two and three neighbors and contains closed
cycles. Flattening it onto a chain turns some nearest-neighbor
connections into long-range bonds, whereas a network that follows the
hardware graph keeps every correlation local.

In this work, we learn the noise of three layers of CZ gates on a
16-qubit subgraph of an IBM Heron processor from untwirled tomographic
data, with an LPDO whose network is the heavy-hex subgraph itself,
including a closed cycle of twelve qubits. We address the questions
above in two steps.

First, we build a learning and validation protocol for real, untwirled
data. The bond and Kraus dimensions of the network are selected through
paired statistical tests on held-out settings, so that each comparison
between configurations answers a physical question, such as whether the
noise contains a stochastic component or correlates neighboring qubits.
The resolution of the quantities extracted from the learned channels is
calibrated on synthetic data with known noise, and the role of the
readout errors in the model, and of the session in which they are
calibrated, is examined explicitly.

Second, we compare the LPDO on the same data with eight models
restricted to specific kinds of noise, ranging from single-qubit
unitaries and Pauli channels, including the sparse Pauli-Lindblad model,
to a product of general channels over the groups of qubits connected by
the gates. This comparison quantifies how much of the predictable
structure of untwirled circuits each kind of noise accounts for, and
which parts of the learned channels the data fix. It also separates two
errors that a readout calibration cannot tell apart: a residual excited
population at initialization, which the CZ gates propagate to their
partners, and the errors of the measurement itself.

We find that coherent errors dominate the predictions for untwirled
circuits, although they although they make up a minority of the infidelity of every gate, that the correlations that matter are confined
to the qubits connected by each gate, and that part of what the readout calibration attributes to the measurement acts before the gates.

Our work is complementary to that of Fern\'andez et
al.~\cite{Fernandez2026}, which relies on twirled data, and to that of
Kaufmann et al.~\cite{Kaufmann2025}, which targets coherent errors with
a dedicated protocol. Here the full channel is learned, so coherent,
stochastic and correlated noise can be weighed against each other on
the same data.

The rest of this paper is organized as follows.
Section~\ref{sec:background} reviews the representation of noise
channels and the LPDO. Section~\ref{sec:setup} describes the device,
the tomographic protocol and the data, and Sec.~\ref{sec:model} the
model on the hardware graph. Section~\ref{sec:training} introduces the
learning and validation protocol, including model selection and the
baseline models. Section~\ref{sec:results} presents the results, and
Sec.~\ref{sec:discussion} discusses their implications and limitations.
The appendices describe the analysis of the learned channels, the
computational cost, an ablation study of the training choices, the
readout calibration, the convergence of training, and a comparison of
the learned noise with the coherence times of the device.

\section{Background}
\label{sec:background}

\subsection{Noise channels and the Pauli transfer matrix}
\label{subsec:bg_channels}

The noise acting on an $n$-qubit system is described by a quantum
channel $\mathcal{N}$, a linear map on density matrices that is
completely positive and trace preserving (CPTP)~\cite{Nielsen2010}.
Any such map admits a Kraus decomposition,
\begin{equation}
    \mathcal{N}(\rho) = \sum_{k} K_k\,\rho\,K_k^\dagger,
    \qquad \sum_k K_k^\dagger K_k = \mathbb{I},
    \label{eq:kraus}
\end{equation}
where the completeness relation on the right is equivalent to trace
preservation.

To compare channels, we use the Pauli transfer matrix
(PTM)~\cite{Greenbaum2015}, which represents $\mathcal{N}$ as a linear
map between operators expanded in the basis of $n$-qubit Pauli
strings $\{P_i\}$,
\begin{equation}
    R_{ij} = \frac{1}{2^n}\,\mathrm{Tr}\!\left[P_i\,\mathcal{N}(P_j)\right],
    \label{eq:ptm}
\end{equation}
so that $R_{ij}$ measures how strongly the Pauli operator $P_j$ is
mapped onto $P_i$. Trace preservation fixes the first row of $R$ to
$(1,0,\ldots,0)$, so all the information about the noise is contained
in the remaining rows.

The structure of the PTM separates three qualitatively different kinds
of noise. A Pauli channel, $\mathcal{N}(\rho)=\sum_i p_i P_i \rho P_i$,
which is the form assumed by the sparse Pauli-Lindblad
model~\cite{vandenBerg2023}, maps every Pauli operator onto itself,
possibly rescaled, so its PTM is diagonal. Stochastic noise that is not
of Pauli type also departs from this form: energy relaxation, for
instance, maps the identity onto $Z$, driving every state towards
$|0\rangle$. Coherent noise, finally, arises from systematic unitary
errors, and the PTM of a unitary channel is an orthogonal matrix.

For a single qubit, the block of the PTM that acts on the non-identity
Pauli operators maps the Bloch vector of the input state, and these
contributions can be separated exactly through its polar decomposition,
$T=O\,S$, into an orthogonal matrix $O$, which for channels close to
the identity is a rotation of the Bloch sphere and describes the
coherent part of the noise, and a positive semidefinite matrix $S$,
which describes how the components of the Bloch vector are attenuated
by stochastic noise. A Pauli channel has $O=\mathbb{I}$. The same
decomposition splits the average gate infidelity $r$ of a channel into
an incoherent part $r_S$, the infidelity of the channel whose block is
$S$, that is, with the rotation $O$ undone, and a coherent part
$r-r_S$, which for a single qubit is exactly the infidelity that an
ideal unitary correction would remove. For several qubits, $O$ need not
correspond to a unitary, and the separation is an operational
definition, in which $r-r_S$ bounds from above what a unitary
correction can remove. This decomposition is the basis of the analysis
of the learned channels described in Appendix~\ref{app:components}.

Finally, an ideal entangling gate such as the CZ gate also mixes Pauli
operators by itself, so off-diagonal structure only signals noise once
the action of the ideal gate has been removed, which in this work is
done by construction, as described in
Sec.~\ref{subsec:model_residual}.

Coherent and stochastic errors also differ in how they enter the
quantities used to characterize gates. For a single qubit, a coherent
rotation by an angle $\theta$ and a Pauli error with probability $p$
give average gate infidelities of $\tfrac{2}{3}\sin^2(\theta/2)\simeq
\theta^2/6$ and $2p/3$, respectively. Their effect on the probability
of a measurement outcome, however, is of order $\theta$ for the
rotation and of order $p$ for the Pauli error. At equal infidelity,
$p=\theta^2/4$, the coherent error therefore shifts the outcome
probabilities by a factor of order $1/\theta$ more than the stochastic
one. A rotation of $0.1$~rad, for instance, has an infidelity of
$1.7\times10^{-3}$, comparable to the reported error of a CZ gate, but
shifts the outcome probabilities by up to $0.05$, about twenty times more
than a Pauli error of the same infidelity. Metrics based on the
infidelity, such as those obtained by randomized benchmarking, thus
underestimate the impact of coherent errors on the prediction of
circuit outcomes, a known limitation~\cite{Sanders2016} that randomized
compiling removes by converting these errors into stochastic noise, as
demonstrated on superconducting hardware~\cite{Hashim2021}.

\subsection{Locally purified density operators}
\label{subsec:bg_lpdo}

\begin{figure*}[t]
\centering
\includegraphics[width=\textwidth]{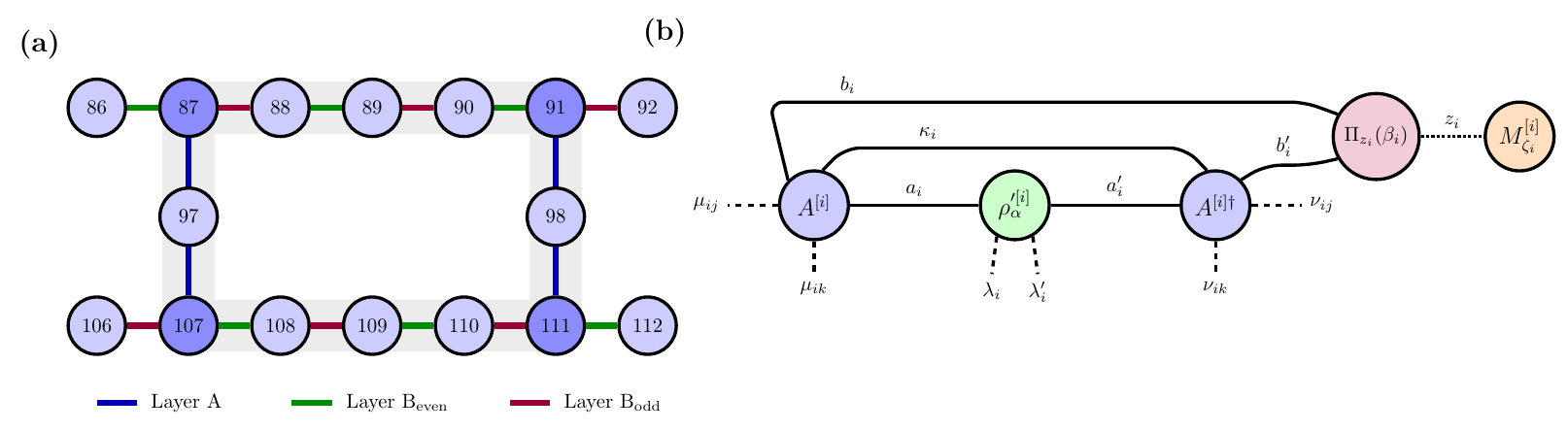}
\caption{(a)~The 16-qubit subgraph of the IBM Quantum System Two studied
in this work, with the three layers of CZ gates characterized
(Layer~A, B$_\text{even}$ and B$_\text{odd}$). Darker nodes mark the
qubits with three neighbors, and the shaded path the closed cycle of
twelve qubits. (b)~Contribution of a single qubit $i$ to the probability
of a measurement outcome. The input state $\rho'^{[i]}_\alpha$ is
connected to the local tensor of the channel $A^{[i]}$ and its conjugate
$A^{[i]\dagger}$, which share the Kraus index $\kappa_i$ and carry one
bond index per neighbor ($\mu_{ij},\mu_{ik}$ and $\nu_{ij},\nu_{ik}$).
The outputs $b_i$ and $b'_i$ are closed by the ideal projector
$\Pi_{z_i}(\beta_i)$, which leaves a classical index $z_i$ that is
contracted with the row of the readout matrix $M^{[i]}$ corresponding
to the observed outcome $\zeta_i$. Dashed lines are open indices
connecting to neighboring qubits.}
\label{fig:setup}
\end{figure*}

Representing a general $n$-qubit channel requires a number of
parameters that grows as $16^n$, which rules out any direct
representation beyond a few qubits. Tensor networks reduce this cost
by factorizing the channel into local tensors, one per qubit, connected
by bond indices whose dimension $\chi_b$ controls how much correlation
between qubits the network can describe. Among tensor network
representations, the locally purified density
operator~\cite{Werner2016} (LPDO) guarantees complete positivity by
construction, which makes it suited to learning noise
channels~\cite{Torlai2023,Mangini2024}.

In an LPDO representation of a channel, each qubit $i$ carries a tensor
$A^{[i]}$ with an input index $a_i$ and an output index $b_i$, both of
dimension 2, and a Kraus index $\kappa_i$ of dimension $\chi_\kappa$.
In addition, it carries one bond index of dimension $\chi_b$ for each
neighbor $j$ of $i$ in a given connectivity graph, which we denote
$\mu_{ij}$, so that each bond is labeled by the edge it represents
rather than by a position along a chain. The conjugate tensors
$A^{[i]\dagger}$ carry the same structure, with input and output
indices $a'_i$ and $b'_i$ and bond indices $\nu_{ij}$, and are connected
to $A^{[i]}$ through the Kraus index, as shown in
Fig.~\ref{fig:setup}(b).

For a fixed choice of all the Kraus indices,
$\boldsymbol{\kappa}=(\kappa_1,\ldots,\kappa_n)$, each tensor
$A^{[i]}_{\kappa_i,\boldsymbol{\mu}_{\partial i}}$ is a $2\times2$
operator from $a_i$ to $b_i$, where $\boldsymbol{\mu}_{\partial i}$
denotes the bond indices $\mu_{ij}$ of all the edges incident to $i$.
Contracting every bond index of the network, each shared by the two
qubits of its edge, yields the operator
\begin{equation}
    K_{\boldsymbol{\kappa}} = \sum_{\boldsymbol{\mu}}
    \bigotimes_{i=1}^{n} A^{[i]}_{\kappa_i,\boldsymbol{\mu}_{\partial i}},
    \label{eq:lpdo_kraus}
\end{equation}
and the channel is
\begin{equation}
    \Lambda_\theta(\rho) = \sum_{\boldsymbol{\kappa}}
    K_{\boldsymbol{\kappa}}\,\rho\,K_{\boldsymbol{\kappa}}^\dagger,
    \label{eq:lpdo_channel}
\end{equation}
where $\theta$ denotes the elements of all local tensors.

Since Eq.~\eqref{eq:lpdo_channel} has the Kraus form of
Eq.~\eqref{eq:kraus}, the channel is completely positive for any
value of $\theta$~\cite{Werner2016}. Trace preservation, in contrast,
is not guaranteed by the structure of the network, and must be imposed
during training, as described in Sec.~\ref{sec:training}.

The two dimensions of the network have a direct interpretation. The
Kraus dimension controls how far the channel can depart from a unitary
one: with $\chi_\kappa=1$ there is a single Kraus operator, so a
trace-preserving LPDO describes a purely coherent, unitary process,
and only approximately so when trace preservation is imposed as a
penalty, as in this work. The bond dimension controls correlations
between qubits: with $\chi_b=1$ the network factorizes, and the channel
is a product of independent single-qubit channels. Finite dimensions
also restrict the channel in two ways. Correlations between qubits that
are not neighbors in the graph are carried only through the bonds, and
the channel on a group of $m$ qubits has a Kraus rank of at most
$\chi_\kappa^m$, whereas a general channel on them can reach $4^m$.
Comparing configurations that differ in these dimensions therefore
tests whether the noise contains a stochastic component and whether it
correlates neighboring qubits, which is the basis of the model
selection of Sec.~\ref{subsec:model_selection}.

In the work of Torlai et al.~\cite{Torlai2023} and Mangini et
al.~\cite{Mangini2024}, the connectivity graph was a chain, with each
tensor carrying at most two bond indices. Fern\'andez et
al.~\cite{Fernandez2026} have recently used the square lattice of a
superconducting processor, with networks of up to ten qubits trained
on Pauli-twirled data, readout errors included through detector
tomography, and the channel cut into sublayers between groups of
qubits. In Sec.~\ref{sec:model}, we construct an LPDO whose graph is
the heavy-hex connectivity of the hardware itself.

\section{Experimental setup and data}
\label{sec:setup}

\subsection{Device, subgraph and CZ layers}
\label{subsec:device}

All experiments were carried out on the IBM Quantum System Two
installed at the Basque Quantum Center in Donostia-San Sebasti\'an,
accessed as the backend \texttt{ibm\_basquecountry}. The system is
based on a 156-qubit Heron~r2 processor, whose qubits are connected
following the heavy-hex topology~\cite{Chamberland2020}, in which every
qubit has at most three neighbors. Its native gate set consists of the
two-qubit CZ gate together with the single-qubit gates $\sqrt{X}$,
$R_Z$ and $X$.

We study the 16-qubit subgraph shown in Fig.~\ref{fig:setup}(a),
formed by two rows of seven qubits, Q86 to Q92 and Q106 to Q112,
connected through Q97 and Q98. The subgraph contains a closed cycle of
twelve qubits, the smallest loop of the heavy-hex lattice, which no
mapping onto a chain can represent without a bond that carries the
correlations around the whole cycle, together with qubits of every
degree that the lattice contains: Q87, Q91, Q107 and Q111 have three
neighbors within the subgraph, the four qubits at the ends of the rows
have one, and the remaining eight have two.

Since two-qubit gates are the dominant source of error in
superconducting processors, we characterize the noise of layers of CZ
gates, and treat the single-qubit gates as part of the state
preparation and measurement. The sixteen connections of the subgraph
are covered by three layers. Layer~A contains the four vertical CZ
gates, connecting Q87 and Q107 through Q97, and Q91 and Q111 through
Q98. Layers B$_\text{even}$ and B$_\text{odd}$ contain the horizontal
CZ gates, alternating along each row, so that every qubit takes part in
at most one gate of each of these two layers. Layer~A, in contrast, is
not a set of disjoint gates, since Q97 and Q98 each take part in two of
them, and its connected components are two chains of three qubits
rather than pairs. The transpiled circuits execute it in two
consecutive steps, first the gates between Q87 and Q97 and between Q91
and Q98, and then those between Q97 and Q107 and between Q98 and Q111,
so that the layer lasts as long as two CZ gates. Since CZ
gates commute, the ideal action of the layer does not depend on this
order. The CZ gates last 68~ns, except that between Q109 and Q110,
which lasts 84~ns, and single-qubit gates 32~ns, so the layers last
136, 84 and 68~ns for A, B$_\text{even}$ and B$_\text{odd}$. Each
layer is characterized as an independent noise channel, following the
protocol described below.

\subsection{Tomographic protocol}
\label{subsec:protocol}

Each tomographic setting consists of an input state and a measurement
basis chosen independently for every qubit. The input states are
drawn from a symmetric informationally complete (SIC) set of four
single-qubit states,
\begin{equation}
    |\psi_0\rangle = |0\rangle, \qquad
    |\psi_k\rangle = \cos\tfrac{\vartheta}{2}\,|0\rangle
    + e^{i\varphi_k}\sin\tfrac{\vartheta}{2}\,|1\rangle,
    \quad k=1,2,3,
    \label{eq:sic}
\end{equation}
with $\vartheta = 2\arccos(1/\sqrt{3})$ and
$\varphi_k \in \{2\pi/3,\, 4\pi/3,\, 0\}$, which point to the
vertices of a regular tetrahedron on the Bloch sphere. This orientation
includes $|0\rangle$ in the set, so one of the four states requires no
preparation gate. The measurement bases are the three Pauli bases
$X$, $Y$ and $Z$, implemented by a single-qubit rotation before a
measurement in the computational basis. A setting is therefore
specified by a string of input states
$\boldsymbol{\alpha}=(\alpha_1,\ldots,\alpha_{16})$ and a string of
bases $\boldsymbol{\beta}=(\beta_1,\ldots,\beta_{16})$, and each shot
returns a 16-bit outcome $\boldsymbol{\zeta}$. Each circuit consists of
the preparation of the input state, the CZ gates of the layer, and the
basis rotations followed by measurement.

Circuits were transpiled to the native gate set with
Qiskit~\cite{JavadiAbhari2024} (version 2.4.1) at optimization
level~1, using a fixed layout onto the physical qubits of the subgraph,
and were executed through \texttt{qiskit-ibm-runtime} (version 0.47.0)
with the default options of the Sampler primitive, which apply neither
dynamical decoupling nor Pauli twirling~\cite{IBMSamplerOptions}. As a
result, the measured data contain the noise of the layer as executed on
the device, including any coherent component that twirling would
otherwise convert into stochastic noise. The submitted circuits contain
no delays or barriers, and their timing is set by the device at
execution. On the qubits of the CZ gates, the preparation ends when
their gate starts and the basis rotation begins when it ends, except in
Layer~A, where two of the six qubits wait 68~ns before or after their
gate, depending on how the circuit is scheduled. On qubits that take no
part in any gate of the layer, in contrast, the transpiler merges the
preparation and the basis rotation into a single gate. During the
layer, such a qubit is therefore either still in $|0\rangle$ or already
rotated into the measurement basis, depending on whether this gate is
scheduled after or before the CZ gates. In both cases, errors along $Z$
during the layer, such as dephasing, $Z$ rotations or $ZZ$ couplings to
its neighbors, leave its measured outcomes unchanged. For the idle
qubits, the learned channel thus describes the errors of the merged
gate and those errors during the layer that are not along $Z$, rather
than the noise that a prepared state would experience. We take this
into account when comparing qubits with and without CZ gates in
Sec.~\ref{subsec:res_structure}.

For each layer, we generated 1000 settings by choosing the input state
and the basis of every qubit uniformly at random, with a fixed seed,
and collected 1000 shots per setting. The same seed was used for the
three layers, so that each setting has the same input states and bases
in all of them, and the layers differ only in the CZ gates applied.
Mangini et al.~\cite{Mangini2024} found $10^3$ settings with $10^3$
shots each sufficient to characterize a correlated brickwork layer of
depolarizing noise on up to twenty qubits in simulation, and we adopt
the same budget, $10^6$ shots per layer, whose adequacy for the noise
of our device is tested with synthetic data in
Sec.~\ref{subsec:res_synthetic}.

\subsection{Readout calibration}
\label{subsec:readout}

To separate readout errors from the noise of the layer, every job
includes a calibration block at its beginning and at its end, and, in
the control dataset described below, also at one and two thirds of the
job. Each block at the beginning or end of a job contains the states
$|0\cdots0\rangle$ and $|1\cdots1\rangle$, with 5000 shots each, and
sixteen fixed random bit patterns, with 1000 shots each, which together
make up 4.9\% of the shots of the main dataset. The intermediate blocks
of the control dataset contain eight of these patterns. From these
blocks we obtain, for every qubit $i$, the probabilities $P_i(1|0)$ and
$P_i(0|1)$ of reading the wrong outcome, measured in the same session
and conditions as the tomographic data, together with their binomial
uncertainty. Since these blocks only prepare and measure, the
probability $P_i(1|0)$ obtained in this way also includes any residual
population of the excited state at the start of the circuit, which they
cannot distinguish from a readout error. We return to this in
Sec.~\ref{subsec:res_init}. The execution records of the jobs show that
the states $|0\cdots0\rangle$ and $|1\cdots1\rangle$ of all blocks were
run at the beginning of each job, while the bit patterns were run at
the position of their block, so we use the patterns alone to measure
how readout changes during a job.

We model readout as independent across qubits, with a $2\times2$
confusion matrix
\begin{equation}
    M^{[i]} =
    \begin{pmatrix}
        1-P_i(1|0) & P_i(0|1) \\
        P_i(1|0) & 1-P_i(0|1)
    \end{pmatrix}
    \label{eq:readout}
\end{equation}
per qubit, which is kept fixed during training. Each dataset is
analyzed with the matrices measured in its own session. In the main
dataset, they are averaged over the six calibration blocks of its three
jobs, and in the control dataset, they are obtained from all the shots
of its four calibration blocks, pooled. Since the uniform states of every block were executed at the beginning
of the job, these matrices weight its beginning more heavily, an effect
bounded by the drift of the readout during the jobs
(Sec.~\ref{subsec:res_readout}).

This product model neglects correlated readout errors, an assumption
we test with the same calibration data through three checks: whether
the readout error of a qubit depends on the state prepared on each of
its neighbors, whether simultaneous errors on neighboring pairs exceed
the rate predicted by the product model, and whether the distribution
of the number of errors per shot agrees with that prediction. On
simulated data, these checks produce no false positives when readout is
independent, with a maximum $|z|=2.5$ over 80 tests, and detect a
correlation injected between two neighbors with $z \gtrsim 30$. Their
outcome on the hardware data, together with the drift of the readout
during the jobs, is reported in Sec.~\ref{subsec:res_readout}, and the
readout errors of every qubit in Appendix~\ref{app:readout}.

\subsection{Datasets}
\label{subsec:datasets}

The main dataset consists of the 1000 settings per layer described
above, collected in a single session in one job per layer. The job of
each layer lasted 15 to 16 minutes, between its calibration blocks, and
executed the circuits in the order in which the settings were
generated, in batches of about 100 circuits. For each layer, the
settings are split into 800 for training, spread uniformly over the
job, and 200 held out. Of the latter, the 100 executed first form the
validation set, used to decide when training has converged and to
select the model configuration, and the 100 executed last form the test
set, used only for the final comparison of models, with no choice made
on them. Since the three layers share the same settings, their
validation and test sets are also the same, and the three layers are
not independent replicates of these comparisons. Validation and test therefore correspond to the first and second
halves of the job, separated by about 8~minutes, while the training
settings cover the whole job. We find no drift of the device during
the jobs (Sec.~\ref{subsec:res_stability}).

A control dataset was collected in a later session, after a
recalibration of the device, to test the stability of the learned
noise and to isolate errors that a single layer cannot separate from
the noise of the gates. It was executed as a single job, so that all
its circuits share the same calibration of the device. Its circuits
were shuffled with a fixed seed, so that any drift during the job
affects every block equally, and circuits that apply a single layer
are identical, gate by gate, to those of the main dataset.

The control dataset contains three blocks analyzed in this work. A
control block repeats the 100 validation settings of Layer~A from the
main dataset, which measures how the noise changes between
calibrations. An empty-layer block applies the same settings without
any CZ gate, with a barrier between the preparation and the basis
rotation, and therefore isolates the errors of the single-qubit gates
used for state preparation and measurement. A dressed readout
calibration applies each of the three layers between the preparation
of computational basis states and the measurement. Since the CZ gate
only adds phases to these states, its ideal outcomes coincide with
those of the ordinary calibration, and any difference reveals bit-flip
errors induced by the layer.

\section{Model}
\label{sec:model}

\subsection{Locally purified density operator on the hardware graph}
\label{subsec:model_lpdo}

We represent the noise channel of each layer by an LPDO, as introduced
in Sec.~\ref{subsec:bg_lpdo}, whose connectivity graph is the 16-qubit
subgraph of Fig.~\ref{fig:setup}(a) itself. Each qubit $i$ carries a
tensor $A^{[i]}$ with one bond index of dimension $\chi_b$ for each of
its $d_i$ neighbors in the subgraph, together with a Kraus index of
dimension $\chi_\kappa$ and the input and output indices of
dimension 2,
\begin{equation}
    A^{[i]} \in \mathbb{C}^{\,\overbrace{\chi_b\times\cdots\times\chi_b}^{d_i}
    \times\, \chi_\kappa \times 2 \times 2},
    \label{eq:tensor_shape}
\end{equation}
with one factor $\chi_b$ for each of its $d_i$ bond indices.

The number of bond indices therefore follows the degree of the qubit,
from one at the ends of the rows to three at Q87, Q91, Q107 and Q111,
and the closed cycle of the subgraph is represented by bonds between
nearest neighbors only, rather than by the long-range bonds that would
appear if the graph were mapped onto a chain. Since each local tensor has $4\chi_\kappa\chi_b^{\,d_i}$
complex elements, the fraction of parameters held by the degree-three
qubits is $\chi_b^2/(1+\chi_b)^2$, which becomes the majority for
$\chi_b\geq3$. Each tensor is stored as two real arrays, its real and
imaginary parts, so that it can be optimized with standard
gradient-based methods.

\subsection{Residual formulation}
\label{subsec:model_residual}

The noisy process implemented by a layer can be written as
$\mathcal{E} = \Lambda \circ \mathcal{U}$, where $\mathcal{U}$ is the
ideal unitary action of its CZ gates and $\Lambda$ is the noise.
Following Mangini et al.~\cite{Mangini2024}, rather than learning
$\mathcal{E}$ as a whole, we exploit the fact that $\mathcal{U}$ is
known exactly. The ideal layer is applied classically to each input
state, $\rho'_{\boldsymbol\alpha} =
\mathcal{U}(\rho_{\boldsymbol\alpha})$, and the LPDO is trained to
reproduce the data from $\rho'_{\boldsymbol\alpha}$, so that the
learned channel $\Lambda_\theta$ describes the noise of the layer
alone. A noiseless layer then corresponds to $\Lambda_\theta$ being
the identity channel, which provides a natural starting point for
training, as discussed in Sec.~\ref{sec:training}, and allows the
learned channel to be analyzed directly, without having to separate
the noise from the action of the gates. A comparison with learning
$\mathcal{E}$ directly is given in Appendix~\ref{app:ablation}.

Since $\Lambda_\theta$ acts after the ideal layer, an error that occurs
before or during a gate enters it conjugated by the gate. A rotation
of qubit $i$ about $Y$ before a CZ with qubit $j$, for instance,
appears in $\Lambda_\theta$ as a rotation generated by $Y_iZ_j$,
since $\mathrm{CZ}\,(Y_i)\,\mathrm{CZ} = Y_iZ_j$, and a relaxation of
qubit $i$ before the gate acquires a factor $Z_j$ in the same way.
Rotations about $Z$ and dephasing commute with the CZ gate and are not
affected. Two-body terms of $\Lambda_\theta$ in the pairs that share a
gate can therefore originate from local errors of one of its qubits,
and we test this possibility explicitly in
Sec.~\ref{subsec:res_prediction}.

Constructing $\rho'_{\boldsymbol\alpha}$ is efficient because the
input states are pure product states and the CZ gates of a layer act on
small, disjoint groups of qubits. For a pair of qubits connected by a
CZ gate, as in the B layers, the two-qubit state vector after the gate
is split into two local factors by a singular value decomposition,
which is exact since its Schmidt rank is at most two. The same holds
for the two chains of three qubits of Layer~A, which are brought into
the form of a three-site matrix product state by two successive
decompositions. Since $\rho'_{\boldsymbol\alpha}$ is a density matrix
and not a state vector, each local factor is converted into a local
tensor $\rho'^{[i]}_{\boldsymbol\alpha}$ with separate bond indices on
the ket and on the bra side, denoted $\lambda_i$ and $\lambda'_i$ in
Fig.~\ref{fig:setup}(b). Merging both into a single shared index would
discard the coherences of the state.

\subsection{Readout and outcome probabilities}
\label{subsec:model_readout}

A measurement in the bases $\boldsymbol\beta$ with ideal outcome
$\boldsymbol z \in \{0,1\}^{16}$ corresponds to the projector
\begin{equation}
    \Pi_{\boldsymbol z}(\boldsymbol\beta) = \bigotimes_{i=1}^{16}
    V_{\beta_i}^\dagger\,|z_i\rangle\langle z_i|\,V_{\beta_i},
    \label{eq:projector}
\end{equation}
where $V_{\beta_i}$ is the rotation that maps basis $\beta_i$ onto the
computational basis. The outcome recorded by the device, however, may
differ from $\boldsymbol z$ because of readout errors. With the product
readout model of Sec.~\ref{subsec:readout}, the probability that the
model assigns to an observed outcome $\boldsymbol\zeta$ is
\begin{equation}
    p_\theta(\boldsymbol\zeta\,|\,\boldsymbol\alpha,\boldsymbol\beta)
    = \sum_{\boldsymbol z} \left( \prod_{i=1}^{16}
    M^{[i]}_{\zeta_i z_i} \right)
    \mathrm{Tr}\!\left[ \Lambda_\theta(\rho'_{\boldsymbol\alpha})\,
    \Pi_{\boldsymbol z}(\boldsymbol\beta) \right].
    \label{eq:outcome_probability}
\end{equation}
Since the readout matrix factorizes over qubits, the sum over
$\boldsymbol z$ can be carried out site by site. Each qubit contributes
the effective measurement operator
$\tilde\Pi^{[i]}_{\zeta_i} = \sum_{z_i} M^{[i]}_{\zeta_i z_i}
V_{\beta_i}^\dagger|z_i\rangle\langle z_i|V_{\beta_i}$, so that
including readout does not change the structure or the cost of the
contraction. Fig.~\ref{fig:setup}(b) shows the resulting local
contribution of a single qubit.

With $M^{[i]}$ fixed from the calibration data, the readout errors are
attributed to the measurement rather than to the learned channel. The
learned channel, in turn, also contains the errors of the single-qubit
gates that prepare the input states and rotate the measurement bases,
which cannot be separated from it with data from a single layer. These
gates differ between settings, since $|0\rangle$ and the $Z$ basis
require none, whereas $\Lambda_\theta$ is a single channel for all of
them. It therefore describes an average of these errors over settings
and cannot represent their dependence on the setting. Their size is
measured independently with the empty-layer block of the control
dataset (Sec.~\ref{subsec:datasets}), which applies the settings of
Layer~A without any CZ gate. Errors at initialization are not modeled
either. A residual population of the excited state at the start of the
circuit enters the readout matrices as part of $P_i(1|0)$
(Sec.~\ref{subsec:readout}), while on the qubits with CZ gates it also
propagates through the gates to their partners, an effect that the LPDO
can only absorb as non-unital and correlated terms of the learned
channel. We test this possibility in Sec.~\ref{subsec:res_init}.

\subsection{Contraction and computational implementation}
\label{subsec:model_contraction}

Evaluating Eq.~\eqref{eq:outcome_probability} requires contracting the
input state, the 16 tensors $A^{[i]}$, their conjugates and the
measurement operators into a single number. Since the graph is not a
chain, the contraction cannot follow a fixed left-to-right sweep, and
we rely on \texttt{opt\_einsum}~\cite{Smith2018} to find an efficient
contraction order for the network.

Every edge of the graph is assigned a pair of labels, one for the bond
index $\mu_{ij}$ of the tensors $A^{[i]}$ and $A^{[j]}$ and one for
the bond index $\nu_{ij}$ of their conjugates, and the bonds of
$\rho'_{\boldsymbol\alpha}$ receive a separate set of labels, so that
the same routine handles any connectivity. Since the shapes of all
tensors are fixed for a given configuration $(\chi_b,\chi_\kappa)$,
the contraction order is computed once and reused throughout training.
Its cost is dominated by the degree-three qubits, where the bond
indices of $A^{[i]}$ and $A^{[i]\dagger}$ together contribute a factor
$\chi_b^{6}$, against $\chi_b^{2}$ at the ends of the rows.

The model is trained on a GPU, where each contraction call carries a
fixed overhead that dominates the cost of contracting tensors as small
as these. Evaluating one shot at a time would require thousands of
small calls per epoch. However, all the shots of a setting share the
same input state and the same bases, and differ only in the observed
outcome. We therefore add to the measurement operators an index running
over the shots of a setting, which is carried through the contraction
without being summed, so that the probabilities of all of them are
obtained from a single call. This shot vectorization reduces the number
of calls by two orders of magnitude, and the time per epoch by more
than one order of magnitude on an NVIDIA T4 GPU. As a result, the cost
of training grows only mildly with the size of the model up to
$\chi_b=6$. At $\chi_b=8$, in contrast, the intermediate tensors at the
degree-three qubits exceed the memory of the GPU with batches of 10
settings, and with a single setting per batch an epoch takes about half
an hour, which sets the practical limit of the bond dimension in this
work, as detailed in Appendix~\ref{app:cost}.

\section{Learning and validation protocol}
\label{sec:training}

\subsection{Loss function}
\label{subsec:loss}

Following Torlai et al.~\cite{Torlai2023} and Mangini et
al.~\cite{Mangini2024}, the parameters $\theta$ are optimized by
maximizing the likelihood of the observed shots. For a set of shots
$\{(\boldsymbol\alpha_m,\boldsymbol\beta_m,\boldsymbol\zeta_m)\}_{m=1}^N$,
the data term of the loss is
\begin{equation}
    D_{KL}(\theta) = -\frac{1}{N}\sum_{m=1}^{N}
    \log p_\theta(\boldsymbol\zeta_m\,|\,\boldsymbol\alpha_m,
    \boldsymbol\beta_m),
    \label{eq:dkl}
\end{equation}
with $p_\theta$ given by Eq.~\eqref{eq:outcome_probability}. Strictly
speaking, this is the cross-entropy between the empirical distribution
of the outcomes and the model. It differs from the Kullback-Leibler
divergence by the entropy of the empirical distribution, which does not
depend on $\theta$, so minimizing either quantity is equivalent, and we
keep the notation $D_{KL}$ of Mangini et al.~\cite{Mangini2024}. As a
reference for the scale of its values, a model that assigns the same
probability to all $2^{16}$ outcomes gives $16\ln2\approx11.09$~nats
per shot. To avoid divergences, probabilities are bounded from below
by $10^{-10}$.

The LPDO is completely positive by construction but not necessarily
trace preserving. We therefore add a penalty term adapted from Mangini
et al.~\cite{Mangini2024},
\begin{equation}
    \mathcal{L}(\theta) = D_{KL}(\theta) + \eta\,\delta_\text{TP}(\theta),
    \qquad
    \delta_\text{TP}(\theta) = \frac{\left\| X_\theta - \mathbb{I}
    \right\|_F^2}{2^{n/2}},
    \label{eq:loss}
\end{equation}
with $\eta=1.2$ and $n=16$. Here $X_\theta$ is the operator obtained by
tracing out the output indices of the channel, which equals the
identity if and only if $\Lambda_\theta$ is trace preserving. Unlike
Ref.~\cite{Mangini2024}, we use the squared norm. The penalty is then
smooth at the trace-preserving point, and it can be evaluated without
building $X_\theta$, which acts on the full $2^{16}$-dimensional input
space. Expanding the norm as
$\mathrm{Tr}(X_\theta^2)-2\,\mathrm{Tr}(X_\theta)+2^n$, both traces
are obtained by contracting small tensor networks made of the local
tensors alone. For $\mathrm{Tr}(X_\theta)$, every output is closed with
the identity and the identity is fed to every input, while
$\mathrm{Tr}(X_\theta^2)$ connects two copies of this network through
their input indices.

The value $\eta=1.2$ follows Ref.~\cite{Mangini2024}. With the squared
norm used here, the penalty at convergence is below the statistical
uncertainty of the validation loss in every configuration, with
$\delta_\text{TP}\leq1.2\times10^{-3}$. The trained channels have
$\mathrm{Tr}[\Lambda_\theta(\rho'_{\boldsymbol\alpha})]$ between 1.0008
and 1.0023 over the validation and test settings, almost entirely a
global scale, $R_{00}=1.0016$, with a part that depends on the input
below $0.8\times10^{-3}$ (Appendix~\ref{app:convergence}). Since the
probabilities used for evaluation are normalized by this trace, it does
not affect the comparison between models.

\subsection{Initialization and optimization}
\label{subsec:optimization}

Each tensor is initialized so that the channel is exactly the identity.
All its entries are set to zero except those with every bond index and
the Kraus index equal to zero, which form a $2\times2$ identity between
the input and output indices. Gaussian noise is then added to the real
and imaginary parts of every entry, with standard deviation
$0.1/\sqrt{N_\text{par}}$, where $N_\text{par}$ is the total number of
real parameters, so that the perturbation has a total Frobenius norm of
about 0.1 regardless of the size of the model. In the residual
formulation of Sec.~\ref{subsec:model_residual}, this initial model is
the noiseless layer. It is trace preserving up to the perturbation, and
its loss is already close to that of the ideal circuit. Since the noise
of current hardware is weak, the learned channel is expected to remain
close to the identity. This initialization therefore starts the
optimization near the solution and leaves the model only the residual
noise to learn. Starting instead from random tensors, as in Mangini et
al.~\cite{Mangini2024}, requires a preliminary stage to restore trace
preservation. Training then takes about twice as many epochs and
converges to a loss higher by $1.6\times10^{-3}$~nats, about a quarter
of the total improvement of the LPDO, as shown by the ablation study
of Appendix~\ref{app:ablation}.

The parameters are optimized with Adam~\cite{Kingma2015}, with an
initial learning rate of $2\times10^{-3}$, gradient clipping at a
global norm of 1, and batches of 10 training settings, which gives 80
updates per epoch. To reduce the cost of each update, the loss of a
setting is estimated from 150 shots drawn with replacement from its
1000 measured shots. These are drawn anew at every epoch, so that over
training the model is exposed to all the shots of each setting. This
improves the validation loss slightly but significantly with respect to
a fixed subsample (Appendix~\ref{app:ablation}).

\subsection{Convergence criterion}
\label{subsec:convergence}

Convergence is assessed on the 100 validation settings, using all 1000
shots of each. Since the goal is to predict the outcomes of new
settings, and the shots of a setting share the same input state and
bases and are therefore not independent, the setting, and not the shot,
is the unit of sampling. For this evaluation, the probability of every
outcome is normalized by
$\mathrm{Tr}[\Lambda_\theta(\rho'_{\boldsymbol\alpha})]$, obtained by
closing every output with the identity, so that a violation of trace
preservation cannot artificially improve the score. For each validation
setting $s$, let $\ell_s(\theta)$ be the mean negative log-likelihood
of its shots. Every 5 epochs, the model at epoch $t$ is compared with
the one at epoch $t-W$, with $W=20$, through the paired differences
$\Delta_s = \ell_s(\theta_{t-W}) - \ell_s(\theta_t)$ and the statistic
\begin{equation}
    z = \frac{\bar\Delta}{\sigma_\Delta/\sqrt{N_s}},
    \label{eq:paired_z}
\end{equation}
where $\bar\Delta$ and $\sigma_\Delta$ are the mean and standard
deviation of $\Delta_s$ over the $N_s=100$ settings. This is a paired $t$ statistic with $N_s-1=99$ degrees of freedom. It
treats the trained models as fixed, so differences between
configurations are interpreted against the variability between
independent trainings (Sec.~\ref{subsec:model_selection}). If the improvement
is not significant, $z<2$, or is smaller than $10^{-3}$~nats, the
learning rate is halved, and the comparison is only resumed once $W$
epochs have passed since the last change. Training stops when this
condition is met again at the minimum learning rate of $10^{-5}$,
reached after at most eight reductions, and the model with the best
validation loss is kept. At that point we also check that the
contribution of the penalty, $\eta\,\delta_\text{TP}$, is below the
statistical uncertainty of the validation loss. As a safeguard,
training is capped at 600 epochs, a limit that no configuration of the
model selection grid reached. Because the comparison is paired over the
same settings, it is far more sensitive than a comparison of two
averages. The criterion is identical for all configurations.

The absolute threshold of $10^{-3}$~nats is larger than the
differences between the best configurations, and in practice it
triggers a reduction of the learning rate at almost every check. The
schedule thus acts as an annealing, and training ends after 185 to 205
epochs for all configurations. At that point, the validation loss of
most configurations is still decreasing, but by less than the
variability between independent trainings
(Appendix~\ref{app:convergence}). We verified that this does not limit
the selected models. Retraining the leading configurations of Layer~A
with the significance test alone made training last 1.4 to 1.7 times
longer, and changed the validation loss by at most
$1.7\times10^{-4}$~nats, in either direction, comparable to the
variability between independent trainings.

\subsection{Model selection}
\label{subsec:model_selection}

The bond and Kraus dimensions of the LPDO have a direct physical
meaning, as discussed in Sec.~\ref{subsec:bg_lpdo}. With
$\chi_\kappa=1$, the channel has a single Kraus operator, which trace
preservation forces to be unitary. It can therefore describe only
coherent errors, such as over-rotations or residual phases, and not
stochastic noise. With $\chi_b=1$, the channel factorizes into
independent single-qubit channels. A single-qubit channel admits a
decomposition with at most four Kraus operators, so $\chi_\kappa=4$
suffices when the qubits are independent. With bonds between them, a
larger Kraus dimension may in principle add expressive power.

On Layer~A, we train every configuration with $\chi_b\in\{1,2,4,6\}$
and $\chi_\kappa\in\{1,2,4\}$, together with
$(\chi_b,\chi_\kappa)=(6,8)$ and $(6,16)$ to test whether a larger
Kraus dimension helps. A bond dimension of $\chi_b=8$ is not
practical, as discussed in Sec.~\ref{subsec:model_contraction}. On
Layers~B$_\text{even}$ and B$_\text{odd}$, we train the configurations
that answer the same questions: $(1,4)$, a product of single-qubit
channels; $(2,1)$, a single Kraus operator; and $(2,2)$, $(2,4)$ and
$(4,2)$, to test whether the model saturates. As a product model we
use $(1,4)$ in the B layers and $(1,2)$ in Layer~A, where the two
cannot be distinguished, with a difference of
$-0.04\times10^{-3}$~nats ($z=-1.0$) on the validation settings.

Among all configurations of a layer, we take the one with the lowest
validation loss. Among those that cannot be distinguished from it with
the paired test of Eq.~\eqref{eq:paired_z}, $|z|<2$, we select the one
with the fewest parameters. The leading configurations of Layer~A are
then retrained with two additional random seeds, which change both the
initial perturbation and the order of the batches. Independent
trainings of the same configuration differ by up to
$1.5\times10^{-4}$~nats in validation loss, with paired $|z|$ of up to
2.3. We therefore regard a difference between configurations as
resolved only when it exceeds this variability as well as the
statistical threshold, and describe smaller differences as not
resolved, rather than as evidence that the configurations are
equivalent. In the B layers, each configuration was trained once, and
the differences that decide the selection are about three times this
variability. The test settings are used only for the final evaluation
of the models, and no choice was made with them.

Since the configurations include $\chi_\kappa=1$ and $\chi_b=1$, the
same comparison answers two physical questions. If a nearly unitary
model performs as well as the selected one, the learned noise is
essentially coherent, and if a product model does, no correlations
between qubits are detected at the resolution of the data.

\subsection{Baselines}
\label{subsec:baselines}

The main reference against which the LPDO is evaluated is the ideal
circuit combined with the measured readout errors, that is,
Eq.~\eqref{eq:outcome_probability} with $\Lambda_\theta$ equal to the
identity. Since the LPDO is initialized at this model, its improvement
over this baseline measures the noise of the layer that it learns
beyond readout. We do not report the ideal circuit without readout
errors as a separate baseline. It assigns zero probability to some
outcomes, for instance to a qubit prepared in $|0\rangle$ and measured
in the $Z$ basis returning 1, so its loss is dominated by the
probability floor rather than by any physical effect.

We further compare with models restricted to specific kinds of noise.
Unless stated otherwise, they act after the ideal layer and before the
basis rotations, as the LPDO does.
\begin{enumerate}
\item A sparse Pauli-Lindblad model~\cite{vandenBerg2023}, with
one-body terms on every qubit and two-body terms on every edge of the
subgraph, 192 parameters in total. Its version with one-body terms only
has 48. The basis rotations are Clifford operations, so a Pauli error
acting before them is mapped onto a Pauli operator acting before the
measurement in the computational basis. Its $X$ and $Y$ components
flip the corresponding bits, and its $Z$ components have no effect.
The outcome distribution of a setting is therefore the ideal one
convolved with a distribution of bit flips, which is computed exactly
over the $2^{16}$ outcomes through a Walsh-Hadamard transform.
\item An arbitrary single-qubit unitary on every qubit, with three
angles each, 48 parameters in total. This model describes coherent
errors alone, without correlations.
\item The combination of these unitaries with the one-body Pauli
channel, with 96 parameters.
\item A model in which the same combination of a single-qubit unitary
and a one-body Pauli channel acts on every qubit both before and after
the ideal layer, 192 parameters in total. Since an error before the CZ
gates reaches the output conjugated by them, as discussed in
Sec.~\ref{subsec:model_residual}, this model contains two-body terms
within each CZ pair that originate from local errors alone. It tests
whether the correlations learned by the LPDO can be explained in this
way, and we refer to it as the sandwich model. In Layer~A, which is executed in two steps (Sec.~\ref{subsec:device}),
we also test a variant with an additional unitary and one-body Pauli
channel on Q97 and Q98 between the two steps, since an error at that
point acts only through the second step.
\item The unitaries with one-body Pauli noise of model~3, together with
a probability $p_i$ for each qubit to start the circuit in $|1\rangle$
rather than $|0\rangle$, 16 additional parameters in total. Since the
calibration blocks cannot distinguish this error from a readout error
(Sec.~\ref{subsec:readout}), the readout errors of the model are
reduced accordingly, so that it still reproduces the calibration data.
This model tests whether part of what the calibration attributes to
readout occurs instead at initialization, before the CZ gates.
\item A product of general channels, one for each connected component
of the layer: each chain of three qubits, each pair connected by a CZ
gate, and each isolated qubit. For a component of dimension $d$, the
channel is given by $d^2$ Kraus operators, obtained as the $d\times d$
blocks of the isometry $V(V^\dagger V)^{-1/2}$, where
$V\in\mathbb{C}^{d^3\times d}$ is unconstrained. The channel is
therefore completely positive and trace preserving by construction,
without constraints or penalty terms. It can represent any noise within
a component, coherent or not, but no correlation between different
components. Of the $2d^4$ real parameters of each component, $d^4-d^2$ are
independent, the rest being the unitary freedom of the Kraus
representation and the scale removed by the normalization. This gives
8\,184 independent real parameters for Layer~A and 1\,488 for the B
layers, out of 16\,704 and 3\,200 in the parametrization. Not all of
them are fixed by the data. With random product settings, a row of the
transfer matrix of a component is constrained only by the settings
whose bases match its output Pauli operator, through the distinct
input states among them. With the 800 training settings, this fixes
the channels of the pairs of the B layers completely, but only 62\% of
the directions of a general channel on three qubits, so that the
training data constrain linearly 5\,120 of the 8\,184 parameters of
Layer~A.

\end{enumerate}
Since all these models act independently on each connected component of
the layer, or factorize over qubits in the Pauli basis, their outcome
distributions are computed exactly. All of them are fitted to the same
training data, with the same readout matrices and likelihood, using all
the shots of each setting. Models 1 to 4 are fitted with a quasi-Newton
optimizer (L-BFGS) run until the loss no longer changes. Model 5 is initialized at the fitted solution of model 3, and the
validation settings were used to stop its optimization. Refitting it
from three random starting points until convergence gives the same
training, validation and test losses to within $10^{-7}$~nats, and the
same extracted quantities to within $10^{-5}$ of their values, so the
stopping criterion does not affect the comparison. This agreement does
not mean that the directions left free by the data are determined by
them: the fitted channels lie on the boundary of the completely
positive set, with Choi matrices of rank 7 and 8 out of 64 for the two
chains, and complete positivity fixes those directions. The quantities
extracted from this model in these directions therefore reflect this
implicit constraint as well as the data, a point we return to in
Sec.~\ref{sec:discussion}.

Finally, we compare against the noise model that the calibration data
of the manufacturer predict, built with Qiskit
Aer~\cite{JavadiAbhari2024} from the device properties reported for
each job. This model applies a depolarizing error and thermal
relaxation, with the reported $T_1$ and $T_2$, during every gate, but
contains no coherent errors, no noise during idle periods and no
crosstalk between simultaneous gates. Its readout is replaced by the
matrices measured in the session. Its noise acts locally on each gate
and does not couple qubits that belong to different connected
components of the CZ layer. The full 16-qubit outcome distribution
therefore factorizes into a product of exact density-matrix simulations
over these components, and we can evaluate the model on the full
distribution, with the same metric as the other baselines. No parameter
of this model is fitted to our data. All baselines are evaluated on the
same test settings as the LPDO, through the paired test of
Eq.~\eqref{eq:paired_z}. We refer to it as the IBM model.

\section{Results}
\label{sec:results}

Unless stated otherwise, the results of this section refer to the main
dataset. Models are compared through the mean negative log-likelihood
per shot, $D_{KL}$, on the validation or test settings. We report
improvements as $\Delta$, the decrease in $D_{KL}$ with respect to a
reference model, so that positive values mean a better prediction,
together with the paired statistic $z$ of Eq.~\eqref{eq:paired_z}. The
test settings are used only for the final evaluation of the models, in
Secs.~\ref{subsec:res_prediction} and~\ref{subsec:res_product}, and no
choice was made with them.

\subsection{Readout errors}
\label{subsec:res_readout}

The readout errors measured within each job of the main dataset range
from $0.01\%$ to $2.5\%$ for $P_i(1|0)$ and from $0.45\%$ to $3.5\%$
for $P_i(0|1)$, with binomial uncertainties below $0.1\%$. Measured
with the bit patterns of the calibration blocks, which are the only
part of them executed at the end of each job, they change between the
beginning and the end of the job by at most 0.4 percentage points, in
$P(1|0)$ of Q91 and $P(0|1)$ of Q108, while the idle qubits show no
drift within the jobs (Appendix~\ref{app:readout}). In the control
dataset, the readout does not drift either: between its first and last
calibration blocks, only one of the 32 changes exceeds twice its
uncertainty, $+0.23\pm0.11$ percentage points in $P(1|0)$ of Q90, as
expected by chance, none exceeds three times, and no qubit drifts
monotonically over the four blocks.

The readout must nevertheless be calibrated in the same session as the
data. The values reported by the manufacturer for the same qubits
differ appreciably for some of them, the largest discrepancy being
found in Q91, with $P(1|0)=2.5\%$ and $P(0|1)=3.5\%$ measured in the
session against $0.24\%$ and $0.85\%$ reported. Within the IBM model of
Sec.~\ref{subsec:baselines}, replacing the measured readout matrices by
the reported ones worsens the prediction by $4.2$ to
$6.0\times10^{-3}$~nats per shot, depending on the layer. The LPDO is
equally sensitive. Evaluated on the test settings with the readout
matrices of the control session instead of its own, the selected
models lose $3.2$ to $4.3\times10^{-3}$~nats per shot ($z$ between 5.6
and 8.0), which in Layer~A is 61\% of the improvement of the LPDO over
the ideal circuit with readout. Part of this sensitivity comes from an
error at initialization that the calibration includes in $P(1|0)$ and
that changes between sessions (Sec.~\ref{subsec:res_init}): in the
control session, $P(1|0)$ of Q91 had dropped to $0.25\%$.

None of the three tests of Sec.~\ref{subsec:readout} detects
correlated readout errors. The readout error of a qubit does not depend
on the state prepared on any of its neighbors, with a maximum $|z|=2.6$
over 64 tests. Simultaneous errors on neighboring pairs occur at the
rate predicted by the product model, with a maximum $|z|=2.3$ over 16
pairs. The distribution of the number of errors per shot also agrees
with that prediction, for instance with 959 shots with two errors
against 918 expected out of about $1.6\times10^5$. The product model of
Eq.~\eqref{eq:readout} is therefore adequate at the resolution of the
calibration data.

The dressed readout calibration of the control dataset, measured in a
later session, shows that the layers themselves induce few bit-flip
errors. Applying a layer before measuring computational basis states
increases $P_i(0|1)$ by $0.1$ to $0.2$ percentage points on most
qubits, consistent with energy relaxation during the layer. Seven
cases, on five qubits, stand out, with $|z|\geq3$ and an increase
above 0.3 percentage points: Q91 in the three layers, by 0.36 to 0.45
points ($z$ between 3.8 and 4.6), Q87 in Layer~B$_\text{odd}$, by 0.92
points ($z=8.5$), Q89 and the idle Q98 in Layer~B$_\text{even}$, by
0.37 and 0.35 points ($z=3.6$ and 3.4), and the idle Q88 in Layer~A, by
0.31 points ($z=3.0$). In all of them, $P_i(1|0)$ changes by at most
0.07 points, so the effect is entirely due to decay during the layer.
For Q87, the increase agrees with the relaxation of $8\times10^{-3}$
per layer found in its learned channel
(Sec.~\ref{subsec:res_structure}). For Q91, in contrast, it
corresponds to about $4\times10^{-3}$ per layer, three to five times
less than the relaxation rate learned from the main dataset. This
excess is accounted for instead by the error at initialization
discussed in Sec.~\ref{subsec:res_init}, which had largely disappeared
in the session of the control dataset.

\subsection{Selected configurations}
\label{subsec:res_selection}

Table~\ref{tab:grid} reports the improvement of every configuration of
the grid over the ideal circuit with readout, on the validation
settings of Layer~A. All configurations converge, in 185 to 195
epochs. Two features of the grid have a direct physical reading.
First, the configurations with $\chi_\kappa=1$, whose channel is close
to unitary, fall below the rest by about $1.7\times10^{-3}$~nats. The
noise therefore contains a stochastic component that a unitary channel
cannot describe. Second, the configurations with $\chi_b=1$ and
$\chi_\kappa\geq2$, whose channel is a product of single-qubit
channels, fall below those with bonds by about
$0.7\times10^{-3}$~nats, with $z$ between 3.1 and 4.2 in every such
comparison. With $\chi_\kappa=1$, the bonds add only
$0.2\times10^{-3}$~nats, so the correlations that matter in this layer
involve the stochastic part of the channel. The learned channel
therefore correlates neighboring qubits.
Section~\ref{subsec:res_prediction} examines how much of these
correlations local errors before the gates or at initialization can
account for, since both reach the channel after the layer as two-body
terms. Beyond these two cases, the grid saturates. From
$(\chi_b,\chi_\kappa)=(2,2)$ onwards, all configurations agree within
$3\times10^{-4}$~nats, about twice the variability between independent
trainings, including those with $\chi_\kappa=8$ and 16. Larger bonds or
more Kraus operators capture no structure that the data resolve.

\begin{table}[t]
\centering
\begin{tabular}{c|cccc}
 & \multicolumn{4}{c}{$\chi_b$} \\
$\chi_\kappa$ & 1 & 2 & 4 & 6 \\
\hline
1  & 4.5 & 4.7 & 4.7 & 4.6 \\
2  & 5.6 & \textbf{6.3} & 6.5 & 6.3 \\
4  & 5.7 & 6.2 & 6.4 & 6.4 \\
8  & --- & --- & --- & 6.3 \\
16 & --- & --- & --- & 6.3 \\
\end{tabular}
\caption{Improvement $\Delta$ over the ideal circuit with readout, in
units of $10^{-3}$~nats per shot, for every configuration
$(\chi_b,\chi_\kappa)$ trained on Layer~A, evaluated on its validation
settings. Each entry is a single training. The variability between
independent trainings of the same configuration is
$1.5\times10^{-4}$~nats. The selected configuration is shown in bold.}
\label{tab:grid}
\end{table}

The best validation loss is reached by $(4,2)$, but $(2,2)$, with five
times fewer parameters, cannot be distinguished from it. Averaged over
three independent trainings of each, the difference between them is
$0.8\times10^{-4}$~nats ($z=1.5$). Following the parsimony rule of
Sec.~\ref{subsec:model_selection}, we select $(2,2)$ for Layer~A, with
1152 real parameters. On the test settings, the selected model improves
on the product model, $(1,2)$, by $0.7\times10^{-3}$~nats ($z=3.9$),
and on the model with a single Kraus operator, $(2,1)$, by
$1.9\times10^{-3}$~nats ($z=7.0$).

The B layers show the same structure (Table~\ref{tab:gridB}). The
configurations $(2,2)$, $(2,4)$ and $(4,2)$ form a plateau within
$5\times10^{-4}$~nats, and reducing either dimension to one costs
significantly. Unlike in Layer~A, however, $(4,2)$ can be distinguished
from the other two in both layers, with $z$ between 3.4 and 4.6, and
differences about three times the variability between trainings
measured in Layer~A. Following the same rule, we select $(4,2)$, with
6400 real parameters, for both B layers. That $(2,4)$ does not improve
on $(2,2)$ shows that the additional capacity needed lies in the bonds
rather than in the Kraus dimension. On the test settings, the selected
model improves on the product model, $(1,4)$, by
$2.5\times10^{-3}$~nats in B$_\text{even}$ ($z=6.1$) and
$4.5\times10^{-3}$~nats in B$_\text{odd}$ ($z=10.4$), and on the model
with a single Kraus operator, $(2,1)$, by $2.0$ and
$2.2\times10^{-3}$~nats ($z=4.6$ and 4.8). In all three layers, the
learned noise therefore contains a stochastic component, and the
channel after the layer correlates neighboring qubits.

The relative weight of the two differs between layers. In Layer~A,
removing the stochastic component costs more than removing the
correlations, $1.6$ against $0.7\times10^{-3}$~nats on the validation
settings, while in the B layers the order is reversed: removing the
correlations costs $1.9$ and $2.8\times10^{-3}$~nats in
B$_\text{even}$ and B$_\text{odd}$, against $1.3$ and
$1.6\times10^{-3}$~nats for the stochastic component. These figures
come from the validation settings, which also served for the
selection, and are meant as a comparison between layers rather than as
unbiased estimates. Layer~B$_\text{odd}$ is the one in which the model
learns most, with an improvement of $17.9\times10^{-3}$~nats over the
ideal circuit with readout ($z=14.6$), against $8.1\times10^{-3}$
($z=9.1$) in B$_\text{even}$ and $6.3\times10^{-3}$ ($z=10.5$) in
Layer~A.

\begin{table}[t]
\centering
\begin{tabular}{c|r|cc|cc}
 & & \multicolumn{2}{c|}{B$_\text{even}$}
 & \multicolumn{2}{c}{B$_\text{odd}$} \\
$(\chi_b,\chi_\kappa)$ & Param. & $\Delta$ & $z$ & $\Delta$ & $z$ \\
\hline
$(1,4)$ & 512   & 6.2 & 7.3 & 15.1 & 8.2 \\
$(2,1)$ & 576   & 6.9 & 5.0 & 16.3 & 6.1 \\
$(2,2)$ & 1\,152 & 7.7 & 4.6 & 17.5 & 4.3 \\
$(2,4)$ & 2\,304 & 7.7 & 4.4 & 17.5 & 3.4 \\
$\mathbf{(4,2)}$ & 6\,400 & \textbf{8.1} & --- & \textbf{17.9} & --- \\
\end{tabular}
\caption{Model selection in the B layers. $\Delta$: improvement over
the ideal circuit with readout on the validation settings, in units of
$10^{-3}$~nats per shot. $z$: paired statistic of the difference with
the best configuration, $(4,2)$, shown in bold, which is the one
selected in both layers. Each entry is a single training.}
\label{tab:gridB}
\end{table}

\subsection{Validation of the learning pipeline}
\label{subsec:res_synthetic}

Before interpreting the learned channels, we verify the full pipeline
on synthetic data with known noise. We simulate Layer~A with a channel
that contains the kinds of noise found on the hardware, at similar
magnitudes. It applies, in this order, a coherent two-body term
$\theta_{ZZ}=50$~mrad on Q91--Q98; $Z$ rotations of $-150$, $-77$ and
$+22$~mrad on Q107, Q87 and Q97, and a $Y$ rotation of $+50$~mrad on
Q106; dephasing with a transverse attenuation of $2.5\times10^{-2}$ on
Q91, $2.0\times10^{-2}$ on Q87, Q98, Q107 and Q111,
$1.5\times10^{-2}$ on Q97 and $10^{-3}$ on the idle Q88, Q89, Q90 and
Q108; correlated $ZZ$ flips with probabilities $3\times10^{-3}$ on
Q87--Q97, $6\times10^{-3}$ on Q97--Q107 and $5\times10^{-3}$ between
the idle Q110 and Q111; and energy relaxation of $5\times10^{-3}$ on
Q112. Q86, Q92 and Q109 carry no noise at all. The data are generated
exactly, for the same settings and number of shots as the main dataset
and with the measured readout errors, and the model $(2,2)$ is trained
on them with the same pipeline as on the hardware. Two independent
realizations of the shots are used, so that their difference measures
the error of the whole estimation.

In both realizations, the learned model reaches a validation loss
within $3\times10^{-4}$~nats of that of the true channel, and the
quantities extracted from it, shown in Fig.~\ref{fig:benchmark},
reproduce the true ones. Rotation angles are recovered with a root-mean-square error of
3.5~mrad, and spurious rotations of up to 7~mrad appear where there is
none, while the two-body term $\theta_{ZZ}$ is recovered within 6~mrad. The dephasing of the qubits with CZ gates is recovered within
10 to 20\%, and the average gate infidelity of noisy qubits and pairs
within $0.8$ to $1.1$ times its true value, with a median of $0.9$, so
for a channel of the form it assumes the pipeline does not overestimate
the noise. On the qubits without noise, the recovered infidelity stays
below $0.35\times10^{-3}$ in both realizations, and below
$0.8\times10^{-3}$ when the readout matrix used in training is
perturbed (Appendix~\ref{app:ablation_readout}), and the correlated
noise between Q110 and Q111 is recovered at 75 to 85\% of its true
size, with no coherent component. Two kinds of noise, in contrast, are
poorly resolved. The relaxation of $5\times10^{-3}$ on a single qubit
is recovered at anywhere between 2 and 65\% of its value, and
correlations of a few percent between pairs that involve very noisy
qubits are not reliably recovered.

These results set the resolution of the quantities extracted from the
learned channels, summarized in Table~\ref{tab:resolution}. For each
quantity, the threshold is the larger of twice the largest spurious
value found where the synthetic channel has no noise of that kind and
twice the root-mean-square error of the recovered values where it has.
We interpret only values above these thresholds, and show those below
them in grey in the figures. The benchmark contains a single synthetic
channel, without setting-dependent errors of state preparation and
measurement or any drift, and some kinds of noise appear in it with
only two nonzero true values, or none, so these thresholds are a lower
bound on the resolution of the hardware data, as discussed in
Sec.~\ref{subsec:disc_limitations}.

\begin{figure*}[t]
\centering
\includegraphics[width=\textwidth]{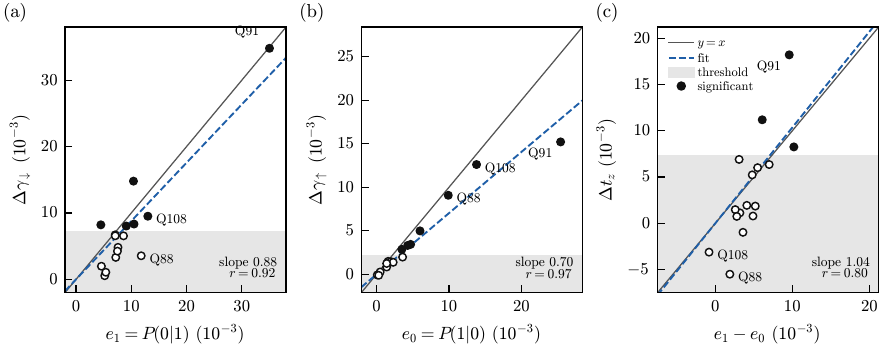}
\caption{Readout absorbed by the learned channel when the readout
matrices are not included in the model. Differences between the
channels of Layer~A learned without and with them, for
(a)~relaxation, (b)~excitation and (c)~the shift of the Bloch vector
towards $|0\rangle$, against their first-order prediction from the
readout errors of each qubit in the $Z$ basis. The solid line marks
complete absorption, the dashed line a fit through the origin, and the
gray band the resolution threshold of Table~\ref{tab:resolution}.
Filled markers are significant.}
\label{fig:ablation_readout}
\end{figure*}

The readout errors require a check of a different kind, since they
change what the learned channel describes without changing how well it
predicts. Training the selected model of Layer~A without the measured
readout matrices gives the same validation loss ($z=-0.7$,
Appendix~\ref{app:ablation}), because an independent readout error on
each qubit acts as a local classical channel just before the
measurement, which the LPDO can largely absorb. The channel learned in
this way, however, absorbs between 70 and 100\% of the readout errors
of every qubit as spurious relaxation, excitation and attenuation
(Fig.~\ref{fig:ablation_readout}). The infidelity summed over the sixteen qubits increases by 122\%, so
the noise attributed to the gates roughly doubles, while the rotation angles change by at most 7~mrad. On
synthetic data, a mismatch of 0.5 percentage points between the
readout error $P(0|1)$ of Q91 in the data and in the matrix used in
training is half absorbed as relaxation of Q91, and shifts the
two-body term $\theta_{ZZ}$ of Q91--Q98 from 48 to 32~mrad, four times
its root-mean-square error. A model can therefore reproduce the data
equally well while describing the device incorrectly, which is why we
calibrate the readout in the same session as the tomographic data and
include it in the model.

\subsection{Predictive performance}
\label{subsec:res_prediction}

\begin{figure*}[t]
\centering
\includegraphics[width=\textwidth]{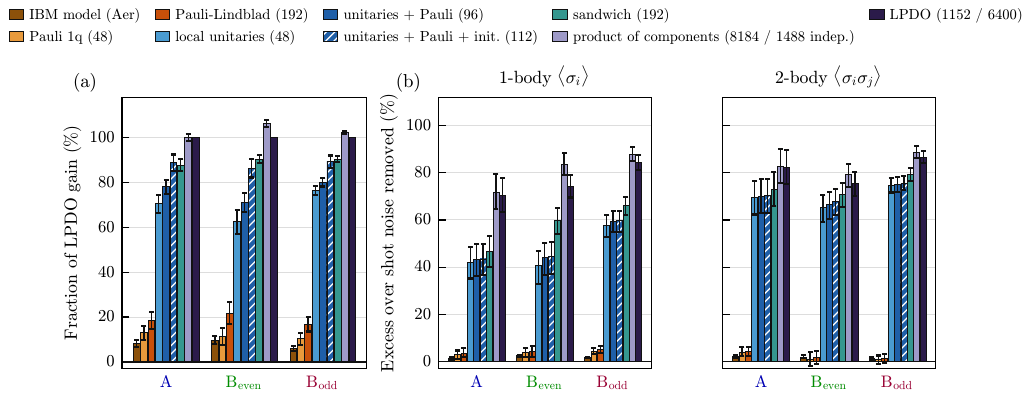}
\caption{Predictive performance on the test settings of the three
layers. (a)~Fraction of the improvement of the LPDO over the ideal
circuit with readout achieved by each model, with the number of
parameters in the legend. (b)~Fraction of the mean squared error above
the shot-noise floor that each model removes, for one-body expectation
values $\langle\sigma_i\rangle$ and two-body ones
$\langle\sigma_i\sigma_j\rangle$ on neighboring qubits. Error bars are
68\% intervals from a paired bootstrap over the 100 test settings, with
the same resamples for all the models of a layer and for both panels.}
\label{fig:prediction}
\end{figure*}

Table~\ref{tab:evaluation} compares the selected models with all the
baselines on the test settings of the three layers, and
Fig.~\ref{fig:prediction}(a) shows the fraction of the improvement of
the LPDO that each baseline achieves. The LPDO improves on the ideal
circuit with readout in every layer, with $z$ between 10.1 and 15.6.
The IBM model also improves on that circuit, with $z\approx5$, but
recovers only 6 to 10\% of the improvement of the LPDO, less than any
of the fitted baselines. The fitted Pauli models do only slightly
better. The one-body Pauli channel recovers 10 to 13\%, and adding
two-body terms on every edge, in the sparse Pauli-Lindblad model,
raises this to 17 to 22\%. On these untwirled circuits, the Pauli
models thus capture less than a quarter of the improvement of the LPDO.

\begin{table*}[t]
\centering
\begin{tabular}{l|r|rr|rr|rr|c}
 & & \multicolumn{2}{c|}{Layer A}
 & \multicolumn{2}{c|}{Layer B$_\text{even}$}
 & \multicolumn{2}{c|}{Layer B$_\text{odd}$} & \\
Model & Parameters & $\Delta$ & $z$ & $\Delta$ & $z$ & $\Delta$ & $z$
& Fraction \\
\hline
IBM model (Aer)          & ---  & 0.59 & 4.9 & 0.88 & 4.8 & 1.32 & 4.6
& 6--10\% \\
Pauli 1q                 & 48   & 0.93 & 3.7 & 1.04 & 2.8 & 2.33 & 3.8
& 10--13\% \\
Pauli-Lindblad           & 192  & 1.30 & 4.5 & 1.99 & 3.9 & 3.83 & 4.7
& 17--22\% \\
Local unitaries          & 48   & 5.01 & 7.8 & 5.74 & 6.6 & 17.32 & 13.2
& 63--76\% \\
Unitaries + Pauli        & 96   & 5.56 & 8.4 & 6.52 & 7.7 & 18.14 & 13.5
& 71--80\% \\
Unitaries + Pauli + init. & 112 & 6.32 & 8.9 & 7.92 & 7.7 & 20.22 & 12.6
& 86--89\% \\
Sandwich                 & 192  & 6.24 & 9.3 & 8.28 & 9.1 & 20.49 & 14.4
& 88--91\% \\
Sandwich + init.         & 208  & 6.50 & 9.2 & 8.83 & 8.5 & 21.12 & 13.6
& 91--96\% \\
Product of components    & 8\,184 / 1\,488 & 7.11 & 10.1 & 9.73 & 10.6
& 23.15 & 15.8 & 100--106\% \\
\hline
LPDO                     & 1\,152 / 6\,400 & 7.11 & 10.3 & 9.16 & 10.1
& 22.65 & 15.6 & 100\% \\
\end{tabular}
\caption{Improvement $\Delta$ over the ideal circuit with readout, in
units of $10^{-3}$~nats per shot, and paired statistic $z$, on the test
settings of each layer. The last column gives the range over the three
layers of the fraction of the improvement of the LPDO achieved by each
model. The LPDO has 1152 parameters in Layer~A and 6400 in the B
layers. For the product of general channels over the connected
components of the layer, the independent parameters are given, 8184 in
Layer~A and 1488 in the B layers. The IBM model is built from the
calibration data of the manufacturer, and has no parameter fitted to
our data. The models with initialization errors (init.) add a
probability for each qubit to start in $|1\rangle$
(Sec.~\ref{subsec:res_init}). In B$_\text{even}$, the fit of the
sandwich model with initialization errors reached its iteration limit,
so its value is a lower bound. The 95\% intervals of the differences
between the LPDO and each model, from a paired bootstrap over the test
settings, exclude zero for all models except the product of components
in Layer~A and the sandwich model with initialization errors in
Layer~B$_\text{even}$. In the B layers, the product of components
improves on the LPDO.}
\label{tab:evaluation}
\end{table*}

The models restricted to coherent errors behave very differently. With
the same 48 parameters as the one-body Pauli channel, a single-qubit
unitary on every qubit recovers 63 to 76\% of the improvement of the
LPDO, five to seven times more than the Pauli channel ($z$ between 5.4
and 11.2), and more than the Pauli-Lindblad model with four times as
many parameters ($z$ between 3.9 and 9.5). In Layer~A, the LPDO with
$(\chi_b,\chi_\kappa)=(1,1)$ achieves the same improvement as these
unitaries, $4.99$ against $5.01\times10^{-3}$~nats, which confirms that
what it captures is coherent. Combining the unitaries with the one-body
Pauli channel raises the fraction to 71 to 80\%. Single-qubit coherent
errors alone therefore account for roughly two thirds to three
quarters of the improvement of the LPDO, a share that is only
approximate because the contributions of the unitaries and of the
Pauli channel are not strictly additive.

The remaining 20 to 29\%, which the unitaries with Pauli noise after
the layer do not capture, is significant in every layer ($z$ between
6.4 and 10.3). Most of it, however, still comes from local errors,
which reach the channel after the layer as two-body terms because the
CZ gates propagate them (Sec.~\ref{subsec:model_residual}). Placing the
unitaries with Pauli noise both before and after the layer, in the
sandwich model, recovers 88 to 91\% of the improvement of the LPDO,
more than the same model after the layer alone ($z$ between 3.6 and
5.2). In the B layers, a single term accounts for 45\% and 29\% of what
it adds, a rotation of Q110 about $Y$ before its CZ gate, discussed in
Sec.~\ref{subsec:res_structure}. In Layer~A, a further local error on
Q97 and Q98 between the two steps of the layer adds nothing
($\Delta=-0.01\times10^{-3}$~nats, $z=-0.9$). A probability for each
qubit to start the circuit in $|1\rangle$, discussed in
Sec.~\ref{subsec:res_init}, recovers a similar amount with half as
many parameters, and combined with the sandwich model raises the
fraction to 91 to 96\%. What remains is the part that requires noise
acting on two qubits at once, and it is small. The LPDO still improves
on the sandwich model with initialization errors in Layer~A and
B$_\text{odd}$, by $0.6$ and $1.5\times10^{-3}$~nats ($z=2.4$ and
2.9), but not significantly in B$_\text{even}$
($0.3\times10^{-3}$~nats, $z=1.0$). In Layer~A, this remainder is most
of the gain of the bonds of the LPDO over its product version $(1,2)$,
which the local errors therefore do not explain.

The same picture holds for the prediction of observables. For each
test setting, we compare the predicted expectation values of the
measured one-body Pauli operators $\langle\sigma_i\rangle$ and of the
two-body ones $\langle\sigma_i\sigma_j\rangle$ on neighboring qubits
with the measured ones, normalizing each squared difference by the
shot-noise variance $(1-d^2)/N$ of the measured value $d$, with $N$
shots. A perfect model would reach a normalized mean squared error of
one, so we report which fraction of the error above this floor each
model removes, with respect to the ideal circuit with readout. As
shown in Fig.~\ref{fig:prediction}(b), the LPDO removes 70 to 84\% of
this excess for one-body observables, and 75 to 87\% for two-body ones,
and the product of components 72 to 88\% and 79 to 89\%. The local
unitaries remove 41 to 58\% and 65 to 75\%, and the sandwich model 47 to
66\% and 71 to 79\%, while the Pauli models and the IBM model remove at
most 5\%. Initialization errors leave these fractions unchanged within
their uncertainties. Their contribution to the likelihood therefore
lies in the joint distribution of the outcomes rather than in these
expectation values. The excess that no model removes, 13 to 30\% of the
total for the LPDO, is partly common to all models. As an indication,
in the empty-layer block of the control dataset, which contains no CZ
gate, unitaries with Pauli noise fitted to the same data still leave an
excess of 46\% and 25\% for one- and two-body observables. This points
to errors of state preparation and measurement that depend on the
setting, which a single channel for all settings cannot describe
(Sec.~\ref{subsec:model_readout}).

\subsection{Initialization errors}
\label{subsec:res_init}

The calibration blocks of Sec.~\ref{subsec:readout} prepare and
measure computational basis states, so a qubit that starts the circuit
in $|1\rangle$ instead of $|0\rangle$ appears in them as a readout
error, as part of $P_i(1|0)$. In the model, the readout matrices then
act at the end of the circuit, whereas such an error occurs at its
start, before the CZ gates. On an idle qubit, the two are equivalent,
up to a stochastic error that the Pauli channel already describes. On a
qubit that takes part in a CZ gate, they are not: if the qubit starts
in $|1\rangle$, the gate applies a $Z$ to its partner, so the error
propagates to the other qubit of the pair as correlated noise, which a
readout error does not produce. The data can therefore separate the two
on the qubits with CZ gates. We test this with the model of unitaries
and one-body Pauli noise, adding a probability $p_i$ for each qubit to
start in $|1\rangle$, and reducing its readout errors accordingly so
that it still reproduces the calibration data
(Sec.~\ref{subsec:baselines}). A qubit that starts in $|1\rangle$ with probability $p_i$ is prepared
in its intended state depolarized by the same amount for the four
input states, so this model differs from a depolarization before the
layer mainly through the reduction of the readout errors that comes
with it. The data therefore establish that part of the calibrated
readout error acts before the CZ gates, and a residual excited
population at initialization is the simplest, but not the only,
explanation.

The initialization errors improve the prediction in all three layers,
by $0.8$, $1.4$ and $2.1\times10^{-3}$~nats on the test settings of
Layers A, B$_\text{even}$ and B$_\text{odd}$ ($z$ between 2.3 and 2.6),
which closes about half of the gap between the unitaries with Pauli
noise and the LPDO (Table~\ref{tab:evaluation}). The fitted
probabilities are nonzero only on the qubits with CZ gates, where they
are identifiable, and they are consistent between layers: about 2\% for
Q91, 0.8 to 0.9\% for Q108, 0.5\% for Q88, 0.25 to 0.38\% for Q89, and
0.06 to 0.21\% for Q107, Q109 and Q111. Only Q87 is not consistent,
with $p$ at the boundary of the fit in Layer~A and zero in the B
layers, and in B$_\text{odd}$ the value for Q91 also reaches the
boundary of the fit, at 2.6\%. Across the qubits with CZ gates of each
layer, these probabilities correlate with the excess of the $P_i(1|0)$
measured in our session over the value reported by the manufacturer
for the same day, with correlation coefficients of 0.95 to 0.96, or
0.89 to 0.90 without Q91, and a slope of about one half. About half of
the excess of our calibrated $P_i(1|0)$ is thus consistent with a
residual population of the excited state at the start of the circuit,
for instance from an incomplete reset between shots. The reported
values are obtained with a different protocol, so this comparison is
only indicative.

This error accounts for the largest non-unital terms of the learned
channels, which no other process explained. The LPDO, which has no
initialization error, absorbs it as non-unital and correlated terms of
the channel after the layer. For Q91, it learns shifts of the Bloch
vector of 8 to $23\times10^{-3}$ and an apparent relaxation of 14 to
$22\times10^{-3}$ per layer, against 0.3 to $0.5\times10^{-3}$
expected from its $T_1$ (Appendix~\ref{app:coherence}). This apparent
relaxation was not confirmed by the dressed readout calibration
(Sec.~\ref{subsec:res_readout}), measured in a later session in which
the $P(1|0)$ of Q91 had dropped from 2.5 to 0.25\%. The excitation of
Q108 above its relaxation, which no thermal process explains, has the
same origin. It is known that errors of state preparation cannot in
general be separated from the noise of the gates and from readout
errors, and that ignoring them leads to unphysical
estimates~\cite{Chen2023}. Untwirled data on qubits connected by CZ
gates make part of them identifiable, and show that a readout
calibration performed within the same session, as required here
(Sec.~\ref{subsec:res_readout}), still attributes to the measurement
an error that occurs at initialization.

\subsection{What the tensor network adds}
\label{subsec:res_product}

The product of general channels over the connected components of the
layer locates the correlations. Without any correlation between
components, it matches the LPDO in Layer~A, with a difference of
$0.002\times10^{-3}$~nats and a 95\% interval of
$\pm0.22\times10^{-3}$, and slightly improves on it in the B layers, by
$0.57\times10^{-3}$~nats in B$_\text{even}$ ($z=4.7$) and
$0.51\times10^{-3}$~nats in B$_\text{odd}$ ($z=3.4$). Adding to it a
general two-qubit channel on the pair Q110--Q111, the only correlation
between components suggested by the LPDO, changes the test loss by
less than $10^{-5}$~nats. The LPDO was not told how the layer
factorizes, and its bonds could carry correlations between the groups
of qubits connected by CZ gates, but it learns none that improves the
prediction. The noise that matters for prediction is therefore
contained within these groups, and, as shown in
Sec.~\ref{subsec:res_prediction}, most of it within each group comes
from local errors that the gates propagate.

The two models reach this prediction at different costs, and which one
is cheaper depends on the size of the groups. In Layer~A, whose groups
include two chains of three qubits, the LPDO has 974 effective degrees
of freedom, its 1152 real parameters minus the gauge freedoms of its
bonds and Kraus indices and its global scale. The product has 8184
independent parameters. Its fitted channels for the two chains have
Choi ranks of 7 and 8 out of 64, and therefore lie on a
lower-dimensional part of the completely positive set, but even
counting only that part the product needs about $1.8\times10^3$
degrees of freedom, about twice as many as the LPDO. In the B layers,
whose groups are pairs, the order is reversed. The product has 1488
independent parameters, all of them fixed by the training data
(Sec.~\ref{subsec:baselines}), and its fitted pair channels have Choi
ranks of 3 to 5 out of 16. The LPDO has 5838 effective degrees of
freedom, about four times as many, and predicts slightly worse. The
size of a product of general channels grows as $16^m$ with the size
$m$ of its groups (Appendix~\ref{app:cost}), and it requires knowing
in advance how the layer factorizes, whereas the number of parameters
of the LPDO grows linearly with the number of qubits at fixed bond
dimension. For layers made of pairs, the product is the more
economical description. In the only layer with larger groups, the LPDO
reaches the same prediction with fewer degrees of freedom.

The two models also show which parts of the learned channels are
independent of the model. Decomposed as in
Appendix~\ref{app:components}, their channels for the pairs with a CZ
gate agree on the coherent part of the infidelity to within 4 to 5\%,
summed over the pairs of each layer. The product, however, assigns to
these pairs between 27 and 37\% more total infidelity than the LPDO,
almost entirely in the incoherent part, which it places about 40\%
higher in all three layers. The origin of this difference is not the
same in all layers. In Layer~A, the two models predict the data
equally well, and the data constrain only 62\% of the parameters of the
chains, so the incoherent part is not fixed by the data: the fitted
product lies on the boundary of the completely positive set, which
fixes the remaining directions. In the B layers, in contrast, the data
fix the product completely and it predicts slightly better, so the
difference indicates that the LPDO underestimates the incoherent part.
A larger Kraus dimension does not remove this bias, since $(2,4)$ does
not improve on $(2,2)$ (Sec.~\ref{subsec:res_selection}), and it is
consistent with the synthetic benchmark, in which the LPDO recovers the
infidelity at a median of 0.9 times its true value
(Sec.~\ref{subsec:res_synthetic}). The coherent errors of the learned
channels are therefore independent of the model, whereas the
incoherent infidelities we report are uncertain by up to about 40\%,
and likely underestimated.

\subsection{Structure of the learned noise}
\label{subsec:res_structure}

\begin{figure*}[t]
\centering
\includegraphics[width=\textwidth]{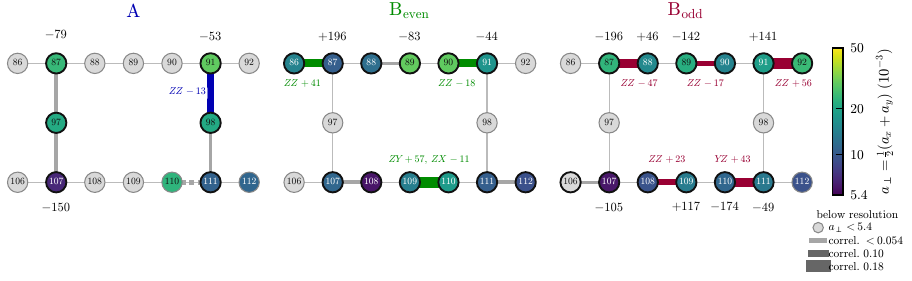}
\caption{Learned noise of the three layers on the 16-qubit subgraph.
Node colors give the transverse attenuation of each qubit after its
rotation has been removed, $a_\perp=\tfrac12(a_x+a_y)$
(Appendix~\ref{app:components}), on a logarithmic scale common to the
three panels, and thick borders mark the qubits that take part in a CZ
gate of the layer. For the idle qubits, $a_\perp$ does not include
dephasing during the layer (Sec.~\ref{subsec:protocol}). Numbers next
to the nodes give the $Z$ component of the rotation vector of each
qubit, in mrad, when its magnitude exceeds 40~mrad. These angles
include the coherent errors of state preparation and measurement, of
up to about 60~mrad about $Z$. Colored edges are the CZ gates of the
layer, with a width proportional to the correlation $c_{ij}$ of the
pair, and labels give the resolved two-body coherent terms
$\theta_{PQ}$, in mrad, obtained from the logarithm of the reduced PTM
(Appendix~\ref{app:generators}). The dashed edge marks the unresolved
correlation between Q110 and Q111 in Layer~A. Nodes and edges below
the resolution thresholds of Table~\ref{tab:resolution},
$5.4\times10^{-3}$ for $a_\perp$ and $0.054$ for $c_{ij}$, are shown in
grey, and the color scale starts at the first of them. In Layer~A, the
partition of the correlated noise between the two pairs of Q97 is not
determined, only its total.}
\label{fig:noisemap}
\end{figure*}

Figure~\ref{fig:noisemap} maps the learned noise onto the subgraph for
the three layers. The noise concentrates on the qubits that take part
in a CZ gate, whose reduced single-qubit channels have average
infidelities of $8.5$, $6.9$ and $7.8\times10^{-3}$ in Layers A,
B$_\text{even}$ and B$_\text{odd}$. This infidelity follows neither the
duration of the layer nor the number of gates of each qubit. It is
similar in the three layers, although Layer~A lasts twice as long, and
in Layer~A, Q97 and Q98, which take part in two CZ gates, have an
infidelity of $7.3\times10^{-3}$, below the average of the qubits with
a single one. The idle qubits show much smaller values, about
$0.5\times10^{-3}$ or below, except for the spectator qubits discussed
below, but the two groups cannot be compared directly. On the idle
qubits, the preparation and the basis rotation are merged into a single
gate, so errors along $Z$ during the layer, in particular dephasing,
leave their outcomes unchanged (Sec.~\ref{subsec:protocol}). The
channel learned for them describes only the errors of that gate and
those during the layer that are not along $Z$.

\paragraph{Coherent errors.}
The largest coherent errors are rotations about the $Z$ axis, of up to
about 200~mrad, which depend on the specific CZ gate, as executed
within its layer, rather than on the qubit. The same qubit rotates by
different angles, often of opposite sign, depending on its partner:
Q87 rotates by $-79$, $+196$ and $-196$~mrad in its gates with Q97,
Q86 and Q88, with uncertainties of 3 to 4~mrad, and Q110 by $+32$ and
$-174$~mrad in its gates with Q109 and Q111. The single-qubit gates of
state preparation and measurement also introduce coherent errors. In
the empty-layer block of the control dataset, in which preparation and
basis rotation are separate gates, they reach 8 to 65~mrad depending
on the qubit, with $Z$ components of up to 60~mrad. A $Z$ rotation in
the preparation commutes with the CZ gate and, with a single layer,
cannot be told apart from a rotation of the layer itself, so the
absolute angles include these errors. The dependence on the partner,
however, is not an artifact of them. The single-qubit gates applied to
Q87 are identical, setting by setting, in Layers B$_\text{even}$ and
B$_\text{odd}$, and its rotation changes sign between them, a swing of
almost 400~mrad. Each gate, however, was only measured within its own
layer, so our data do not separate the gate itself from the effect of
the gates that act simultaneously on neighboring qubits. The CZ gates
also carry coherent two-body $ZZ$ terms of up to
$\theta_{ZZ}=56$~mrad, for instance $+41$~mrad in Q86--Q87 and $+56$
and $-47$~mrad in Q91--Q92 and Q87--Q88, which correspond to errors of
twice these values in the conditional phase.

One coherent term deserves separate mention. In both of its CZ gates,
Q110 shows a two-body term that rotates it about an axis close to $Y$
conditioned on the state of its partner, with $+57$~mrad with Q109 and
$+43$~mrad with Q111. This term is more than ten times the largest
spurious value of the synthetic benchmark, appears only in the pairs
in which Q110 takes part in a CZ gate, and cannot be generated by the
analysis from local rotations, conditional phases, dephasing or
relaxation (Appendix~\ref{app:generators}). It has, however, a simple
local origin. A rotation of Q110 about $Y$ before the gate reaches the
learned channel as exactly this term
(Sec.~\ref{subsec:model_residual}), and the sandwich model finds such
a rotation, of $+58\pm2$ and $+55\pm2$~mrad in the two layers, with the
same sign and axis. A single angle for this rotation, added to the
unitaries with Pauli noise, accounts for all the improvement of the
model in these pairs, $0.80\times10^{-3}$~nats in B$_\text{even}$
($z=5.8$) and $0.67\times10^{-3}$~nats in B$_\text{odd}$ ($z=4.6$). The
LPDO reproduces its amplitude in B$_\text{even}$ and finds it somewhat
smaller in B$_\text{odd}$. The rotation does not come from the
preparation of Q110. In the empty-layer block, without CZ gates, its
$Y$ component is only $+11\pm4$~mrad. The term therefore points to a
transverse error of Q110 at the start of its CZ gates, although the
empty-layer block was measured in a later session.

\paragraph{Coherent share of the infidelity.}
Although they dominate the prediction (Sec.~\ref{subsec:res_prediction}),
coherent errors make up a minority of the infidelity of every gate. The
coherent part $r-r_S$ of the pairs with a CZ gate ranges from 1\% of
their infidelity in Q98--Q111 in Layer~A to 48\% in Q110--Q111 in
Layer~B$_\text{odd}$, with a median of 7\% in Layers A and
B$_\text{even}$ and 34\% in B$_\text{odd}$, the layer with the largest
rotations. The stochastic part is anisotropic. On the qubits with CZ
gates, the ratio of the longitudinal to the transverse attenuation,
$a_z/a_\perp$, has a median of 0.33, and is below 0.4, as expected for
dominant dephasing, in 18 of the 30 cases. It approaches or exceeds one in eight cases, including all those of
Q91 and Q108, the qubits with the largest initialization errors
(Sec.~\ref{subsec:res_init}).

\paragraph{Stochastic errors.}
The stochastic noise of the qubits with CZ gates is dominated by pure
dephasing. Its rate $\gamma_\varphi$ exceeds the resolution threshold
of $6.8\times10^{-3}$ in 24 of the 30 cases. It does not come from a
slow drift of the phases during the job, which would appear as
dephasing in a channel averaged over the job: such a drift would have
been detected above 6.5 to 13.0~mrad (Sec.~\ref{subsec:res_stability}),
and would contribute at most $10^{-4}$. These rates are about twenty times those expected from the coherence
times reported for the device over the duration of the layer
(Appendix~\ref{app:coherence}). Part of this excess may come from the single-qubit gates of state
preparation and measurement. In the empty-layer block, measured in a
later session with the preparation and the basis rotation as separate
gates and no layer between them, their dephasing reaches
$\gamma_\varphi\approx8\times10^{-3}$ for Q108 and $7\times10^{-3}$
for Q91, with uncertainties of 3 to $4\times10^{-3}$, and is at most
$3.5\times10^{-3}$ on the other qubits. Data from a single layer cannot
separate this contribution from that of the gates. The sparse Pauli-Lindblad model, fitted
independently, finds the same concentration: its largest rates are the
$Z$ errors of these qubits.

Energy relaxation is only resolved above $7.3\times10^{-3}$ per layer,
and reaches this level in a few cases: Q91 in the three layers, Q110
in Layers A and B$_\text{even}$, and, only marginally, Q87 in
B$_\text{odd}$ and Q107 in Layer~A, with 8.2 and $8.7\times10^{-3}$.
Since the synthetic benchmark underestimates the relaxation of the
only qubit in which it contains it, we report these values only as
orders of magnitude. For Q87 in B$_\text{odd}$, the relaxation is
confirmed by the dressed readout calibration
(Sec.~\ref{subsec:res_readout}). For Q91, the apparent relaxation and
the nearly isotropic shifts of its Bloch vector, $+11$, $+20$ and
$+16\times10^{-3}$ along $X$, $Y$ and $Z$ in Layer~A, which no
relaxation produces, are accounted for by its initialization error
(Sec.~\ref{subsec:res_init}), as is the excitation of Q108 above its
relaxation. Q110 and Q112 show similar transverse shifts in Layer~A,
where they are idle, whose origin our data do not determine.

\paragraph{Correlations.}
The correlation $c_{ij}$ between neighboring qubits
(Appendix~\ref{app:generators}) is on average 8 to 15 times larger in
the pairs that share a CZ gate than in the others, $0.046$, $0.086$
and $0.104$ against $0.0055$, $0.0065$ and $0.0068$ in the three
layers. Its threshold of $0.054$, equivalent to a coherent $ZZ$ term
of 19~mrad, is reached individually in 9 of the 16 pairs with a CZ
gate. The other seven, Q87--Q97, Q97--Q107 and Q98--Q111 in Layer~A,
Q88--Q89, Q107--Q108 and Q111--Q112 in Layer~B$_\text{even}$, and
Q106--Q107 in Layer~B$_\text{odd}$, remain below it
(Fig.~\ref{fig:noisemap}). In Layer~A, where only Q91--Q98 is resolved
individually, the bonds of the LPDO nevertheless improve the prediction
($z=3.9$, Sec.~\ref{subsec:res_selection}), and local errors before,
between or after the steps of the layer, or at initialization, do not
explain most of this gain (Sec.~\ref{subsec:res_prediction}). Among the
correlations resolved individually, the largest are the coherent
two-body terms above. No correlated stochastic rate exceeds the
threshold of $5.5\times10^{-3}$, except a few terms in pairs that
contain Q91, which its initialization error can produce. In Q86--Q87,
the Pauli-Lindblad model assigns a stochastic $ZZ$ rate of
$12\times10^{-3}$, more than twice this threshold, whereas the LPDO
finds no correlated stochastic rate in this pair above the spurious
level of the benchmark. A synthetic test with the settings, shots and
readout of this layer shows that part of this rate is spurious. A
coherent term $\theta_{ZZ}=38$~mrad alone produces no spurious rate
($0.45\pm1.0\times10^{-3}$), but combined with the local $Z$ rotation
of 194~mrad of Q87 it produces $3.5\pm0.9\times10^{-3}$, since a Pauli
channel can represent neither. The rest of the difference remains
unexplained.

\paragraph{Spectator qubits.}
The idle qubits Q110 and Q112, both neighbors of Q111 while it takes
part in a CZ gate, show learned noise well above that of the other
idle qubits. It is largest for Q110 in Layer~A, with an infidelity of
$10.6\times10^{-3}$, and lies at the resolution threshold for Q112, in
Layers A and B$_\text{odd}$. Since errors along $Z$ during the layer
leave the outcomes of an idle qubit unchanged
(Sec.~\ref{subsec:protocol}), this noise is not dephasing of a
prepared state. It must come from errors that are not along $Z$, such
as rotations driven by the pulses of the neighboring gate, leakage or
relaxation, or from the merged single-qubit gate, which our data do
not distinguish. The LPDO also suggests an incoherent correlation
between Q110 and Q111 in Layer~A, reproduced by independent trainings,
but its size, $0.028$, is below the resolution threshold of $0.054$,
and adding a general channel on this pair to the product of components
does not improve the prediction (Sec.~\ref{subsec:res_product}). We
therefore do not regard this correlation as resolved.

\subsection{Stability across calibrations}
\label{subsec:res_stability}

A recalibration of the device changes the coherent errors. The control
dataset, collected after one, repeats the 100 validation settings of
Layer~A. Evaluated on them, the models of coherent errors trained on
the main dataset lose a significant part of their improvement over the
ideal circuit with readout: the local unitaries retain 58\% of it
(95\% interval 42--74\%, from a paired bootstrap over the settings),
and their combination with the one-body Pauli channel 65\%
(52--80\%). The one-body Pauli channel retains 92\%, although its
improvement is small and this fraction is poorly determined (59 to
165\%), so the difference between the two retentions, 34 percentage
points, is only marginally significant (one-sided $p\approx0.04$).

Refitting the unitaries to the control data shows that the angles
change. With uncertainties from a bootstrap over the settings, the
changes of the 48 angle components are highly significant taken
together, with $\chi^2=94$ for 48 degrees of freedom
($p=9\times10^{-5}$). The $Z$ components of the qubits with CZ gates
change most, with $\chi^2$ per degree of freedom of 4.0
($p=5\times10^{-4}$), for instance from $-150$ to $-118$~mrad in Q107.
The other components also change, though less, with $\chi^2$ per
degree of freedom of 1.7 ($p=0.005$). A recalibration therefore
modifies part of the coherent errors, which a model has to update,
while our data do not resolve whether the incoherent part changes. At
the level of the raw data, the change is small. Over the 1600
one-body and 1600 two-body expectation values of the control block,
the mean squared difference from the main dataset, in units of their
statistical errors, is 1.08 and 1.06, which would be 2.4 and 1.7
standard errors above one ($p=0.010$ and $0.047$) if all of them were
independent. Since the observables of a setting share their shots,
these are upper bounds on the significance. The change between
calibrations is thus barely visible observable by observable, and
becomes clear only when aggregated through a model.

Within a job, in contrast, we detect no drift of the coherent errors.
For each layer, we order the settings of the main dataset by their
execution records, group them into ten windows of 84 to 116 settings,
about 90~s each, and fit the rotation of every qubit with a CZ gate in
each window. For each qubit, the spread between windows is measured by
a $\chi^2$, which we compare with the values obtained by assigning the
same settings to windows of the same sizes at random, 40 times, since
windows with different settings scatter more than their statistical
errors alone would suggest. To avoid testing each qubit separately, we
sum these $\chi^2$ over the qubits with CZ gates of each layer, and over
the three layers, and compare each sum with the same random
assignments. None of the four tests detects a drift, with permutation
$p$-values of 0.37, 0.24 and 0.83 for Layers A, B$_\text{even}$ and
B$_\text{odd}$, and 0.46 for the three layers together. A slow drift
common to the qubits of a layer would have been detected above 4 to
6~mrad, root mean square between windows, or 3.7~mrad over the three
layers, and a drift of a single qubit above 6.5 to 13.0~mrad. Such a
drift would add at most $10^{-4}$ to the dephasing of the learned
channels.

Two further comparisons within the main dataset are consistent with
this, but less conclusive. On the training settings of
Layer~B$_\text{odd}$, the improvement of the models over the ideal
circuit is slightly smaller in the second half of the job than in the
first ($z=-2.4$, on the data used for fitting), which could reflect a
drift below the sensitivity of the test above or simply the different
settings of each half. The improvement on the test settings, executed
in the second half, is larger than on the validation settings, executed
in the first, in all three layers. Since the three layers share the
same validation and test settings (Sec.~\ref{subsec:datasets}), this
reflects the settings of each set rather than a change of the device.

\section{Discussion}
\label{sec:discussion}

\subsection{What the LPDO adds}
\label{subsec:disc_method}

The LPDO learns the noise of a full layer of CZ gates on 16 qubits of a
heavy-hex processor with no assumption about its form beyond locality
on the hardware graph, and it is the only model in our comparison that
reaches the best prediction without any prior knowledge of how the
layer is structured. The product of general channels matches it, or
slightly improves on it in the layers made of pairs, but only because
it is built over the groups of qubits connected by the gates, a
factorization that has to be known in advance. The LPDO learns this
factorization from the data: its bonds could carry correlations between
any neighboring qubits, and the data select those within the groups.
This makes it both a model of the noise and a reference against which
more restricted models can be measured, which is how we quantified the
share of each kind of noise in Sec.~\ref{sec:results}. In particular, it
revealed that most of what appears as correlated noise within each
group is local noise propagated by the gates. A model with local errors
before and after the layer and at initialization recovers 91 to 96\% of
its improvement, while noise acting on two qubits at once, such as the
coherent $ZZ$ terms, accounts for the rest.

The advantage of the LPDO grows with the size of the groups. The number
of parameters of a general channel grows as $16^m$ with the number $m$
of qubits it acts on, whereas that of the LPDO grows linearly with the
number of qubits at fixed bond dimension. For the pairs of the B
layers, the product of general channels is still the more economical
description, with 1488 independent parameters against 5838 effective
degrees of freedom for the LPDO. For the chains of three qubits of
Layer~A, the order is already reversed: the LPDO reaches the same
prediction with 974 effective degrees of freedom, about half of those
that the fitted product needs and an eighth of its nominal parameters.
Layers whose gates connect larger groups, such as ladders of CZ gates,
or channels that span several layers, whose groups merge, are therefore
where the LPDO becomes indispensable, since a general channel over such
groups quickly becomes intractable. A hybrid model, with general
channels within small groups, bonds of the LPDO between them, and local
errors placed where they occur, would combine the strengths of both.
The low degree of the heavy-hex lattice keeps the network exactly
contractible for the sixteen qubits studied here. Larger devices will
require approximate contractions or a layout of the network adapted to
the gates.

Three elements of the procedure proved important for the learned
channels to describe the device, and not only to predict its data. The
synthetic benchmark sets a lower bound on the resolution of the
extracted quantities, and separates those recovered reliably, such as
the phases of the gates, from those that are only orders of magnitude,
such as relaxation. The readout matrices, measured in the same session
and included in the model, prevent the channel from absorbing readout
errors as gate noise, and matrices from another session degrade the
prediction substantially. Finally, comparing the LPDO with models that
differ from it in specific ways shows which parts of the channel are
independent of the model. The coherent part is, but not the incoherent
one, which in Layer~A the data do not fix and in the B layers the LPDO
likely underestimates. A model can therefore reproduce the data while
describing part of the device incorrectly. The initialization errors of
Sec.~\ref{subsec:res_init} are an example: the LPDO absorbs them as
relaxation and correlated noise of the layer.

\subsection{Coherent errors and Pauli models without twirling}
\label{subsec:disc_coherent}

For circuits executed without twirling, the predictive power of a
noise model rests mainly on coherent errors. A single-qubit unitary on
every qubit, with only 48 parameters, recovers 63 to 76\% of the
improvement of the LPDO in the three layers, more than the sparse
Pauli-Lindblad model with four times as many parameters, while the
Pauli models recover less than a quarter of it. Coherent errors,
however, make up a minority of the infidelity of the CZ gates, with a
median of about 7\% in Layers A and B$_\text{even}$ and about a third
in B$_\text{odd}$. Both observations follow from the scaling discussed
in Sec.~\ref{subsec:bg_channels}. A coherent error of angle $\theta$
shifts the outcome probabilities to first order in $\theta$, but
contributes to the infidelity only to second order, so rotations of 0.1
to 0.2~rad, modest in terms of infidelity, dominate the outcomes of
individual circuits.

That a Pauli model fitted to untwirled data cannot describe these
errors is expected. What our comparison adds is how much of the
predictable structure it misses, and what it does with the errors it
cannot represent. The model built from the calibration data of the
manufacturer, which contains no coherent errors either, captures only
6 to 10\% of that structure, so metrics based on the infidelity, such
as those reported for each gate, describe the error budget of a gate
but not how a specific circuit will behave. A fitted Pauli model, in
turn, misattributes the coherent errors. In the pair Q86--Q87, the
Pauli-Lindblad model assigns a correlated stochastic rate of
$12\times10^{-3}$, where the LPDO finds none above the spurious level
of the benchmark, and a synthetic test shows that the combination of
the coherent $ZZ$ term of the pair with the $Z$ rotation of Q87 alone
produces a spurious rate of $3.5\times10^{-3}$. Where an error occurs
relative to the gate matters as well. Local errors before the gate,
such as the rotation of Q110 at the start of its CZ gates, and at
initialization reach the channel after the layer as several two-body
terms, whereas a model that places them where they occur describes
each with a single local parameter. With such a model, 208 parameters
recover 91 to 96\% of the improvement of the LPDO.

These results do not call into question the use of Pauli models in
error mitigation, which relies on Pauli twirling to make the noise a
Pauli channel by construction~\cite{Wallman2016,vandenBerg2023}. With
twirled data, Fern\'andez et al.~\cite{Fernandez2026} find that a
sparse Pauli-Lindblad model describes their device well, which is
complementary to our observations. Under twirling, a coherent rotation
of angle $\theta$ becomes a stochastic error with probability of order
$\theta^2/4$, which no longer dominates the outcomes and accumulates
linearly rather than quadratically with depth. The coherent errors do
not disappear, however. They become part of the stochastic noise that
mitigation must then cancel, at a sampling cost that grows
exponentially with the total error rate~\cite{Temme2017}.

The coherent errors are also the part of the noise that changes most
with the calibration of the device. After a recalibration, the models
of coherent errors retain only 58 to 65\% of their improvement, and the
rotation angles change far beyond their uncertainties. This contrasts
with the leading coherent errors of CX gates found by Kaufmann et
al.~\cite{Kaufmann2025}, which remained stable over several weeks of
daily recalibrations, and may reflect the different gates and devices.
Here, a model learned once has to be updated after a recalibration, at
least for its coherent part. Since a model of single-qubit unitaries,
with 48 parameters, captures most of the coherent errors, this update
requires far less data than a full characterization. Whether the
incoherent part can instead be learned once is suggested by the 92\%
of its improvement retained by the one-body Pauli channel, but this
fraction is poorly determined, and testing it requires models with
larger incoherent improvements over several calibrations.

\subsection{Initialization and readout}
\label{subsec:disc_init}

Readout errors have to be part of a noise model learned from untwirled
data, and have to be calibrated in the same session. Without them, the
learned channel absorbs them as relaxation, excitation and attenuation,
and the noise attributed to the gates roughly doubles without any
change in the prediction (Sec.~\ref{subsec:res_synthetic}). With
readout matrices from another session, the prediction of the LPDO
degrades by 3.2 to $4.3\times10^{-3}$~nats per shot, which in Layer~A
is 61\% of its improvement over the ideal circuit, and replacing the
measured matrices by those reported by the manufacturer degrades the
IBM model by a similar amount (Sec.~\ref{subsec:res_readout}). A
readout calibration should therefore be part of every characterization
run, rather than taken from the properties reported for the device.

A calibration within the session, however, does not separate the
errors of the measurement from those at initialization. The blocks
that prepare and measure computational basis states attribute to the
readout any residual population of the excited state at the start of
the circuit, and about half of the excess of our calibrated $P(1|0)$
over the reported values is consistent with such an error
(Sec.~\ref{subsec:res_init}). The two act at different points of the
circuit. A readout error flips the outcome at the end, whereas an
initialization error occurs before the gates and, through a CZ gate,
changes the phase of the partner qubit. Untwirled data on qubits
connected by CZ gates can therefore tell them apart, while a model that
treats the whole calibrated $P(1|0)$ as readout absorbs the
initialization error elsewhere: the LPDO learns it as relaxation and
correlated noise of the layer. The same confusion affects any method
that treats the calibration matrices as a pure measurement error, such
as readout-error mitigation by inverting them, when the circuit
contains entangling gates. This identification relies on our model of
the initialization error, a probability for each qubit to start in
$|1\rangle$. Errors of state preparation cannot in general be separated
from the noise of the gates~\cite{Chen2023}, and our data make only
part of them identifiable, on the qubits with CZ gates.

The origin of this error is not determined by our data. A residual
excited population at the start of each shot, for instance from an
incomplete reset between shots, is the simplest explanation, and is
consistent with its variation between sessions: in the control dataset,
measured twelve days later, the $P(1|0)$ of Q91 had dropped from 2.5 to
0.25\%. This hypothesis makes a testable prediction. The fitted
probabilities should decrease if the delay between shots is increased
or if the qubits are actively reset, which experiments with a variable
repetition delay could check directly.

\subsection{Limitations}
\label{subsec:disc_limitations}

The main limitations of this work concern what a single-layer
characterization can separate, what the data determine, the
assumptions of the model, the statistics of the comparisons, and the
scope of the data.

\emph{Errors of state preparation and measurement.} The single-qubit
gates that prepare the inputs and rotate the measurement bases differ
between settings, while the learned channel is one for all of them. It
therefore includes an average of their errors, which data from a
single layer cannot separate from the noise of the layer. Measured with
the empty-layer block of the control dataset, in a later session and
with preparation and basis rotation as separate gates, their coherent
part reaches about 60~mrad about $Z$. We have attributed to the gates
only what depends on the gate, such as the difference between the
rotations of a qubit with different partners, but the absolute angles
and infidelities we report still contain these errors. On the idle
qubits, moreover, the preparation and the basis rotation are merged
into a single gate, so their channel does not include dephasing during
the layer, and the noise of idle qubits and of qubits with CZ gates
cannot be compared directly. Errors at initialization are modeled only
in one of the baselines, not in the LPDO, which absorbs them as noise
of the layer. A self-consistent treatment of all these errors, as in
gate set tomography~\cite{Nielsen2021}, would require sequences that
amplify the noise of the layer.

\emph{What the data determine.} With random product settings, a
general channel on three qubits is only partly constrained by 800
settings: the training data fix 62\% of the parameters of the chains
of Layer~A, while they fix completely those of the pairs of the B
layers. The coherent part of the learned channels is independent of
the model, and the LPDO and the product of components agree on it to
within a few percent. The product assigns, however, 27 to 37\% more
infidelity to the gates than the LPDO, almost entirely in the
incoherent part. In Layer~A, this part is not fixed by the data, and
in the B layers the LPDO likely underestimates it, so the incoherent
quantities we report, such as the incoherent infidelities and
dephasing rates, are uncertain by up to about 40\%.

\emph{Assumptions of the model.} The LPDO describes a Markovian channel
that is the same for all settings and constant during a job, and the
readout is modeled as independent across qubits. We find no drift of
the coherent errors within a job: a common drift of the qubits of a
layer would be detected above 4 to 6~mrad, and that of a single qubit
above 6.5 to 13.0~mrad, which would contribute at most $10^{-4}$ to the
learned dephasing. Fluctuations faster than our time windows, of about
90~s, are not tested. Each layer is characterized on its own, between
state preparation and measurement, and the channel learned for it need
not describe the same layer when it is embedded in a deeper circuit.
Leakage out of the computational subspace is not modeled, and could
contribute to the noise of the spectator qubits and to the non-unital
terms of unclear origin found in Q110 and Q112.

\emph{Reduced channels.} The channels of single qubits and pairs are
obtained with the remaining qubits in the maximally mixed state, so a
coherent coupling to a qubit outside the subsystem appears as
incoherent noise within it, of about $1.6\times10^{-3}$ for a $ZZ$ term
of 56~mrad. In Layer~A, the pairs are obtained from the chains of three
qubits, so sums over its pairs count Q97 and Q98 twice.

\emph{Resolution and statistics.} The resolution of the extracted
quantities was calibrated on a single synthetic channel of Layer~A,
with the configuration $(2,2)$, two realizations of the shots, and no
setting-dependent errors or drift, and is assumed similar for the B
layers, which use the configuration $(4,2)$ and contain larger
rotations. The thresholds follow a heuristic rule, without a stated
false-positive rate, and relaxation is underestimated by the pipeline.
The uncertainties of the main quantities come from bootstraps over the
settings, but those of the LPDO itself only from the variability
between independent trainings, which was measured in Layer~A, while
each configuration of the B layers was trained once. The validation settings serve both to stop training and to select the configuration, so the differences on them are biased by this choice, and the physical conclusions are therefore drawn from the test settings.

\subsection{Outlook}
\label{subsec:disc_outlook}

Several extensions follow directly from our comparison. A hybrid model,
with general channels within the groups of qubits connected by the
gates, bonds of the LPDO between them, and local errors placed before
the gates and at initialization, would combine the economy of the
product for small groups, the ability of the LPDO to learn correlations
that are not known in advance, and the compact description of
propagated local errors. Learning curves, obtained by training on
subsets of the data, would locate the size of the groups at which the
LPDO becomes the more economical description, and would show whether
the saturation of the model is set by the noise of the device or by the
amount of data. The spread in the incoherent part of the channels
points to a related question: which settings, beyond random product
states and Pauli bases, would constrain the directions of the channel
that the present data leave free.

On larger devices, the factorization found here also suggests how to
scale the method. Fern\'andez et al.~\cite{Fernandez2026} extract the
channels of sublayers by cutting the network between groups of qubits,
which relies on the correlations being confined to these groups. Our
results support this assumption for untwirled data as well, since the
bonds that cross between the groups of a layer carry no measurable
predictive information. Beyond the sixteen qubits studied here, the
network can no longer be contracted exactly, and approximate
contractions, or networks whose layout follows the gates of each layer
rather than the full connectivity of the device, will be needed. The
low degree of the heavy-hex lattice makes it a favorable case for both.

Beyond the method itself, two of our observations open directions
that the same protocol can address. The initialization errors make a
concrete prediction: if they come from an incomplete reset between
shots, the fitted probabilities should decrease when the delay between
shots is increased or the qubits are actively reset, which untwirled
data on qubits connected by CZ gates can test directly. The dependence
of the coherent errors on the partner of each gate, and the noise of
the spectator qubits, show in turn that a gate is not fully described
by its own error. Learning the same gates in isolation and within
different layers would separate the error of each gate from that
induced by the gates acting on its neighbors, an effect that benchmarks
of full layers~\cite{McKay2023} do not resolve.

\section{Conclusions}
\label{sec:conclusions}

We have learned the noise of three layers of CZ gates on 16 qubits of
an IBM heavy-hex processor from untwirled tomographic data, with an
LPDO whose network follows the connectivity of the device. For the
learned channels to describe the device, and not only to predict its
data, three elements of the procedure proved important: a selection of
the model on held-out data, in which each comparison between
configurations answers a physical question; a calibration of the
resolution of the extracted quantities on synthetic data with known
noise; and readout errors measured in the same session and included in
the model. Without them, the noise attributed to the gates roughly
doubles while the prediction does not change, and with matrices from
another session the prediction of the LPDO degrades substantially.

Without twirling, the predictions are dominated by coherent errors,
even though these make up a minority of the infidelity in every gate. Pauli models recover less than a quarter of the
improvement of the LPDO over the ideal circuit, and they misattribute
the errors they cannot represent. The correlations that matter are
confined to the qubits connected by each gate, and most of them are not
genuinely two-body noise but local errors that the gates propagate, so
a model that places these errors where they occur, before the gates and
at initialization, describes them with a few local parameters. Part of the error measured by the readout calibration acts instead
before the CZ gates, most simply as a residual excited population at
initialization, and accounts for about half of the excess of our
calibrated readout errors over the reported ones. The coherent errors also change appreciably after a
recalibration of the device, so a model of them has to be updated.

The LPDO finds this structure without assuming it, and provides the
reference against which the restricted models are measured. Its
advantage grows with the size of the groups of qubits connected by the
gates: for pairs, a product of general channels over the groups is the
more economical description, while for chains of three qubits the LPDO
already reaches the same prediction with about half the degrees of
freedom. The coherent part of the learned channels is independent of
the model, whereas the incoherent part differs by about 40\% between
models. A good prediction is therefore not enough to establish a
correct description: the LPDO predicts these data well, and yet it attributes to the layer errors that occur before the gates. For circuits
executed without twirling, a noise model must include coherent errors,
place them where they occur, and be validated beyond its predictive
performance.

\begin{acknowledgments}
We would like to thank the quantum computing team at LKS Next for their support and collaboration in the development of this project—an excellent demonstration of LKS Next’s commitment to research and to the talent of our young researchers. We acknowledge BasQ-Ikerbasque for access to the
IBM machines that allowed us to complete this project.

\end{acknowledgments}

\appendix

\section{Analysis of the learned channels}
\label{app:ptm}

This appendix describes how the learned channels are analyzed in
Sec.~\ref{sec:results}: how they are reduced to small subsystems, how
their coherent, stochastic and non-unital components are separated,
and how the resolution of each extracted quantity is calibrated with
synthetic data.

\subsection{Reduced Pauli transfer matrices}
\label{app:reduced_ptm}

\begin{figure}[t]
\centering
\includegraphics[width=\columnwidth]{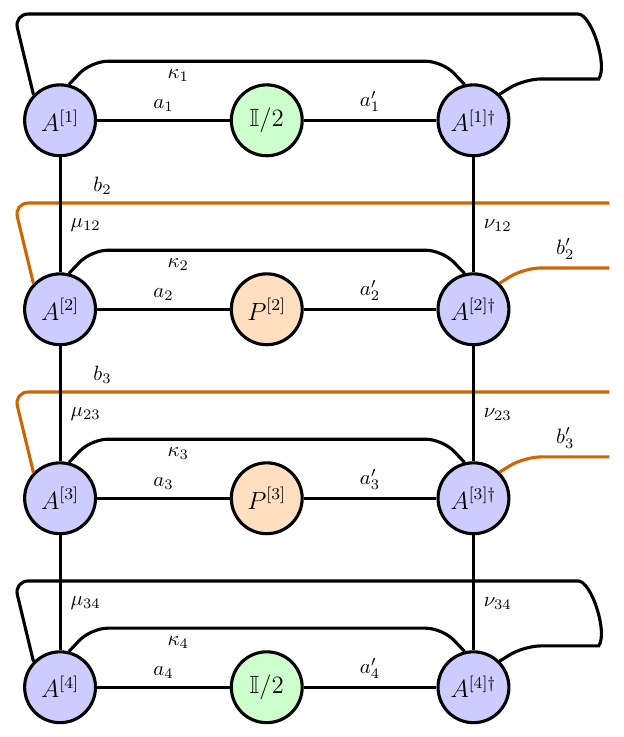}
\caption{Tensor network that computes the reduced PTM of a target pair
of qubits, shown for four qubits along a path of the subgraph.
Background qubits (1 and 4) are fed the maximally mixed state, and
their outputs $b_i$ and $b'_i$ are joined, which traces them out. Target
qubits (2 and 3) are fed a Pauli operator, and their outputs are left
open (orange), so that the contraction yields the action of the channel
on that operator.}
\label{fig:reduced_ptm}
\end{figure}

The PTM of the full 16-qubit channel has $4^{16}\times4^{16}$ entries
and cannot be computed. We therefore analyze reduced channels acting on
a target subsystem of $m$ qubits, with $m$ between one and three,
obtained by tracing out the remaining qubits of the subgraph. Since the
learned channel $\Lambda_\theta$ describes the noise that acts after the
ideal layer, it is analyzed on its own, without applying the CZ gates,
so that its input can be any product of single-qubit operators. The
qubits outside the target are fed the maximally mixed state
$\mathbb{I}/2$ and traced out at the output, by closing their output
indices with the identity. Since the channel is linear, its action on a
Pauli operator $P_b$ of the subsystem can be computed directly, even
though $P_b$ is not a physical state, by feeding it to the inputs of the
target qubits and leaving their outputs open, as shown in
Fig.~\ref{fig:reduced_ptm}. The reduced PTM is then
\begin{equation}
    R_{ab} = \frac{1}{2^m}\,\mathrm{Tr}\!\left[P_a\,
    \mathrm{Tr}_\text{rest}\!\left(\Lambda_\theta\!\left(P_b \otimes
    \tfrac{\mathbb{I}}{2}^{\otimes(16-m)}\right)\right)\right],
    \label{eq:reduced_ptm}
\end{equation}
which requires $4^m$ exact contractions. Since the learned channel is
only approximately trace preserving, $R$ is normalized by its first
entry, $R_{00}=\mathrm{Tr}[\Lambda_\theta(\mathbb{I}/2^{16})]$, which
differs from one by at most $0.2\%$ in the models of this work.

The reduced channel depends on the state assigned to the qubits outside
the target. With the maximally mixed state, a coherent coupling between
a target qubit and one outside it is averaged over the states of the
latter and appears in $R$ as incoherent noise. For instance, a
conditional rotation $\exp(-i\theta\,Z\otimes Z/2)$ with
$\theta=56$~mrad attenuates the transverse components of the target
qubit by $1-\cos\theta\approx1.6\times10^{-3}$, which would be read as
dephasing. For this reason, pairs connected by a CZ gate are always
analyzed together, and the incoherent noise of single qubits that take
part in a CZ gate includes this contribution. In Layer~A, the four
pairs are obtained from the two chains of three qubits, so the coupling
of each pair with the third qubit of its chain enters it in the same
way, and sums over the pairs of this layer count Q97 and Q98 twice.

Since $\Lambda_\theta$ describes the noise alone, a noiseless layer
corresponds to the identity channel, whose reduced PTM is the identity.
Any departure of $R$ from the identity is therefore attributed to the
noise. Its overall size is summarized by the average gate infidelity
\begin{equation}
    r = 1 - \frac{d\,F_\text{pro}+1}{d+1}, \qquad
    F_\text{pro} = \frac{\mathrm{Tr}(R)}{d^2},
    \label{eq:infidelity}
\end{equation}
with $d=2^m$. For a reduced channel, $r$ is not the infidelity of a
single gate: it includes the noise of all the gates that act on the
subsystem during the layer and the averaged errors of state preparation
and measurement, although it is defined in the same way. Its comparison
with the errors reported for the gates of the device is given in
Appendix~\ref{app:coherence}.

\subsection{Coherent, stochastic and non-unital components}
\label{app:components}

The first column of $R$ outside the identity, $R_{a0}$, describes the
non-unital part of the channel, that is, its tendency to drive the
qubits towards a particular state, such as $|0\rangle$ under energy
relaxation. The remaining block, the unital part $T$, describes how the
Pauli components of the state are rotated and shrunk. To separate its
coherent and stochastic parts without linearizing, we use the polar
decomposition $T=O\,S$, into an orthogonal matrix $O$ and a positive
semidefinite matrix $S$, which always exists and is unique when $T$ is
invertible. For a single qubit, $O$ is a rotation of the Bloch sphere,
with angle
\begin{equation}
    \theta = \arccos\!\left(\frac{\mathrm{Tr}(O)-1}{2}\right)
    \label{eq:polar_angle}
\end{equation}
and axis given by the eigenvector of $O$ with eigenvalue 1. The
attenuations of the Pauli components, $a_k = 1-S_{kk}$, measure the
stochastic noise with the rotation removed. We refer to their
transverse mean, $a_\perp=(a_x+a_y)/2$, as the transverse attenuation.
It includes half of any relaxation, and is distinct from the rate of
pure dephasing, $\gamma_\varphi = a_\perp - a_z/2$, which removes the
transverse contribution of relaxation and is the one reported in
Sec.~\ref{sec:results}.

We define the incoherent part of the infidelity, $r_S$, as the
infidelity of the channel whose unital block is $S$. This is the
channel that remains after the rotation $O$ has been undone, since the
unital block of $O^{T}R$ is $S$ and the infidelity depends only on the
trace of this block. For a single qubit,
$r_S=(a_x+a_y+a_z)/6$. The coherent part is the remainder,
$r_\text{coh}=r-r_S$, which is never negative, since
$\mathrm{Tr}(OS)\leq\mathrm{Tr}(S)$ for any orthogonal $O$ and positive
semidefinite $S$. The coherent fraction of the error is then
$r_\text{coh}/r = 1-r_S/r$. For a single qubit and a channel close to the identity, $O$ is the PTM of a unitary, and $r_\text{coh}$ is the infidelity that an ideal
unitary correction would remove. For $m\geq2$, $O$ is an orthogonal
matrix of dimension $4^m-1$ that need not correspond to a unitary, and
correlated dissipative processes can also contribute to it, so the
decomposition should be read as an operational definition. As a check
that does not depend on it, $r_S$ is bounded from below by the
incoherent infidelity set by the unitarity of the
channel~\cite{Wallman2015}. In the channels of the pairs learned by the LPDO, the two agree to
within $0.1\times10^{-3}$. At these noise levels, however, their
difference is of second order in the noise, and the same agreement
holds for strongly anisotropic attenuation, such as pure dephasing.
This check therefore does not test the isotropy of the attenuation,
which we report directly through the ratio $a_z/a_\perp$
(Sec.~\ref{subsec:res_structure}).

The rotation angles extracted in this way do not depend on the
LPDO. The single-qubit model with unitaries and one-body Pauli noise of
Sec.~\ref{subsec:baselines}, which fits the rotations directly, gives
angles that agree with those of the polar decomposition of the learned
channels with a median difference of 1.3 to 2.4~mrad, depending on the
layer. %TODO-B

\subsection{Effective generators}
\label{app:generators}

To identify the physical processes behind each channel, we compute its
effective generator, $G=\log R$, defined so that
$R=e^{G}$~\cite{BlumeKohout2022}. For a single qubit, the
antisymmetric part of the unital block of $G$ gives the rotation
vector, and its diagonal gives the decay rates
$\Gamma_x,\Gamma_y,\Gamma_z$ of the three Pauli components. To first
order in the noise, these rates coincide with the attenuations of
Appendix~\ref{app:components}, and give the same rate of pure
dephasing, $\gamma_\varphi=(\Gamma_x+\Gamma_y)/2-\Gamma_z/2$. They are
combined into rates of relaxation and excitation, $\gamma_\downarrow$
and $\gamma_\uparrow$, through $\Gamma_z=\gamma_\downarrow+\gamma_\uparrow$
and $G_{z0}=\gamma_\downarrow-\gamma_\uparrow$. The components $G_{x0}$
and $G_{y0}$, which no relaxation or dephasing process produces, are
reported as a transverse shift. For a pair of qubits $i$ and $j$, the
correlated part of the generator is
\begin{equation}
    C = \log R_{ij} - \left(G_i\otimes\mathbb{I} +
    \mathbb{I}\otimes G_j\right),
    \label{eq:correlated_generator}
\end{equation}
where $R_{ij}$ is the reduced PTM of the pair and $G_i$ and $G_j$ are
the single-qubit generators. The antisymmetric part of $C$ is projected
onto the two-body Pauli Hamiltonians $P\otimes Q$, which gives the
angles $\theta_{PQ}$ of the correlated coherent errors. We use the
convention $U=\exp(-i\,\theta_{PQ}\,P\otimes Q/2)$, so that
$\theta_{PQ}$ is the rotation angle in the corresponding two-qubit
subspace, and a term $\theta_{ZZ}$ corresponds to a conditional phase
of $2\theta_{ZZ}$. The diagonal of $C$ gives the rates $\lambda_{PQ}$
of correlated stochastic errors, which can be compared directly with
the two-body rates of a sparse Pauli-Lindblad model. For a unitary channel, $G$ is exactly antisymmetric, so its
antisymmetric part describes the coherent errors. We checked on exact two-qubit channels
that this procedure does not generate transverse two-body terms, such
as $YZ$, from combinations of local rotations, conditional phases,
dephasing and relaxation in which they are absent. Finally, as a single measure of the correlation between two qubits,
regardless of its origin, we use the Frobenius norm
$c_{ij}=\|R_{ij}-R_i\otimes R_j\|_F$. It is a coarser measure than the
terms $\theta_{PQ}$. For a coherent $ZZ$ term alone,
$c_{ij}^2=8\sin^2\theta_{ZZ}+4\sin^4\theta_{ZZ}$, so
$c_{ij}\simeq2\sqrt2\,\theta_{ZZ}$, and its threshold of $0.054$
(Table~\ref{tab:resolution}) corresponds to $\theta_{ZZ}\approx19$~mrad,
against 8.5~mrad for $\theta_{PQ}$ itself, or to a stochastic $ZZ$ rate
of about $7\times10^{-3}$.

\subsection{Resolution of the extracted quantities}
\label{app:resolution}

Since the quantities above are extracted from a model trained on finite
data, their resolution is calibrated on the synthetic data of
Sec.~\ref{subsec:res_synthetic}, generated from a known channel with
the same settings, number of shots and readout errors as the hardware.
For each class of quantity, Table~\ref{tab:resolution} reports the
largest value recovered when the true value is zero, the
root-mean-square error when it is not, and the threshold above which we
consider a value reliable, taken as the larger of twice each of them.
Rotations and two-body Hamiltonian terms are recovered with errors of
5--7\%, and pure dephasing with an error of about 20\%. Relaxation is
underestimated in all cases, with between 2\% and 65\% of its true
value recovered, so we report it, together with the other non-unital
components, only as an order of magnitude. We have not established
whether this is due to the absolute threshold of the convergence
criterion or to the initialization at the identity.

These thresholds come from a single synthetic channel, of Layer~A with
the configuration $(2,2)$, without errors that depend on the setting or
drift, and we assume a similar resolution for the other layers, which
use the configuration $(4,2)$ and contain rotations of up to 196~mrad,
against at most 150~mrad in the synthetic channel. Some kinds of noise
take only a few nonzero true values in this channel, or none, so their
root-mean-square error is estimated from few values or not at all. The
rule of twice the larger of the two is a heuristic, with no stated
false-positive rate. The thresholds are therefore a lower bound on the
resolution of the hardware data, rather than calibrated confidence
limits.

\begin{figure*}[t]
\centering
\includegraphics[width=\textwidth]{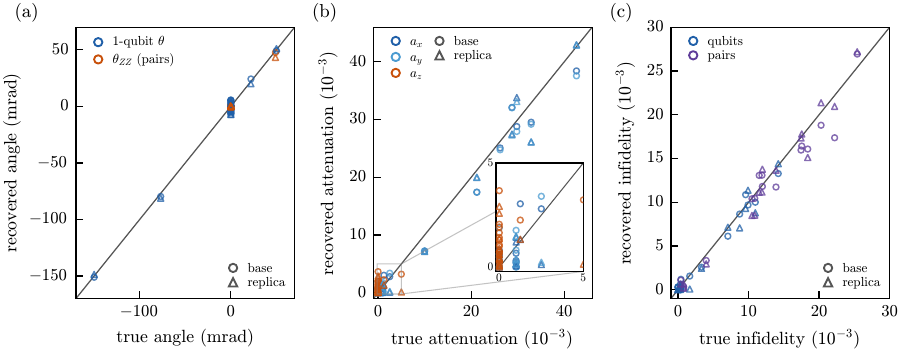}
\caption{Quantities recovered from the model trained on synthetic data
for Layer~A with the configuration $(2,2)$, against their true values,
for two independent realizations of the shots. (a)~Single-qubit
rotation angles and two-body terms $\theta_{ZZ}$. (b)~Attenuations of
the Pauli components, with the region of small values enlarged.
(c)~Average gate infidelity of single qubits and neighboring pairs. The
diagonal marks perfect recovery.}
\label{fig:benchmark}
\end{figure*}

\begin{table}[t]
\centering
\small
\setlength{\tabcolsep}{5pt}
\begin{tabular}{@{}l|ccc@{}}
Quantity & Spurious & RMS & Threshold \\
\hline
Rotation $|\theta|$ (mrad)          & 7.2   & 3.5   & 14    \\
Two-body term $\theta_{PQ}$ (mrad)  & 3.7   & 4.25  & 8.5   \\
Transverse $a_\perp$                & 0.72  & 2.7   & 5.4   \\
Longitudinal $\Gamma_z$             & 3.7   & 3.7   & 7.4   \\
Dephasing $\gamma_\varphi$          & 1.5   & 3.4   & 6.8   \\
Relaxation $\gamma_\downarrow$      & 3.5   & 3.7   & 7.3   \\
Excitation $\gamma_\uparrow$        & 1.1   & ---   & 2.2   \\
Transverse shift                    & 4.0   & ---   & 7.9   \\
Two-body rate $\lambda_{PQ}$        & 0.8   & 2.7   & 5.5   \\
Correlation $c_{ij}$                & 0.019 & 0.027 & 0.054 \\
Infidelity $r$, qubit               & 0.34  & 0.85  & 1.7   \\
Infidelity $r$, pair                & ---   & 1.6   & 3.1   \\
\end{tabular}
\caption{Resolution of the quantities extracted from the learned
channels, calibrated on the two realizations of the synthetic data for
Layer~A. Attenuations, rates and infidelities are in units of
$10^{-3}$, per layer, and $c_{ij}$ is dimensionless. Spurious: the
largest value recovered when the true value is zero. RMS: the
root-mean-square error when it is not. The RMS errors of $\theta_{PQ}$,
$\Gamma_z$ and $\gamma_\downarrow$ come from only two nonzero true
values, and dashes mark quantities with no zero or no nonzero true
value in the synthetic channel. Threshold: the larger of twice the spurious value and twice the RMS
error, computed from the unrounded values, above which a value is
considered reliable.}
\label{tab:resolution}
\end{table}

\section{Computational cost}
\label{app:cost}

All models were trained on a single NVIDIA T4 GPU with 15.6~GB of
memory, using PyTorch~2.11 and \texttt{opt\_einsum}~3.4 with CUDA~13.0.
The parameters are stored as single-precision real and imaginary
parts, and the network is contracted in single-precision complex
arithmetic. Each epoch consists of 80 updates, with batches of 10
settings and 150 shots per setting. Times are measured as the mean of
several updates after a warm-up one, and peak memory over a full
update, including the backward pass and the optimizer step.

As described in Sec.~\ref{subsec:model_contraction}, evaluating the
loss one shot at a time is dominated by the fixed overhead of each
contraction call on the GPU. Grouping all the shots of a setting into a
single call reduces the time per epoch by more than an order of
magnitude.\footnote{The reduction was about a factor of ten in the
first implementation of the model, and about a factor of 70 for the
current one, extrapolated from a few updates without vectorization.}
Table~\ref{tab:cost} reports the resulting cost for every
configuration of the model selection grid.

\begin{table}[t]
\centering
\begin{tabular}{c|c|r|r|r}
$\chi_b$ & $\chi_\kappa$ & Parameters & Memory (GB) & Time (s) \\
\hline
1 & 1  & 128     & 0.02 & 40 \\
1 & 2  & 256     & 0.02 & 38 \\
1 & 4  & 512     & 0.02 & 39 \\
2 & 1  & 576     & 0.05 & 45 \\
2 & 2  & 1\,152  & 0.05 & 43 \\
2 & 4  & 2\,304  & 0.05 & 44 \\
4 & 1  & 3\,200  & 0.98 & 43 \\
4 & 2  & 6\,400  & 0.97 & 42 \\
4 & 4  & 12\,800 & 0.97 & 44 \\
6 & 1  & 9\,408  & 9.63 & 66 \\
6 & 2  & 18\,816 & 9.60 & 66 \\
6 & 4  & 37\,632 & 9.60 & 67 \\
6 & 8  & 75\,264 & 9.60 & 67 \\
6 & 16 & 150\,528& 9.60 & 68 \\
\hline
8 & 4  & 82\,944 & $>15.3$ & --- \\
\end{tabular}
\caption{Number of real parameters, peak GPU memory and time per epoch
for every configuration of Layer~A, with batches of 10 settings. The
configuration with $\chi_b=8$ exceeds the memory of the GPU.}
\label{tab:cost}
\end{table}

The memory depends only on the bond dimension, from 0.02~GB at
$\chi_b=1$ to 9.6~GB at $\chi_b=6$, and not on the Kraus dimension. It
is dominated by the intermediate tensors at the degree-three qubits,
whose bond indices contribute a factor $\chi_b^{6}$ once both the
tensor and its conjugate are included. The time per epoch is almost
constant, about 40~s, up to $\chi_b=4$, where the overhead of the
contraction calls still dominates, and rises to about 67~s at
$\chi_b=6$. As a result, the largest configuration of the grid, with
more than a thousand times as many parameters as the smallest, takes
less than twice as long per epoch.

With batches of 10 settings, a bond dimension of $\chi_b=8$ exceeds
the memory of the GPU. With a single setting per batch it fits, with a
peak of 10.4~GB, but each setting takes 2.5~s, so an epoch takes about
34~minutes, around 47 times longer than for the selected configuration
of Layer~A. Besides being impractical, this would change the number of
updates per epoch with respect to the rest of the grid, so the
configurations would no longer be compared under the same conditions.
For these reasons, $\chi_b=6$ is the largest bond dimension explored in
this work. Reaching beyond it would require either a GPU with
substantially more memory or a different training strategy, such as
accumulating gradients over several settings while holding only one in
memory at a time, or contracting the network in smaller blocks.

The baselines of Sec.~\ref{subsec:baselines} are fitted on a CPU. Even
the product of general channels, the largest of them, takes a few
seconds per chain of three qubits and less than one per pair, since
each component is fitted independently. This cost grows as $d^4$ with
the dimension $d$ of a component, that is, as $16^{m}$ with its number
of qubits $m$, whereas the cost of the LPDO is set by its bond
dimension and does not require the layer to factorize into small
components.

\section{Ablation study}
\label{app:ablation}

This appendix examines how the main choices of the training procedure
affect the learned model, for the selected configuration $(2,2)$ of
Layer~A. Each choice is changed with all others fixed, and the
resulting models are compared on the validation settings.

\subsection{Architecture, initialization and subsampling}
\label{app:ablation_training}

Table~\ref{tab:ablation} reports a sequence of models in which each
step changes one choice with respect to the previous one. In step 1,
the LPDO learns the full noisy process $\mathcal{E}$, including the
ideal gates, from random tensors, after a preliminary stage that
restores trace preservation. Step 2 adopts the residual formulation of
Sec.~\ref{subsec:model_residual}, and corresponds to the procedure of
Mangini et al.~\cite{Mangini2024}, with random tensors and the same
preliminary stage. Step 3 replaces the random tensors by the
initialization at the identity of Sec.~\ref{subsec:optimization},
step 4 adds the measured readout matrices, and step 5, the selected
procedure, renews the subsample of shots at every epoch. An additional
model, 1b, learns the full process as in step 1 but starts from the
ideal layer instead of random tensors.

\begin{table}[t]
\centering
\begin{tabular}{c|l|r|r}
Step & Change & $\Delta$ ($z$) & Epochs \\
\hline
1  & Full process, random start   & ---            & 600$^\ast$ \\
2  & Residual formulation          & 15.3 (5.6)     & 430 \\
3  & Identity initialization       & 1.6 (5.7)      & 220 \\
4  & Readout matrices              & $-0.2$ ($-0.7$) & 185 \\
5  & Renewed subsample             & 0.6 (4.3)      & 185 \\
\hline
1b & Full process, ideal start     & 16.5 (6.1)     & 195 \\
\end{tabular}
\caption{Ablation of the training procedure for the configuration
$(2,2)$ of Layer~A. $\Delta$ is the improvement in validation loss with
respect to the previous step, in units of $10^{-3}$~nats per shot, with
the paired statistic $z$, and for 1b with respect to step 1. Step 2
corresponds to the procedure of Ref.~\cite{Mangini2024}, and step 5 is
the procedure used in this work. $^\ast$Step 1 reached the limit of 600
epochs without converging.}
\label{tab:ablation}
\end{table}

The largest effect comes from where the optimization starts. From
random tensors, the model that learns the full process does not
converge within 600 epochs, while the same model started from the
ideal layer, 1b, converges in 195 epochs to a loss
$16.5\times10^{-3}$~nats lower. The residual formulation started from
random tensors, step 2, converges, but needs twice as many epochs as
when started from the identity, step 3, and reaches a loss
$1.6\times10^{-3}$~nats higher. With a good initialization, in
contrast, the two formulations perform almost equally, with a
difference of $0.4\times10^{-3}$~nats between 1b and 3 ($z=2.0$). The
benefit of the residual formulation is therefore mainly one of
interpretation, since its learned channel is directly the noise of the
layer and can be analyzed without separating it from the action of the
gates. The preliminary stage that restores trace preservation converged
in both cases without reinitialization. Renewing the subsample of shots
at every epoch brings a small but significant improvement,
$0.6\times10^{-3}$~nats ($z=4.3$), at the cost of about 25\% more time
per epoch.

\subsection{Readout}
\label{app:ablation_readout}

Adding the measured readout matrices, step 4, does not change the
quality of the prediction ($z=-0.7$), but it changes what the learned
channel describes (Sec.~\ref{subsec:res_synthetic}). Consider a readout
error that turns a 1 into a 0 with probability $e_1=P(0|1)$ and a 0
into a 1 with probability $e_0=P(1|0)$. Since it acts after the basis
rotation, in every basis it shrinks the measured expectation value by
$e_0+e_1$ and shifts it by $e_1-e_0$ towards the outcome 0, that is,
towards the eigenstate with eigenvalue $+1$. In the $Z$ basis, this
coincides to first order with relaxation and excitation at rates
$\gamma_\downarrow=e_1$ and $\gamma_\uparrow=e_0$, which shift the
Bloch vector by $t_z=e_1-e_0$ towards $|0\rangle$. In the $X$ and $Y$
bases, however, relaxation would attenuate the transverse components by
only half as much, and would not shift them. The map equivalent to a
readout error therefore attenuates the three components equally and
shifts them along $(1,1,1)$, which is completely positive only if
$\sqrt{3}\,|e_1-e_0|\leq e_0+e_1$. This condition holds for thirteen of
the sixteen qubits of Table~\ref{tab:readout}, whose readout errors the
LPDO can therefore absorb exactly, which explains why including the
readout matrices does not change the prediction. It fails only for the
most asymmetric ones, Q92, Q110 and Q112.

The differences between the channels learned without and with the
readout matrices, steps 3 and 4, follow these predictions
(Fig.~\ref{fig:ablation_readout}). The excitation is particularly
telling. In Q108 and Q88, whose readout errors are almost symmetric, it
appears with a rate equal to their $P(1|0)$, which no thermal process
explains. In Q91, the qubit with the largest readout errors, the
learned relaxation increases by $35\times10^{-3}$, matching its
$P(0|1)$, and its infidelity triples. Two models trained with the
readout matrices differ by three to five times less than steps 3 and 4,
so these differences are not due to the variability of training.

The synthetic data of Sec.~\ref{subsec:res_synthetic} show the same
mechanism with a known ground truth. When the data are generated with
the readout error $P(0|1)$ of Q91 increased by 0.5 percentage points
with respect to the matrix used in training, the learned channel
absorbs half of this difference as relaxation of Q91, shifts the
recovered two-body term $\theta_{ZZ}$ of Q91--Q98 from 48 to 32~mrad,
and produces a spurious correlation of 0.037 in a neighboring pair.
Readout errors that are not accounted for therefore contaminate not
only the single-qubit noise but also the two-body quantities extracted
from the model. The readout of Q91 has the largest errors of the
subgraph, with $P(1|0)=2.5\%$ and $P(0|1)=3.5\%$, and, together with
that of Q108, the largest drift during the jobs, of up to 0.4
percentage points (Appendix~\ref{app:readout}), comparable to the
difference tested here. The quantities that involve Q91 are therefore
flagged in Sec.~\ref{sec:results}.

\section{Readout calibration}
\label{app:readout}

Table~\ref{tab:readout} reports the readout errors of the sixteen
qubits measured in the main dataset, averaged over the calibration
blocks of the three jobs, which comprise 156\,000 shots in total. These
are the matrices used in training. The table also gives the change of
each error between the calibration blocks at the beginning and at the
end of the jobs, about 15~min apart, with the three jobs combined, and
the values reported by the manufacturer for the same day. Only two
changes exceed twice their uncertainty: $P(1|0)$ of Q91, by
$0.40\pm0.14$ percentage points, and $P(0|1)$ of Q108, by
$0.32\pm0.10$. In individual jobs, only 2 of the 96 changes exceed three
times their uncertainty, where 0.3 would be expected by chance, and
both are below 0.4 percentage points. The measured $P(1|0)$ exceeds the
reported value on several of the qubits with CZ gates, most strongly on
Q91 and Q108. About half of this excess is consistent with an error at
initialization (Sec.~\ref{subsec:res_init}).

\begin{table*}[t]
\centering
\small
\setlength{\tabcolsep}{4pt}
\begin{tabular}{c|cc|cc|cc}
 & \multicolumn{2}{c|}{Measured} & \multicolumn{2}{c|}{Change}
 & \multicolumn{2}{c}{Reported} \\
Qubit & $P(1|0)$ & $P(0|1)$ & $\Delta P(1|0)$ & $\Delta P(0|1)$
& $P(1|0)$ & $P(0|1)$ \\
\hline
Q86  & 0.16 & 0.52 & $-0.04(4)$  & $+0.09(6)$  & 0.27 & 0.73 \\
Q87  & 0.14 & 0.46 & $+0.05(3)$  & $+0.04(7)$  & 0.81 & 0.78 \\
Q88  & 0.99 & 1.19 & $0.00(9)$   & $-0.05(10)$ & 0.29 & 0.85 \\
Q89  & 0.60 & 0.86 & $-0.08(8)$  & $+0.07(8)$  & 0.15 & 0.63 \\
Q90  & 0.20 & 0.72 & $+0.07(5)$  & $+0.10(7)$  & 0.10 & 0.71 \\
Q91  & 2.54 & 3.50 & $\mathbf{+0.40(14)}$ & $-0.04(17)$ & 0.24 & 0.85 \\
Q92  & 0.05 & 0.54 & $-0.02(2)$  & $+0.09(6)$  & 0.44 & 0.81 \\
Q97  & 0.23 & 0.71 & $-0.01(5)$  & $+0.02(7)$  & 0.71 & 0.93 \\
Q98  & 0.35 & 0.76 & $+0.02(5)$  & $-0.04(8)$  & 0.20 & 0.49 \\
Q106 & 0.47 & 0.74 & $-0.11(7)$  & $-0.05(7)$  & 0.12 & 0.88 \\
Q107 & 0.14 & 0.45 & $+0.02(4)$  & $+0.11(6)$  & 0.12 & 0.37 \\
Q108 & 1.38 & 1.30 & $+0.06(12)$ & $\mathbf{+0.32(10)}$ & 0.49 & 1.00 \\
Q109 & 0.43 & 1.04 & $+0.07(7)$  & $+0.05(8)$  & 0.27 & 0.73 \\
Q110 & 0.01 & 0.71 & $0.00(1)$   & $-0.07(8)$  & 0.17 & 0.63 \\
Q111 & 0.36 & 0.91 & $0.00(5)$   & $+0.01(10)$ & 0.49 & 0.88 \\
Q112 & 0.03 & 1.05 & $-0.01(2)$  & $+0.04(10)$ & 0.34 & 0.76 \\
\end{tabular}
\caption{Readout errors of the sixteen qubits in the main dataset, in
percent. Measured: averaged over the calibration blocks of the three
jobs and used in training, with binomial uncertainties between 0.01 and
0.08 percentage points. Change: between the calibration blocks at the
beginning and at the end of the jobs, with the three jobs combined, in
percentage points, with its binomial uncertainty in the last digits in
parentheses; changes larger than twice their uncertainty are in bold.
Reported: values given by the manufacturer for the same day.}
\label{tab:readout}
\end{table*}

\section{Convergence of training}
\label{app:convergence}

All the configurations of the model selection grid were trained with
the protocol of Sec.~\ref{sec:training}. The 28 configurations that
were trained to completion converge in 185 to 205 epochs, far below
the cap of 600, and at the end of training the contribution of the
penalty, $\eta\,\delta_\text{TP}$, is below the statistical uncertainty
of the validation loss in all of them, with
$|\delta_\text{TP}|\leq1.2\times10^{-3}$. The trace of the learned
channels, $\mathrm{Tr}[\Lambda_\theta(\rho'_{\boldsymbol\alpha})]$, is
1.0016 to 1.0017 in all configurations, almost entirely a global scale
that the normalization of the probabilities removes. A configuration
with $(\chi_b,\chi_\kappa)=(8,4)$ was only tested for feasibility and
not trained.

\begin{figure*}[t]
\centering
\includegraphics[width=\textwidth]{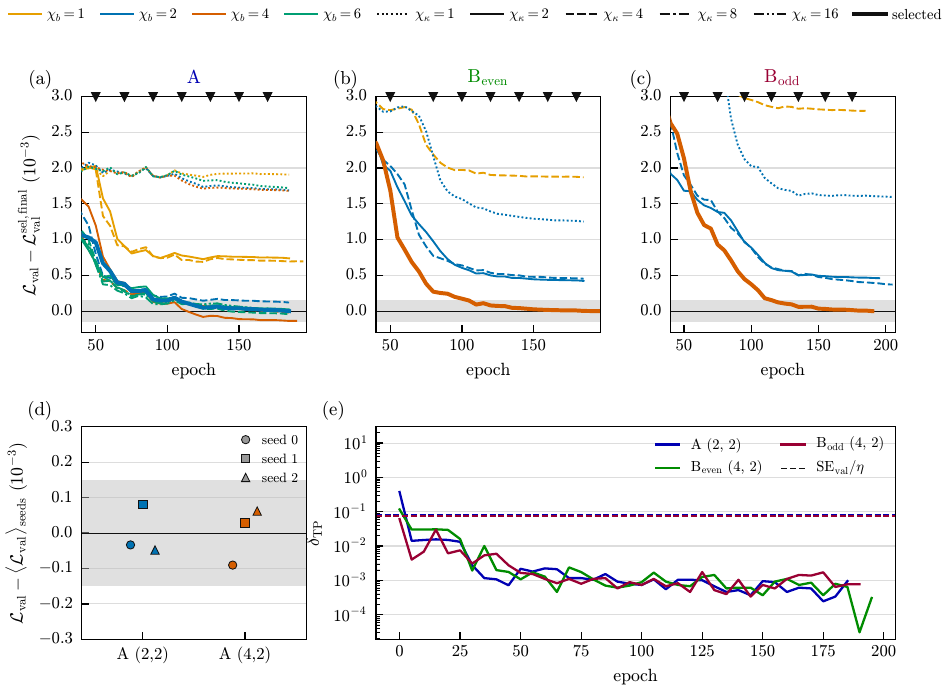}
\caption{Convergence of training. (a)--(c)~Validation loss minus the
final validation loss of the selected configuration of each layer
[$(\chi_b,\chi_\kappa)=(2,2)$ in Layer~A and $(4,2)$ in the B layers],
in units of $10^{-3}$~nats per shot, for all the configurations trained
in that layer. Color encodes the bond dimension and line style the
Kraus dimension, and the selected configuration is drawn thicker.
Curves above the plotted range lie outside it in the first epochs. The
grey band, $\pm0.15\times10^{-3}$~nats, is the variability of the final
validation loss between independent trainings. Triangles on the upper
axis mark the halvings of the learning rate of the selected
configuration, which differ slightly between configurations because
they are set by the convergence test. (d)~Final validation loss of
three independent trainings of the configurations $(2,2)$ and $(4,2)$
of Layer~A, relative to their mean. (e)~Trace-preservation penalty
$\delta_\text{TP}$ of the selected configurations against the epoch.
Dashed lines mark the statistical uncertainty of the validation loss
divided by $\eta$, below which the penalty is negligible.}
\label{fig:convergence}
\end{figure*}

In practice, the learning rate is halved at almost every check, about
every 20 epochs from epoch 30 onwards, so that the schedule acts as an
annealing. In 25 of the 28 configurations, the best validation loss is
reached at the last evaluation or within 5 epochs of it, so the loss is
still decreasing when training stops
[Fig.~\ref{fig:convergence}(a)--(c)]. This remaining decrease is,
however, smaller than the variability between independent trainings.
Over the last 50 epochs, the validation loss of the selected
configurations changes by at most 0.064, 0.034 and
$0.061\times10^{-3}$~nats in Layers A, B$_\text{even}$ and
B$_\text{odd}$, within the $\pm0.15\times10^{-3}$~nats that separate
independent trainings. The three exceptions are the product
configurations of Layer~A, with $\chi_b=1$, which reach their best
validation loss earlier, at epochs 95 to 125. Two further checks show
that the schedule does not limit the selected models. Retraining the
leading configurations of Layer~A with the significance test alone,
without the absolute threshold, made training 1.4 to 1.7 times longer
and changed the validation loss by at most $1.7\times10^{-4}$~nats.
Retraining them with different random seeds, which change the initial
perturbation and the order of the batches, gives final validation
losses within $\pm0.1\times10^{-3}$~nats of their mean
[Fig.~\ref{fig:convergence}(d)]. The trace-preservation penalty drops
below the statistical uncertainty of the validation loss within the
first ten epochs, and stays one to two orders of magnitude below it
from epoch 30 onwards [Fig.~\ref{fig:convergence}(e)], so it does not
influence the final part of training.

Table~\ref{tab:losses} gives the absolute validation losses. In
Layer~A, all configurations from $(2,2)$ onwards lie within
$1.4\times10^{-4}$~nats of it, within the variability between
trainings, up to 150\,528 parameters. In the B layers, $(4,2)$ improves
on $(2,2)$ by 0.4 to $0.5\times10^{-3}$~nats, while $(2,4)$ does not, so
the additional capacity that these layers require lies in the bonds,
not in the Kraus dimension.

\begin{table}[t]
\centering
\small
\setlength{\tabcolsep}{4pt}
\begin{tabular}{c|ccc}
$(\chi_b,\chi_\kappa)$ & Layer A & B$_\text{even}$ & B$_\text{odd}$ \\
\hline
$(1,2)$ / $(1,4)$ & 8.32593 & 8.56730 & 8.45820 \\
$(2,1)$ & 8.32689 & 8.56668 & 8.45700 \\
$(2,2)$ & \textbf{8.32520} & 8.56585 & 8.45586 \\
$(2,4)$ & 8.32532 & 8.56588 & 8.45577 \\
$(4,2)$ & 8.32506 & \textbf{8.56543} & \textbf{8.45540} \\
$(4,4)$ & 8.32518 & --- & --- \\
$(6,\chi_\kappa)$, $\chi_\kappa=2$--16 & 8.32516--8.32522 & --- & --- \\
\end{tabular}
\caption{Validation loss, in nats per shot, of the configurations
trained in each layer. The product configuration is $(1,2)$ in
Layer~A and $(1,4)$ in the B layers. The selected configurations are
in bold. The variability between independent trainings is about
$1.5\times10^{-4}$~nats.}
\label{tab:losses}
\end{table}

\section{Comparison with the coherence times}
\label{app:coherence}

To place the learned noise in context, we compare it with the noise
that the coherence times and gate errors reported by the manufacturer
for the day of the main dataset would imply. For a qubit idle during a
layer of duration $t$, a Markovian model gives a relaxation
$\gamma_\downarrow\simeq t/T_1$ and, with the convention of
Appendix~\ref{app:components}, a pure dephasing
$\gamma_\varphi\simeq t/T_\varphi$, with $1/T_\varphi=1/T_2-1/(2T_1)$,
for the durations of 136, 84 and 68~ns of the three layers.
Table~\ref{tab:coherence} compares these values with those learned by
the LPDO on the qubits with CZ gates. The expected dephasing ranges
from 0.16 to $4.4\times10^{-3}$, the largest values corresponding to
the qubits with the shortest $T_2$, Q89 (18~$\mu$s), Q87 (32~$\mu$s)
and Q108 (48~$\mu$s), while the learned one ranges from 1.1 to
$29\times10^{-3}$, with a median ratio of about 20. Only Q108 in
Layer~B$_\text{even}$ falls below its expected value. For relaxation,
the expected values range from 0.24 to $1.15\times10^{-3}$, and the
learned ones from 0.44 to $22\times10^{-3}$, with a median ratio of
about 11.

Table~\ref{tab:czpairs} compares the reduced channels of the pairs with
the error reported for their CZ gates, $\varepsilon_\text{CZ}$, between
1.1 and $6.2\times10^{-3}$. Their incoherent part $r_S$ is 2.1 to 13.4
times larger, with a median of 5.5. The infidelity expected from the coherence times of the two qubits
alone over the duration of the layer, 0.4 to $2.4\times10^{-3}$, is
smaller still. The ratio is smallest for the pairs
with the largest reported errors, Q87--Q88 and Q88--Q89, and largest in
Layer~A, for Q87--Q97 and Q91--Q98.

These quantities are not equivalent, and the comparison does not
identify the origin of the difference. The reported errors come from randomized benchmarking of the gates,
which converts coherent errors into stochastic ones, so that they
contribute only at second order in their angle, and excludes the
errors of state preparation and measurement. The learned
channels, in contrast, include the noise of all the qubits of the pair
during the whole layer, the errors of the single-qubit gates of state
preparation and measurement, whose dephasing reaches up to
$8\times10^{-3}$ in the empty-layer block, and the initialization errors
of Sec.~\ref{subsec:res_init}, which account for the largest apparent
relaxation, that of Q91. The noise of a layer is therefore not that of
its qubits idle for the same time, but the comparison does not
determine which of these contributions dominates.

\begin{table*}[t]
\centering
\small
\setlength{\tabcolsep}{4pt}
\begin{tabular}{c|cc|cc|cc|cc}
 & & & \multicolumn{2}{c|}{Layer A}
 & \multicolumn{2}{c|}{Layer B$_\text{even}$}
 & \multicolumn{2}{c}{Layer B$_\text{odd}$} \\
Qubit & $T_1$ & $T_2$ & $\gamma_\varphi$ & $\gamma_\downarrow$
& $\gamma_\varphi$ & $\gamma_\downarrow$
& $\gamma_\varphi$ & $\gamma_\downarrow$ \\
\hline
Q86  & 196 & 173 & --- & --- & 0.27 / 12.3 & 0.43 / 4.4 & --- & --- \\
Q87  & 288 & 32  & 4.03 / 21.2 & 0.47 / 5.3 & 2.49 / 8.7 & 0.29 / 3.6
& 2.02 / 18.9 & 0.24 / 8.2 \\
Q88  & 213 & 95  & --- & --- & 0.69 / 10.1 & 0.39 / 1.4
& 0.56 / 12.0 & 0.32 / 3.8 \\
Q89  & 171 & 18  & --- & --- & 4.36 / 26.7 & 0.49 / 3.8
& 3.53 / 19.7 & 0.40 / 2.8 \\
Q90  & 278 & 225 & --- & --- & 0.22 / 28.6 & 0.30 / 0.4
& 0.18 / 13.9 & 0.24 / 1.0 \\
Q91  & 283 & 134 & 0.77 / 15.7 & 0.48 / 22.2 & 0.48 / 5.5 & 0.30 / 16.9
& 0.39 / 9.2 & 0.24 / 13.6 \\
Q92  & 211 & 213 & --- & --- & --- & --- & 0.16 / 24.2 & 0.32 / 0.5 \\
Q97  & 118 & 171 & 0.22 / 20.5 & 1.15 / 0.5 & --- & --- & --- & --- \\
Q98  & 265 & 202 & 0.42 / 19.8 & 0.51 / 0.9 & --- & --- & --- & --- \\
Q106 & 285 & 214 & --- & --- & --- & --- & 0.20 / 1.8 & 0.24 / 2.3 \\
Q107 & 230 & 172 & 0.49 / 2.2 & 0.59 / 8.7 & 0.30 / 10.1 & 0.36 / 2.1
& 0.25 / 3.5 & 0.30 / 4.7 \\
Q108 & 217 & 48  & --- & --- & 1.57 / 1.1 & 0.39 / 4.7
& 1.27 / 4.5 & 0.31 / 4.2 \\
Q109 & 220 & 86  & --- & --- & 0.79 / 11.8 & 0.38 / 3.1
& 0.64 / 12.9 & 0.31 / 1.0 \\
Q110 & 172 & 167 & --- & --- & 0.26 / 12.6 & 0.49 / 10.3
& 0.21 / 8.6 & 0.39 / 4.9 \\
Q111 & 284 & 179 & 0.52 / 9.4 & 0.48 / 2.4 & 0.32 / 6.8 & 0.30 / 6.5
& 0.26 / 11.4 & 0.24 / 3.3 \\
Q112 & 248 & 227 & --- & --- & 0.20 / 8.1 & 0.34 / 2.6 & --- & --- \\
\end{tabular}
\caption{Coherence times reported by the manufacturer for the day of the
main dataset, in $\mu$s, and pure dephasing $\gamma_\varphi$ and
relaxation $\gamma_\downarrow$ per layer, in units of $10^{-3}$, given
as the value expected from these times for a qubit idle during the
layer followed by the value learned by the LPDO
(Fig.~\ref{fig:noisemap}). The expected values are $\gamma_\varphi=t/T_\varphi$,
with $1/T_\varphi=1/T_2-1/(2T_1)$, and $\gamma_\downarrow=t/T_1$, with
$t$ the duration of the layer. Only the qubits that take part in a CZ
gate of each layer are shown.}
\label{tab:coherence}
\end{table*}

\begin{table}[t]
\centering
\small
\setlength{\tabcolsep}{4pt}
\begin{tabular}{c|c|c|cc|c|c}
Layer & Pair & $\varepsilon_\text{CZ}$ & $r$ & $r_S$
& $r_S/\varepsilon_\text{CZ}$ & $r_{T_1,T_2}$ \\
\hline
A & Q87--Q97  & 1.13 & 16.6 & 15.1 & 13.4 & 2.34 \\
  & Q91--Q98  & 1.49 & 18.9 & 18.1 & 12.1 & 0.87 \\
  & Q97--Q107 & 1.55 & 13.9 & 9.2  & 5.9  & 0.98 \\
  & Q98--Q111 & 1.96 & 12.5 & 12.4 & 6.3  & 0.77 \\
\hline
B$_\text{even}$ & Q86--Q87   & 1.44 & 17.5 & 9.5  & 6.6 & 1.39 \\
  & Q88--Q89   & 6.20 & 16.1 & 14.6 & 2.4 & 2.37 \\
  & Q90--Q91   & 2.13 & 12.8 & 12.2 & 5.7 & 0.52 \\
  & Q107--Q108 & 1.62 & 5.3  & 5.2  & 3.2 & 1.05 \\
  & Q109--Q110 & 1.41 & 10.8 & 9.8  & 6.9 & 0.77 \\
  & Q111--Q112 & 1.51 & 6.5  & 6.3  & 4.2 & 0.46 \\
\hline
B$_\text{odd}$ & Q87--Q88   & 6.03 & 21.2 & 12.9 & 2.1 & 1.25 \\
  & Q89--Q90   & 2.17 & 14.3 & 10.3 & 4.7 & 1.74 \\
  & Q91--Q92   & 1.75 & 16.2 & 11.4 & 6.5 & 0.44 \\
  & Q106--Q107 & 1.39 & 6.1  & 3.8  & 2.8 & 0.39 \\
  & Q108--Q109 & 1.42 & 9.1  & 6.3  & 4.4 & 1.01 \\
  & Q110--Q111 & 1.39 & 14.5 & 7.5  & 5.4 & 0.44 \\
\end{tabular}
\caption{Error of each CZ gate reported by the manufacturer for the day
of the main dataset, $\varepsilon_\text{CZ}$, compared with the
average gate infidelity $r$ of the reduced channel of the pair learned
by the LPDO and its incoherent part $r_S$
(Appendix~\ref{app:components}). The last column gives the infidelity
expected from the coherence times of the two qubits alone over the
duration of the layer. All values except the ratio are in units of
$10^{-3}$. The reported error comes from randomized benchmarking of the gate, whereas the learned channel describes the whole layer
on the pair, including the errors of state preparation and
measurement, so the two are not expected to coincide.}
\label{tab:czpairs}
\end{table}

\bibliographystyle{apsrev4-2}
\bibliography{referencias}

\begin{thebibliography}{34}%
\makeatletter
\providecommand \@ifxundefined [1]{%
 \@ifx{#1\undefined}
}%
\providecommand \@ifnum [1]{%
 \ifnum #1\expandafter \@firstoftwo
 \else \expandafter \@secondoftwo
 \fi
}%
\providecommand \@ifx [1]{%
 \ifx #1\expandafter \@firstoftwo
 \else \expandafter \@secondoftwo
 \fi
}%
\providecommand \natexlab [1]{#1}%
\providecommand \enquote  [1]{``#1''}%
\providecommand \bibnamefont  [1]{#1}%
\providecommand \bibfnamefont [1]{#1}%
\providecommand \citenamefont [1]{#1}%
\providecommand \href@noop [0]{\@secondoftwo}%
\providecommand \href [0]{\begingroup \@sanitize@url \@href}%
\providecommand \@href[1]{\@@startlink{#1}\@@href}%
\providecommand \@@href[1]{\endgroup#1\@@endlink}%
\providecommand \@sanitize@url [0]{\catcode `\\12\catcode `\$12\catcode `\&12\catcode `\#12\catcode `\^12\catcode `\_12\catcode `\%12\relax}%
\providecommand \@@startlink[1]{}%
\providecommand \@@endlink[0]{}%
\providecommand \url  [0]{\begingroup\@sanitize@url \@url }%
\providecommand \@url [1]{\endgroup\@href {#1}{\urlprefix }}%
\providecommand \urlprefix  [0]{URL }%
\providecommand \Eprint [0]{\href }%
\providecommand \doibase [0]{https://doi.org/}%
\providecommand \selectlanguage [0]{\@gobble}%
\providecommand \bibinfo  [0]{\@secondoftwo}%
\providecommand \bibfield  [0]{\@secondoftwo}%
\providecommand \translation [1]{[#1]}%
\providecommand \BibitemOpen [0]{}%
\providecommand \bibitemStop [0]{}%
\providecommand \bibitemNoStop [0]{.\EOS\space}%
\providecommand \EOS [0]{\spacefactor3000\relax}%
\providecommand \BibitemShut  [1]{\csname bibitem#1\endcsname}%
\let\auto@bib@innerbib\@empty
%</preamble>
\bibitem [{\citenamefont {Preskill}(2018)}]{Preskill2018}%
  \BibitemOpen
  \bibfield  {author} {\bibinfo {author} {\bibfnamefont {J.}~\bibnamefont {Preskill}},\ }\href {https://doi.org/10.22331/q-2018-08-06-79} {\bibfield  {journal} {\bibinfo  {journal} {Quantum}\ }\textbf {\bibinfo {volume} {2}},\ \bibinfo {pages} {79} (\bibinfo {year} {2018})},\ \Eprint {https://arxiv.org/abs/1801.00862} {arXiv:1801.00862} \BibitemShut {NoStop}%
\bibitem [{\citenamefont {Temme}\ \emph {et~al.}(2017)\citenamefont {Temme}, \citenamefont {Bravyi},\ and\ \citenamefont {Gambetta}}]{Temme2017}%
  \BibitemOpen
  \bibfield  {author} {\bibinfo {author} {\bibfnamefont {K.}~\bibnamefont {Temme}}, \bibinfo {author} {\bibfnamefont {S.}~\bibnamefont {Bravyi}},\ and\ \bibinfo {author} {\bibfnamefont {J.~M.}\ \bibnamefont {Gambetta}},\ }\href {https://doi.org/10.1103/PhysRevLett.119.180509} {\bibfield  {journal} {\bibinfo  {journal} {Physical Review Letters}\ }\textbf {\bibinfo {volume} {119}},\ \bibinfo {pages} {180509} (\bibinfo {year} {2017})},\ \Eprint {https://arxiv.org/abs/1612.02058} {arXiv:1612.02058} \BibitemShut {NoStop}%
\bibitem [{\citenamefont {Filippov}\ \emph {et~al.}(2023)\citenamefont {Filippov}, \citenamefont {Leahy}, \citenamefont {Rossi},\ and\ \citenamefont {Garc{\'\i}a-P{\'e}rez}}]{Filippov2023}%
  \BibitemOpen
  \bibfield  {author} {\bibinfo {author} {\bibfnamefont {S.}~\bibnamefont {Filippov}}, \bibinfo {author} {\bibfnamefont {M.}~\bibnamefont {Leahy}}, \bibinfo {author} {\bibfnamefont {M.~A.~C.}\ \bibnamefont {Rossi}},\ and\ \bibinfo {author} {\bibfnamefont {G.}~\bibnamefont {Garc{\'\i}a-P{\'e}rez}},\ }\href {https://doi.org/10.48550/arXiv.2307.11740} {\bibinfo {title} {Scalable tensor-network error mitigation for near-term quantum computing}} (\bibinfo {year} {2023}),\ \Eprint {https://arxiv.org/abs/2307.11740} {arXiv:2307.11740 [quant-ph]} \BibitemShut {NoStop}%
\bibitem [{\citenamefont {van~den Berg}\ \emph {et~al.}(2023)\citenamefont {van~den Berg}, \citenamefont {Minev}, \citenamefont {Kandala},\ and\ \citenamefont {Temme}}]{vandenBerg2023}%
  \BibitemOpen
  \bibfield  {author} {\bibinfo {author} {\bibfnamefont {E.}~\bibnamefont {van~den Berg}}, \bibinfo {author} {\bibfnamefont {Z.~K.}\ \bibnamefont {Minev}}, \bibinfo {author} {\bibfnamefont {A.}~\bibnamefont {Kandala}},\ and\ \bibinfo {author} {\bibfnamefont {K.}~\bibnamefont {Temme}},\ }\href {https://doi.org/10.1038/s41567-023-02042-2} {\bibfield  {journal} {\bibinfo  {journal} {Nature Physics}\ }\textbf {\bibinfo {volume} {19}},\ \bibinfo {pages} {1116} (\bibinfo {year} {2023})},\ \Eprint {https://arxiv.org/abs/2201.09866} {arXiv:2201.09866} \BibitemShut {NoStop}%
\bibitem [{\citenamefont {Wallman}\ and\ \citenamefont {Emerson}(2016)}]{Wallman2016}%
  \BibitemOpen
  \bibfield  {author} {\bibinfo {author} {\bibfnamefont {J.~J.}\ \bibnamefont {Wallman}}\ and\ \bibinfo {author} {\bibfnamefont {J.}~\bibnamefont {Emerson}},\ }\href {https://doi.org/10.1103/PhysRevA.94.052325} {\bibfield  {journal} {\bibinfo  {journal} {Physical Review A}\ }\textbf {\bibinfo {volume} {94}},\ \bibinfo {pages} {052325} (\bibinfo {year} {2016})},\ \Eprint {https://arxiv.org/abs/1512.01098} {arXiv:1512.01098} \BibitemShut {NoStop}%
\bibitem [{\citenamefont {{IBM Quantum}}(2026)}]{IBMSamplerOptions}%
  \BibitemOpen
  \bibfield  {author} {\bibinfo {author} {\bibnamefont {{IBM Quantum}}},\ }\href@noop {} {\bibinfo {title} {Sampler options}},\ \bibinfo {howpublished} {\url{https://quantum.cloud.ibm.com/docs/en/guides/sampler-options}} (\bibinfo {year} {2026}),\ \bibinfo {note} {accessed 27 October 2026}\BibitemShut {NoStop}%
\bibitem [{\citenamefont {Sanders}\ \emph {et~al.}(2016)\citenamefont {Sanders}, \citenamefont {Wallman},\ and\ \citenamefont {Sanders}}]{Sanders2016}%
  \BibitemOpen
  \bibfield  {author} {\bibinfo {author} {\bibfnamefont {Y.~R.}\ \bibnamefont {Sanders}}, \bibinfo {author} {\bibfnamefont {J.~J.}\ \bibnamefont {Wallman}},\ and\ \bibinfo {author} {\bibfnamefont {B.~C.}\ \bibnamefont {Sanders}},\ }\href {https://doi.org/10.1088/1367-2630/18/1/012002} {\bibfield  {journal} {\bibinfo  {journal} {New Journal of Physics}\ }\textbf {\bibinfo {volume} {18}},\ \bibinfo {pages} {012002} (\bibinfo {year} {2016})},\ \Eprint {https://arxiv.org/abs/1501.04932} {arXiv:1501.04932} \BibitemShut {NoStop}%
\bibitem [{\citenamefont {Hashim}\ \emph {et~al.}(2021)\citenamefont {Hashim}, \citenamefont {Naik}, \citenamefont {Morvan}, \citenamefont {Ville}, \citenamefont {Mitchell}, \citenamefont {Kreikebaum}, \citenamefont {Davis}, \citenamefont {Smith}, \citenamefont {Iancu}, \citenamefont {O'Brien}, \citenamefont {Hincks}, \citenamefont {Wallman}, \citenamefont {Emerson},\ and\ \citenamefont {Siddiqi}}]{Hashim2021}%
  \BibitemOpen
  \bibfield  {author} {\bibinfo {author} {\bibfnamefont {A.}~\bibnamefont {Hashim}}, \bibinfo {author} {\bibfnamefont {R.~K.}\ \bibnamefont {Naik}}, \bibinfo {author} {\bibfnamefont {A.}~\bibnamefont {Morvan}}, \bibinfo {author} {\bibfnamefont {J.-L.}\ \bibnamefont {Ville}}, \bibinfo {author} {\bibfnamefont {B.}~\bibnamefont {Mitchell}}, \bibinfo {author} {\bibfnamefont {J.~M.}\ \bibnamefont {Kreikebaum}}, \bibinfo {author} {\bibfnamefont {M.}~\bibnamefont {Davis}}, \bibinfo {author} {\bibfnamefont {E.}~\bibnamefont {Smith}}, \bibinfo {author} {\bibfnamefont {C.}~\bibnamefont {Iancu}}, \bibinfo {author} {\bibfnamefont {K.~P.}\ \bibnamefont {O'Brien}}, \bibinfo {author} {\bibfnamefont {I.}~\bibnamefont {Hincks}}, \bibinfo {author} {\bibfnamefont {J.~J.}\ \bibnamefont {Wallman}}, \bibinfo {author} {\bibfnamefont {J.}~\bibnamefont {Emerson}},\ and\ \bibinfo {author} {\bibfnamefont {I.}~\bibnamefont {Siddiqi}},\ }\href {https://doi.org/10.1103/PhysRevX.11.041039} {\bibfield  {journal} {\bibinfo  {journal} {Phys.
  Rev. X}\ }\textbf {\bibinfo {volume} {11}},\ \bibinfo {pages} {041039} (\bibinfo {year} {2021})},\ \Eprint {https://arxiv.org/abs/2010.00215} {arXiv:2010.00215} \BibitemShut {NoStop}%
\bibitem [{\citenamefont {Flammia}\ \emph {et~al.}(2012)\citenamefont {Flammia}, \citenamefont {Gross}, \citenamefont {Liu},\ and\ \citenamefont {Eisert}}]{Flammia2012}%
  \BibitemOpen
  \bibfield  {author} {\bibinfo {author} {\bibfnamefont {S.~T.}\ \bibnamefont {Flammia}}, \bibinfo {author} {\bibfnamefont {D.}~\bibnamefont {Gross}}, \bibinfo {author} {\bibfnamefont {Y.-K.}\ \bibnamefont {Liu}},\ and\ \bibinfo {author} {\bibfnamefont {J.}~\bibnamefont {Eisert}},\ }\href {https://doi.org/10.1088/1367-2630/14/9/095022} {\bibfield  {journal} {\bibinfo  {journal} {New Journal of Physics}\ }\textbf {\bibinfo {volume} {14}},\ \bibinfo {pages} {095022} (\bibinfo {year} {2012})}\BibitemShut {NoStop}%
\bibitem [{\citenamefont {Huang}\ \emph {et~al.}(2020)\citenamefont {Huang}, \citenamefont {Kueng},\ and\ \citenamefont {Preskill}}]{Huang2020}%
  \BibitemOpen
  \bibfield  {author} {\bibinfo {author} {\bibfnamefont {H.-Y.}\ \bibnamefont {Huang}}, \bibinfo {author} {\bibfnamefont {R.}~\bibnamefont {Kueng}},\ and\ \bibinfo {author} {\bibfnamefont {J.}~\bibnamefont {Preskill}},\ }\href {https://doi.org/10.1038/s41567-020-0932-7} {\bibfield  {journal} {\bibinfo  {journal} {Nature Physics}\ }\textbf {\bibinfo {volume} {16}},\ \bibinfo {pages} {1050} (\bibinfo {year} {2020})}\BibitemShut {NoStop}%
\bibitem [{\citenamefont {Flammia}\ and\ \citenamefont {Wallman}(2020)}]{Flammia2020}%
  \BibitemOpen
  \bibfield  {author} {\bibinfo {author} {\bibfnamefont {S.~T.}\ \bibnamefont {Flammia}}\ and\ \bibinfo {author} {\bibfnamefont {J.~J.}\ \bibnamefont {Wallman}},\ }\href {https://doi.org/10.1145/3408039} {\bibfield  {journal} {\bibinfo  {journal} {ACM Transactions on Quantum Computing}\ }\textbf {\bibinfo {volume} {1}},\ \bibinfo {pages} {3:1} (\bibinfo {year} {2020})},\ \Eprint {https://arxiv.org/abs/1907.12976} {arXiv:1907.12976} \BibitemShut {NoStop}%
\bibitem [{\citenamefont {Harper}\ \emph {et~al.}(2020)\citenamefont {Harper}, \citenamefont {Flammia},\ and\ \citenamefont {Wallman}}]{Harper2020}%
  \BibitemOpen
  \bibfield  {author} {\bibinfo {author} {\bibfnamefont {R.}~\bibnamefont {Harper}}, \bibinfo {author} {\bibfnamefont {S.~T.}\ \bibnamefont {Flammia}},\ and\ \bibinfo {author} {\bibfnamefont {J.~J.}\ \bibnamefont {Wallman}},\ }\href {https://doi.org/10.1038/s41567-020-0992-8} {\bibfield  {journal} {\bibinfo  {journal} {Nature Physics}\ }\textbf {\bibinfo {volume} {16}},\ \bibinfo {pages} {1184} (\bibinfo {year} {2020})}\BibitemShut {NoStop}%
\bibitem [{\citenamefont {Chen}\ \emph {et~al.}(2023)\citenamefont {Chen}, \citenamefont {Liu}, \citenamefont {Otten}, \citenamefont {Seif}, \citenamefont {Fefferman},\ and\ \citenamefont {Jiang}}]{Chen2023}%
  \BibitemOpen
  \bibfield  {author} {\bibinfo {author} {\bibfnamefont {S.}~\bibnamefont {Chen}}, \bibinfo {author} {\bibfnamefont {Y.}~\bibnamefont {Liu}}, \bibinfo {author} {\bibfnamefont {M.}~\bibnamefont {Otten}}, \bibinfo {author} {\bibfnamefont {A.}~\bibnamefont {Seif}}, \bibinfo {author} {\bibfnamefont {B.}~\bibnamefont {Fefferman}},\ and\ \bibinfo {author} {\bibfnamefont {L.}~\bibnamefont {Jiang}},\ }\href {https://doi.org/10.1038/s41467-022-35759-4} {\bibfield  {journal} {\bibinfo  {journal} {Nature Communications}\ }\textbf {\bibinfo {volume} {14}},\ \bibinfo {pages} {52} (\bibinfo {year} {2023})},\ \Eprint {https://arxiv.org/abs/2206.06362} {arXiv:2206.06362} \BibitemShut {NoStop}%
\bibitem [{\citenamefont {Samach}\ \emph {et~al.}(2022)\citenamefont {Samach}, \citenamefont {Greene}, \citenamefont {Borregaard}, \citenamefont {Christandl}, \citenamefont {Barreto}, \citenamefont {Kim}, \citenamefont {McNally}, \citenamefont {Melville}, \citenamefont {Niedzielski}, \citenamefont {Sung}, \citenamefont {Rosenberg}, \citenamefont {Schwartz}, \citenamefont {Yoder}, \citenamefont {Orlando}, \citenamefont {Wang}, \citenamefont {Gustavsson}, \citenamefont {Kjaergaard},\ and\ \citenamefont {Oliver}}]{Samach2022}%
  \BibitemOpen
  \bibfield  {author} {\bibinfo {author} {\bibfnamefont {G.~O.}\ \bibnamefont {Samach}}, \bibinfo {author} {\bibfnamefont {A.}~\bibnamefont {Greene}}, \bibinfo {author} {\bibfnamefont {J.}~\bibnamefont {Borregaard}}, \bibinfo {author} {\bibfnamefont {M.}~\bibnamefont {Christandl}}, \bibinfo {author} {\bibfnamefont {J.}~\bibnamefont {Barreto}}, \bibinfo {author} {\bibfnamefont {D.~K.}\ \bibnamefont {Kim}}, \bibinfo {author} {\bibfnamefont {C.~M.}\ \bibnamefont {McNally}}, \bibinfo {author} {\bibfnamefont {A.}~\bibnamefont {Melville}}, \bibinfo {author} {\bibfnamefont {B.~M.}\ \bibnamefont {Niedzielski}}, \bibinfo {author} {\bibfnamefont {Y.}~\bibnamefont {Sung}}, \bibinfo {author} {\bibfnamefont {D.}~\bibnamefont {Rosenberg}}, \bibinfo {author} {\bibfnamefont {M.~E.}\ \bibnamefont {Schwartz}}, \bibinfo {author} {\bibfnamefont {J.~L.}\ \bibnamefont {Yoder}}, \bibinfo {author} {\bibfnamefont {T.~P.}\ \bibnamefont {Orlando}}, \bibinfo {author} {\bibfnamefont {J.~I.-J.}\ \bibnamefont {Wang}}, \bibinfo {author}
  {\bibfnamefont {S.}~\bibnamefont {Gustavsson}}, \bibinfo {author} {\bibfnamefont {M.}~\bibnamefont {Kjaergaard}},\ and\ \bibinfo {author} {\bibfnamefont {W.~D.}\ \bibnamefont {Oliver}},\ }\href {https://doi.org/10.1103/PhysRevApplied.18.064056} {\bibfield  {journal} {\bibinfo  {journal} {Physical Review Applied}\ }\textbf {\bibinfo {volume} {18}},\ \bibinfo {pages} {064056} (\bibinfo {year} {2022})},\ \Eprint {https://arxiv.org/abs/2105.02338} {arXiv:2105.02338} \BibitemShut {NoStop}%
\bibitem [{\citenamefont {Kaufmann}\ \emph {et~al.}(2025)\citenamefont {Kaufmann}, \citenamefont {Rojkov},\ and\ \citenamefont {Reiter}}]{Kaufmann2025}%
  \BibitemOpen
  \bibfield  {author} {\bibinfo {author} {\bibfnamefont {N.}~\bibnamefont {Kaufmann}}, \bibinfo {author} {\bibfnamefont {I.}~\bibnamefont {Rojkov}},\ and\ \bibinfo {author} {\bibfnamefont {F.}~\bibnamefont {Reiter}},\ }\href {https://doi.org/10.1103/PhysRevApplied.23.034014} {\bibfield  {journal} {\bibinfo  {journal} {Physical Review Applied}\ }\textbf {\bibinfo {volume} {23}},\ \bibinfo {pages} {034014} (\bibinfo {year} {2025})},\ \Eprint {https://arxiv.org/abs/2307.08741} {arXiv:2307.08741} \BibitemShut {NoStop}%
\bibitem [{\citenamefont {Carignan-Dugas}\ \emph {et~al.}(2024)\citenamefont {Carignan-Dugas}, \citenamefont {Ranu},\ and\ \citenamefont {Dreher}}]{CarignanDugas2024}%
  \BibitemOpen
  \bibfield  {author} {\bibinfo {author} {\bibfnamefont {A.}~\bibnamefont {Carignan-Dugas}}, \bibinfo {author} {\bibfnamefont {S.~K.}\ \bibnamefont {Ranu}},\ and\ \bibinfo {author} {\bibfnamefont {P.}~\bibnamefont {Dreher}},\ }\href {https://doi.org/10.22331/q-2024-06-13-1367} {\bibfield  {journal} {\bibinfo  {journal} {Quantum}\ }\textbf {\bibinfo {volume} {8}},\ \bibinfo {pages} {1367} (\bibinfo {year} {2024})},\ \Eprint {https://arxiv.org/abs/2303.09945} {arXiv:2303.09945} \BibitemShut {NoStop}%
\bibitem [{\citenamefont {van~den Berg}\ \emph {et~al.}(2025)\citenamefont {van~den Berg}, \citenamefont {Mitchell}, \citenamefont {Wei},\ and\ \citenamefont {Malekakhlagh}}]{vandenBerg2025}%
  \BibitemOpen
  \bibfield  {author} {\bibinfo {author} {\bibfnamefont {E.}~\bibnamefont {van~den Berg}}, \bibinfo {author} {\bibfnamefont {B.}~\bibnamefont {Mitchell}}, \bibinfo {author} {\bibfnamefont {K.~X.}\ \bibnamefont {Wei}},\ and\ \bibinfo {author} {\bibfnamefont {M.}~\bibnamefont {Malekakhlagh}},\ }\href@noop {} {\bibinfo {title} {Large-scale {L}indblad learning from time-series data}} (\bibinfo {year} {2025}),\ \Eprint {https://arxiv.org/abs/2512.08165} {arXiv:2512.08165 [quant-ph]} \BibitemShut {NoStop}%
\bibitem [{\citenamefont {Oda}\ \emph {et~al.}(2026)\citenamefont {Oda}, \citenamefont {Schultz}, \citenamefont {Norris}, \citenamefont {Shehab},\ and\ \citenamefont {Quiroz}}]{Oda2026}%
  \BibitemOpen
  \bibfield  {author} {\bibinfo {author} {\bibfnamefont {Y.}~\bibnamefont {Oda}}, \bibinfo {author} {\bibfnamefont {K.}~\bibnamefont {Schultz}}, \bibinfo {author} {\bibfnamefont {L.}~\bibnamefont {Norris}}, \bibinfo {author} {\bibfnamefont {O.}~\bibnamefont {Shehab}},\ and\ \bibinfo {author} {\bibfnamefont {G.}~\bibnamefont {Quiroz}},\ }\href {https://doi.org/10.1103/lx8x-z29x} {\bibfield  {journal} {\bibinfo  {journal} {PRX Quantum}\ }\textbf {\bibinfo {volume} {7}},\ \bibinfo {pages} {020327} (\bibinfo {year} {2026})},\ \Eprint {https://arxiv.org/abs/2412.16092} {arXiv:2412.16092} \BibitemShut {NoStop}%
\bibitem [{\citenamefont {Werner}\ \emph {et~al.}(2016)\citenamefont {Werner}, \citenamefont {Jaschke}, \citenamefont {Silvi}, \citenamefont {Kliesch}, \citenamefont {Calarco}, \citenamefont {Eisert},\ and\ \citenamefont {Montangero}}]{Werner2016}%
  \BibitemOpen
  \bibfield  {author} {\bibinfo {author} {\bibfnamefont {A.~H.}\ \bibnamefont {Werner}}, \bibinfo {author} {\bibfnamefont {D.}~\bibnamefont {Jaschke}}, \bibinfo {author} {\bibfnamefont {P.}~\bibnamefont {Silvi}}, \bibinfo {author} {\bibfnamefont {M.}~\bibnamefont {Kliesch}}, \bibinfo {author} {\bibfnamefont {T.}~\bibnamefont {Calarco}}, \bibinfo {author} {\bibfnamefont {J.}~\bibnamefont {Eisert}},\ and\ \bibinfo {author} {\bibfnamefont {S.}~\bibnamefont {Montangero}},\ }\href {https://doi.org/10.1103/PhysRevLett.116.237201} {\bibfield  {journal} {\bibinfo  {journal} {Physical Review Letters}\ }\textbf {\bibinfo {volume} {116}},\ \bibinfo {pages} {237201} (\bibinfo {year} {2016})}\BibitemShut {NoStop}%
\bibitem [{\citenamefont {Torlai}\ \emph {et~al.}(2023)\citenamefont {Torlai}, \citenamefont {Wood}, \citenamefont {Acharya}, \citenamefont {Carleo}, \citenamefont {Carrasquilla},\ and\ \citenamefont {Aolita}}]{Torlai2023}%
  \BibitemOpen
  \bibfield  {author} {\bibinfo {author} {\bibfnamefont {G.}~\bibnamefont {Torlai}}, \bibinfo {author} {\bibfnamefont {C.~J.}\ \bibnamefont {Wood}}, \bibinfo {author} {\bibfnamefont {A.}~\bibnamefont {Acharya}}, \bibinfo {author} {\bibfnamefont {G.}~\bibnamefont {Carleo}}, \bibinfo {author} {\bibfnamefont {J.}~\bibnamefont {Carrasquilla}},\ and\ \bibinfo {author} {\bibfnamefont {L.}~\bibnamefont {Aolita}},\ }\href {https://doi.org/10.1038/s41467-023-38332-9} {\bibfield  {journal} {\bibinfo  {journal} {Nature Communications}\ }\textbf {\bibinfo {volume} {14}},\ \bibinfo {pages} {2858} (\bibinfo {year} {2023})},\ \Eprint {https://arxiv.org/abs/2006.02424} {arXiv:2006.02424} \BibitemShut {NoStop}%
\bibitem [{\citenamefont {Mangini}\ \emph {et~al.}(2024)\citenamefont {Mangini}, \citenamefont {Cattaneo}, \citenamefont {Cavalcanti}, \citenamefont {Filippov}, \citenamefont {Rossi},\ and\ \citenamefont {Garc{\'\i}a-P{\'e}rez}}]{Mangini2024}%
  \BibitemOpen
  \bibfield  {author} {\bibinfo {author} {\bibfnamefont {S.}~\bibnamefont {Mangini}}, \bibinfo {author} {\bibfnamefont {M.}~\bibnamefont {Cattaneo}}, \bibinfo {author} {\bibfnamefont {D.}~\bibnamefont {Cavalcanti}}, \bibinfo {author} {\bibfnamefont {S.}~\bibnamefont {Filippov}}, \bibinfo {author} {\bibfnamefont {M.~A.~C.}\ \bibnamefont {Rossi}},\ and\ \bibinfo {author} {\bibfnamefont {G.}~\bibnamefont {Garc{\'\i}a-P{\'e}rez}},\ }\href {https://doi.org/10.1103/PhysRevResearch.6.033217} {\bibfield  {journal} {\bibinfo  {journal} {Physical Review Research}\ }\textbf {\bibinfo {volume} {6}},\ \bibinfo {pages} {033217} (\bibinfo {year} {2024})},\ \Eprint {https://arxiv.org/abs/2402.08556} {arXiv:2402.08556} \BibitemShut {NoStop}%
\bibitem [{\citenamefont {Dang}\ \emph {et~al.}(2021)\citenamefont {Dang}, \citenamefont {White}, \citenamefont {Hollenberg},\ and\ \citenamefont {Hill}}]{Dang2021}%
  \BibitemOpen
  \bibfield  {author} {\bibinfo {author} {\bibfnamefont {A.}~\bibnamefont {Dang}}, \bibinfo {author} {\bibfnamefont {G.~A.~L.}\ \bibnamefont {White}}, \bibinfo {author} {\bibfnamefont {L.~C.~L.}\ \bibnamefont {Hollenberg}},\ and\ \bibinfo {author} {\bibfnamefont {C.~D.}\ \bibnamefont {Hill}},\ }\href@noop {} {\bibinfo {title} {Process tomography on a 7-qubit quantum processor via tensor network contraction path finding}} (\bibinfo {year} {2021}),\ \Eprint {https://arxiv.org/abs/2112.06364} {arXiv:2112.06364 [quant-ph]} \BibitemShut {NoStop}%
\bibitem [{\citenamefont {Sakai}\ and\ \citenamefont {Yamashiro}(2026)}]{Sakai2026}%
  \BibitemOpen
  \bibfield  {author} {\bibinfo {author} {\bibfnamefont {R.}~\bibnamefont {Sakai}}\ and\ \bibinfo {author} {\bibfnamefont {Y.}~\bibnamefont {Yamashiro}},\ }\href@noop {} {\bibinfo {title} {Quantum hardware noise learning via differentiable {Kraus} representation on tensor networks}} (\bibinfo {year} {2026}),\ \Eprint {https://arxiv.org/abs/2604.20804} {arXiv:2604.20804 [quant-ph]} \BibitemShut {NoStop}%
\bibitem [{\citenamefont {Fern{\'a}ndez}\ \emph {et~al.}(2026)\citenamefont {Fern{\'a}ndez}, \citenamefont {Grieco}, \citenamefont {Vappula}, \citenamefont {Mangini}, \citenamefont {Sokolov}, \citenamefont {Borrelli}, \citenamefont {Rossi}, \citenamefont {Filippov},\ and\ \citenamefont {Talarico}}]{Fernandez2026}%
  \BibitemOpen
  \bibfield  {author} {\bibinfo {author} {\bibfnamefont {N.~M.~M.}\ \bibnamefont {Fern{\'a}ndez}}, \bibinfo {author} {\bibfnamefont {F.}~\bibnamefont {Grieco}}, \bibinfo {author} {\bibfnamefont {H.}~\bibnamefont {Vappula}}, \bibinfo {author} {\bibfnamefont {S.}~\bibnamefont {Mangini}}, \bibinfo {author} {\bibfnamefont {B.}~\bibnamefont {Sokolov}}, \bibinfo {author} {\bibfnamefont {E.-M.}\ \bibnamefont {Borrelli}}, \bibinfo {author} {\bibfnamefont {M.~A.~C.}\ \bibnamefont {Rossi}}, \bibinfo {author} {\bibfnamefont {S.~N.}\ \bibnamefont {Filippov}},\ and\ \bibinfo {author} {\bibfnamefont {N.~W.}\ \bibnamefont {Talarico}},\ }\href@noop {} {\bibinfo {title} {Development and experimental implementation of noise characterisation techniques on a superconducting quantum processor}} (\bibinfo {year} {2026}),\ \Eprint {https://arxiv.org/abs/2610.18000} {arXiv:2610.18000 [quant-ph]} \BibitemShut {NoStop}%
\bibitem [{\citenamefont {Chamberland}\ \emph {et~al.}(2020)\citenamefont {Chamberland}, \citenamefont {Zhu}, \citenamefont {Yoder}, \citenamefont {Hertzberg},\ and\ \citenamefont {Cross}}]{Chamberland2020}%
  \BibitemOpen
  \bibfield  {author} {\bibinfo {author} {\bibfnamefont {C.}~\bibnamefont {Chamberland}}, \bibinfo {author} {\bibfnamefont {G.}~\bibnamefont {Zhu}}, \bibinfo {author} {\bibfnamefont {T.~J.}\ \bibnamefont {Yoder}}, \bibinfo {author} {\bibfnamefont {J.~B.}\ \bibnamefont {Hertzberg}},\ and\ \bibinfo {author} {\bibfnamefont {A.~W.}\ \bibnamefont {Cross}},\ }\href {https://doi.org/10.1103/PhysRevX.10.011022} {\bibfield  {journal} {\bibinfo  {journal} {Physical Review X}\ }\textbf {\bibinfo {volume} {10}},\ \bibinfo {pages} {011022} (\bibinfo {year} {2020})},\ \Eprint {https://arxiv.org/abs/1907.09528} {arXiv:1907.09528} \BibitemShut {NoStop}%
\bibitem [{\citenamefont {Nielsen}\ and\ \citenamefont {Chuang}(2010)}]{Nielsen2010}%
  \BibitemOpen
  \bibfield  {author} {\bibinfo {author} {\bibfnamefont {M.~A.}\ \bibnamefont {Nielsen}}\ and\ \bibinfo {author} {\bibfnamefont {I.~L.}\ \bibnamefont {Chuang}},\ }\href@noop {} {\emph {\bibinfo {title} {Quantum Computation and Quantum Information: 10th Anniversary Edition}}}\ (\bibinfo  {publisher} {Cambridge University Press},\ \bibinfo {year} {2010})\BibitemShut {NoStop}%
\bibitem [{\citenamefont {Greenbaum}(2015)}]{Greenbaum2015}%
  \BibitemOpen
  \bibfield  {author} {\bibinfo {author} {\bibfnamefont {D.}~\bibnamefont {Greenbaum}},\ }\href@noop {} {\bibinfo {title} {Introduction to quantum gate set tomography}} (\bibinfo {year} {2015}),\ \Eprint {https://arxiv.org/abs/1509.02921} {arXiv:1509.02921 [quant-ph]} \BibitemShut {NoStop}%
\bibitem [{\citenamefont {Javadi-Abhari}\ \emph {et~al.}(2024)\citenamefont {Javadi-Abhari}, \citenamefont {Treinish}, \citenamefont {Krsulich}, \citenamefont {Wood}, \citenamefont {Lishman}, \citenamefont {Gacon}, \citenamefont {Martiel}, \citenamefont {Nation}, \citenamefont {Bishop}, \citenamefont {Cross}, \citenamefont {Johnson},\ and\ \citenamefont {Gambetta}}]{JavadiAbhari2024}%
  \BibitemOpen
  \bibfield  {author} {\bibinfo {author} {\bibfnamefont {A.}~\bibnamefont {Javadi-Abhari}}, \bibinfo {author} {\bibfnamefont {M.}~\bibnamefont {Treinish}}, \bibinfo {author} {\bibfnamefont {K.}~\bibnamefont {Krsulich}}, \bibinfo {author} {\bibfnamefont {C.~J.}\ \bibnamefont {Wood}}, \bibinfo {author} {\bibfnamefont {J.}~\bibnamefont {Lishman}}, \bibinfo {author} {\bibfnamefont {J.}~\bibnamefont {Gacon}}, \bibinfo {author} {\bibfnamefont {S.}~\bibnamefont {Martiel}}, \bibinfo {author} {\bibfnamefont {P.~D.}\ \bibnamefont {Nation}}, \bibinfo {author} {\bibfnamefont {L.~S.}\ \bibnamefont {Bishop}}, \bibinfo {author} {\bibfnamefont {A.~W.}\ \bibnamefont {Cross}}, \bibinfo {author} {\bibfnamefont {B.~R.}\ \bibnamefont {Johnson}},\ and\ \bibinfo {author} {\bibfnamefont {J.~M.}\ \bibnamefont {Gambetta}},\ }\href@noop {} {\bibinfo {title} {Quantum computing with {Qiskit}}} (\bibinfo {year} {2024}),\ \Eprint {https://arxiv.org/abs/2405.08810} {arXiv:2405.08810 [quant-ph]} \BibitemShut {NoStop}%
\bibitem [{\citenamefont {Smith}\ and\ \citenamefont {Gray}(2018)}]{Smith2018}%
  \BibitemOpen
  \bibfield  {author} {\bibinfo {author} {\bibfnamefont {D.~G.~A.}\ \bibnamefont {Smith}}\ and\ \bibinfo {author} {\bibfnamefont {J.}~\bibnamefont {Gray}},\ }\href {https://doi.org/10.21105/joss.00753} {\bibfield  {journal} {\bibinfo  {journal} {Journal of Open Source Software}\ }\textbf {\bibinfo {volume} {3}},\ \bibinfo {pages} {753} (\bibinfo {year} {2018})}\BibitemShut {NoStop}%
\bibitem [{\citenamefont {Kingma}\ and\ \citenamefont {Ba}(2015)}]{Kingma2015}%
  \BibitemOpen
  \bibfield  {author} {\bibinfo {author} {\bibfnamefont {D.~P.}\ \bibnamefont {Kingma}}\ and\ \bibinfo {author} {\bibfnamefont {J.}~\bibnamefont {Ba}},\ }in\ \href@noop {} {\emph {\bibinfo {booktitle} {3rd International Conference on Learning Representations (ICLR)}}}\ (\bibinfo {year} {2015})\ \Eprint {https://arxiv.org/abs/1412.6980} {arXiv:1412.6980} \BibitemShut {NoStop}%
\bibitem [{\citenamefont {Nielsen}\ \emph {et~al.}(2021)\citenamefont {Nielsen}, \citenamefont {Gamble}, \citenamefont {Rudinger}, \citenamefont {Scholten}, \citenamefont {Young},\ and\ \citenamefont {Blume-Kohout}}]{Nielsen2021}%
  \BibitemOpen
  \bibfield  {author} {\bibinfo {author} {\bibfnamefont {E.}~\bibnamefont {Nielsen}}, \bibinfo {author} {\bibfnamefont {J.~K.}\ \bibnamefont {Gamble}}, \bibinfo {author} {\bibfnamefont {K.}~\bibnamefont {Rudinger}}, \bibinfo {author} {\bibfnamefont {T.}~\bibnamefont {Scholten}}, \bibinfo {author} {\bibfnamefont {K.}~\bibnamefont {Young}},\ and\ \bibinfo {author} {\bibfnamefont {R.}~\bibnamefont {Blume-Kohout}},\ }\href {https://doi.org/10.22331/q-2021-10-05-557} {\bibfield  {journal} {\bibinfo  {journal} {Quantum}\ }\textbf {\bibinfo {volume} {5}},\ \bibinfo {pages} {557} (\bibinfo {year} {2021})},\ \Eprint {https://arxiv.org/abs/2009.07301} {arXiv:2009.07301} \BibitemShut {NoStop}%
\bibitem [{\citenamefont {McKay}\ \emph {et~al.}(2023)\citenamefont {McKay}, \citenamefont {Hincks}, \citenamefont {Pritchett}, \citenamefont {Carroll}, \citenamefont {Govia},\ and\ \citenamefont {Merkel}}]{McKay2023}%
  \BibitemOpen
  \bibfield  {author} {\bibinfo {author} {\bibfnamefont {D.~C.}\ \bibnamefont {McKay}}, \bibinfo {author} {\bibfnamefont {I.}~\bibnamefont {Hincks}}, \bibinfo {author} {\bibfnamefont {E.~J.}\ \bibnamefont {Pritchett}}, \bibinfo {author} {\bibfnamefont {M.}~\bibnamefont {Carroll}}, \bibinfo {author} {\bibfnamefont {L.~C.~G.}\ \bibnamefont {Govia}},\ and\ \bibinfo {author} {\bibfnamefont {S.~T.}\ \bibnamefont {Merkel}},\ }\href@noop {} {\bibinfo {title} {Benchmarking quantum processor performance at scale}} (\bibinfo {year} {2023}),\ \Eprint {https://arxiv.org/abs/2311.05933} {arXiv:2311.05933 [quant-ph]} \BibitemShut {NoStop}%
\bibitem [{\citenamefont {Wallman}\ \emph {et~al.}(2015)\citenamefont {Wallman}, \citenamefont {Granade}, \citenamefont {Harper},\ and\ \citenamefont {Flammia}}]{Wallman2015}%
  \BibitemOpen
  \bibfield  {author} {\bibinfo {author} {\bibfnamefont {J.~J.}\ \bibnamefont {Wallman}}, \bibinfo {author} {\bibfnamefont {C.}~\bibnamefont {Granade}}, \bibinfo {author} {\bibfnamefont {R.}~\bibnamefont {Harper}},\ and\ \bibinfo {author} {\bibfnamefont {S.~T.}\ \bibnamefont {Flammia}},\ }\href {https://doi.org/10.1088/1367-2630/17/11/113020} {\bibfield  {journal} {\bibinfo  {journal} {New Journal of Physics}\ }\textbf {\bibinfo {volume} {17}},\ \bibinfo {pages} {113020} (\bibinfo {year} {2015})},\ \Eprint {https://arxiv.org/abs/1503.07865} {arXiv:1503.07865} \BibitemShut {NoStop}%
\bibitem [{\citenamefont {Blume-Kohout}\ \emph {et~al.}(2022)\citenamefont {Blume-Kohout}, \citenamefont {da~Silva}, \citenamefont {Nielsen}, \citenamefont {Proctor}, \citenamefont {Rudinger}, \citenamefont {Sarovar},\ and\ \citenamefont {Young}}]{BlumeKohout2022}%
  \BibitemOpen
  \bibfield  {author} {\bibinfo {author} {\bibfnamefont {R.}~\bibnamefont {Blume-Kohout}}, \bibinfo {author} {\bibfnamefont {M.~P.}\ \bibnamefont {da~Silva}}, \bibinfo {author} {\bibfnamefont {E.}~\bibnamefont {Nielsen}}, \bibinfo {author} {\bibfnamefont {T.}~\bibnamefont {Proctor}}, \bibinfo {author} {\bibfnamefont {K.}~\bibnamefont {Rudinger}}, \bibinfo {author} {\bibfnamefont {M.}~\bibnamefont {Sarovar}},\ and\ \bibinfo {author} {\bibfnamefont {K.}~\bibnamefont {Young}},\ }\href {https://doi.org/10.1103/PRXQuantum.3.020335} {\bibfield  {journal} {\bibinfo  {journal} {PRX Quantum}\ }\textbf {\bibinfo {volume} {3}},\ \bibinfo {pages} {020335} (\bibinfo {year} {2022})},\ \Eprint {https://arxiv.org/abs/2103.01928} {arXiv:2103.01928} \BibitemShut {NoStop}%
\end{thebibliography}%
\end{document}